\documentclass[aps,prl,reprint,amsmath,amssymb]{revtex4-2}
\usepackage{graphicx}
\usepackage{bm}
\usepackage{hyperref}

\begin{document}
\title{Decoding Long-Time Open Quantum Dynamics from Short-Time Observations}
\author{Muhammad Atif}
\affiliation{School of Physics, Anhui University, Hefei, 230601, Anhui, China}
\author{Ming Yang}
\email{mingyang@ahu.edu.cn}
\affiliation{School of Physics, Anhui University, Hefei, 230601, Anhui, China}
\author{Arif Ullah}
\email{arif@ahu.edu.cn}
\affiliation{School of Physics, Anhui University, Hefei, 230601, Anhui, China}
\date{December 2, 2026}

\begin{abstract}
The short-time evolution of an open quantum system encodes
characteristic temporal structures that can provide access
to its long-time dynamics. We introduce sparse analytical
function extraction (SAFE), which seeks to recover these
structures from a single quantum trajectory without knowledge
of the underlying equations of motion. Formulated in the
generalized Bloch space, SAFE enables direct analytical
extrapolation while preserving Hermiticity and unit trace.
For the two spin--boson benchmarks, SAFE gives lower forecast
errors than the tested long short-term memory (LSTM) networks,
with a reduction of nearly three orders of magnitude in the
symmetric case.
In the stronger-coupling benchmark, combining SAFE with
stochastic equations of motion reduces forecast error and
computational work at matched path counts, including in a
realization with 20 million stochastic paths.
Analysis of multilevel systems with known Liouvillian spectra
reveals that the predictive capability of an analytical
representation is governed not only by its expressivity
but also by the identifiability of its constituent temporal
modes.
Our findings establish a connection between temporal-mode
resolution and the predictive content of finite-time quantum
trajectories, providing a physically interpretable approach
to long-time quantum dynamics.

\end{abstract}
\maketitle

The long-time dynamics of open quantum systems underlie
excitation energy transfer, ultrafast spectroscopy,
decoherence, and equilibration.
Their simulation remains challenging, particularly under
strong system--environment interactions and pronounced
environmental memory.
For harmonic environments with linear coupling, the
Feynman--Vernon influence functional encodes this memory,
represented through auxiliary operators in the
hierarchical equations of motion
(HEOM)~\cite{tanimura1989time,xu2007dynamics,shi2009efficient,
ishizaki2009unified,liu2014reduced}
and dissipatons in the dissipaton equation of motion
theory~\cite{yan2014theory,wang2022quantum}.
Real-time path-integral methods sum over system histories
\cite{makarov1994path}, which can be compressed using
tensor networks~\cite{strathearn2018efficient}.
Stochastic equations of motion (SEOM) recover reduced
dynamics by averaging stochastic realizations for
bosonic~\cite{Stockburger2002} and fermionic environments
\cite{han2019stochastic,han2020stochastic,ullah2020stochastic}.
Despite these advances, converging long-time dynamics
remains computationally demanding.

Alternatively, the transfer tensor method (TTM) extracts
non-Markovian correlations from short-time dynamical maps
for subsequent propagation of the reduced density matrix
(RDM)~\cite{cerrillo2014}, with extensions to initially
correlated systems, tensor-network and path-integral
simulations, noise spectroscopy, and stochastic
Schr\"odinger trajectories
\cite{buser2017,rosenbach2016,ttmnoise2020,gao2026}.
Conventional TTM formulations generally require multiple
initial states and retain recursive propagation.

Machine learning (ML) offers another route to accelerating
quantum dynamics through kernel-based and neural-network
trajectory prediction
\cite{ullah2021speeding,ullah2022predicting,ullah2022one,
rodriguez2022comparative,herrera2021convolutional,
ge2023four,zhang2023excited,ullah2024mlqd,herrera2024short,
wang2026timeseries}
and learning effective propagators
\cite{zhang2024ai,zhang2024nonmarkov,PhysRevResearch.7.L012013}.
Physical constraints, Lie-algebra representations, and
complex-valued neural networks have advanced the learning
of reduced dynamics
\cite{ullah2024pinn,ullah2025machine,Atif2026CVNN},
while neural quantum states provide compact representations
of many-body dissipative dynamics and non-Markovian memory
\cite{long2024quantum,Cao2026PRB}.
ML-enhanced stochastic Schr\"odinger equations also reduce
sampling requirements~\cite{lin2025simulating}.
Many of these approaches, however, require training data
spanning different physical parameters, initial states,
or extended time intervals.

When only a single short-time trajectory is available,
recurrent neural networks, ensemble learning, and hybrid
architectures offer alternative extrapolation strategies
\cite{lin2021simulation,wu2021forecasting,
lin2022automatic,zeng2024sophisticated}.
However, autoregressive predictions are susceptible to
error accumulation, while black-box models provide
limited physical interpretability.
Dynamic mode decomposition and spectral estimation
enable interpretable extrapolation through complex
exponential representations
\cite{kaneko2025forecasting,erpenbeck2026compact}.
These developments raise a fundamental question:
to what extent can finite-time observations resolve
the temporal structures governing subsequent
quantum evolution?

In this Letter, we introduce sparse analytical function
extraction (SAFE), which recasts extrapolation as
analytical structure discovery.
Through sparse optimization and predictive validation,
SAFE identifies combinations of heterogeneous relaxation
and oscillatory contributions from an extensible temporal
library.
Formulated in the generalized Bloch space, SAFE requires
neither knowledge of the governing equations of motion
nor additional training trajectories, enabling direct
extrapolation while preserving Hermiticity and unit trace.

For two spin--boson benchmarks, SAFE outperforms the
tested long short-term memory (LSTM) networks using
identical short-time observations.
Combined with SEOM, SAFE reduces both forecast error
and computational work at matched path counts in the
stronger-coupling benchmark.
Analysis of multilevel systems with known Liouvillian
spectra reveals that greater analytical expressivity
does not necessarily improve extrapolation.
Instead, predictability depends critically on the
resolution of the underlying temporal modes.

\textit{SAFE approach.---}
Given a quantum trajectory sampled at $N_{\rm obs}$ times
$t_0<\cdots<t_{N_{\rm obs}-1}=T_L$, SAFE identifies
analytical structures for extrapolation beyond $T_L$
(Fig.~S1 of the Supplemental Material (SM)).
For an $N$-level system, we express the RDM in the
generalized Bloch representation
\begin{equation}
 \rho_{\mathrm S}(t)=\frac{1}{N}\mathbb I_N+
 \sum_{k=1}^{N^2-1}a_k(t)\mathfrak S_k,
 \label{eq:suN_expansion}
\end{equation}
where $\mathfrak S_k$ are the traceless Hermitian generators
of $\mathfrak{su}(N)$ satisfying
$\operatorname{Tr}(\mathfrak S_j\mathfrak S_k)=\delta_{jk}/2$,
and $a_k(t)=2\operatorname{Tr}[\rho_{\mathrm S}(t)\mathfrak S_k]$
\cite{ullah2025machine,runeson2020generalized}.
Learning the $N^2-1$ real coefficients thus preserves
Hermiticity and unit trace by construction.

SAFE constructs candidate analytical representations
from an extensible library of temporal modes,
\begin{equation}
 f_{kj}(t)=b_{kj0}+
 \sum_{m=1}^{M_j}b_{kjm}
 \phi_{jm}(u;\bm{\theta}_{kj}),
 \label{eq:safe_general_representation}
\end{equation}
where $u=t-t_0$, $j$ indexes the candidate structure,
$b_{kjm}$ are linear amplitudes, and $\bm{\theta}_{kj}$
contains the nonlinear shape parameters.
The index $m$ denotes scalar basis functions, with
oscillatory modes contributing sine and cosine quadratures.
The original library $\mathcal L_2$ comprises twelve
structures constructed from exponential and generalized
exponential relaxation, $e^{-gu}$ and $e^{-(gu)^p}$,
algebraic relaxation, $(1+\alpha u)^{-p}$, and persistent
and damped oscillations (Sec.~S1 of the SM).
For example,
\begin{equation}
\begin{split}
 f(t)={}&b_0+b_1e^{-g_1u}\\
 &+e^{-g_2u}
 [B\cos(\omega u)+C\sin(\omega u)],
\end{split}
\label{eq:ansatz}
\end{equation}
allows the oscillation center and envelope to relax on
distinct time scales.

Parameter identification employs variable projection,
with linear amplitudes determined by least squares
and sequential thresholding for each trial set of
nonlinear parameters.
Optimization uses standardized observations and
normalized basis functions.
Single-mode expressions are also examined with shared
shape parameters across observables, retaining independent
amplitudes and offsets (Sec.~S1 of the SM).

Accurate reconstruction of observed dynamics does not
guarantee reliable extrapolation.
SAFE therefore evaluates candidate structures through
chronological predictive validation.
For each cutoff $c\in\mathcal C$, parameters identified
from the first $c$ observations are held fixed to predict
the remaining observations, yielding
\begin{equation}
\begin{split}
 E_{kj}={}&\frac{1}{|\mathcal C_k|}
 \sum_{c\in\mathcal C_k}\frac{1}{s_{kc}^{2}}\\
 &\times\sum_{i=c}^{N_{\rm obs}-1}w_{ic}
 \left[f_{kj}^{(c)}(t_i)-a_k(t_i)\right]^2,
\end{split}
\label{eq:mseval}
\end{equation}
where $s_{kc}^{2}$ is the training-segment variance,
$\mathcal C_k=\{c\in\mathcal C:s_{kc}>0\}$, and the
normalized weights $w_{ic}\propto t_i-t_{c-1}$ emphasize
longer forecast leads.
Constant segments yield constant continuations and
are excluded from the normalized score.
If $\mathcal C_k=\varnothing$, the full-history mean
provides the forecast.

SAFE selects the simplest structure among candidates
with near-optimal complexity-penalized validation scores
and refines its parameters over the complete learning
window (Sec.~S1 of the SM), yielding
\begin{equation}
 \widehat a_k(t)=
 f_{kj_k^*}^{(N_{\rm obs})}(t),
 \qquad t>T_L,
 \label{eq:safe_extrapolation}
\end{equation}
where $j_k^*$ denotes the selected candidate.
Equation~\eqref{eq:suN_expansion} then reconstructs
the RDM directly at future times without recursive
propagation or explicit enforcement of positivity.

Dispersion among near-optimal expressions characterizes
structural ambiguity but cannot reveal systematic errors
shared by the candidates (Sec.~S1 of the SM).
To mitigate failures associated with poorly constrained
expressions, we additionally examine optional screening
based on temporal-basis conditioning and amplitude
cancellation, evaluated at each validation cutoff and
after full-window refinement (Sec.~S5.4 of the SM).

\textit{Long-time extrapolation: SAFE versus LSTM.---}
We benchmark SAFE against autoregressive LSTM networks
using symmetric and asymmetric spin--boson trajectories
generated by HEOM from the QD3SET-1 database
\cite{ullah2023qd3set}.
Both systems are initially localized in state $|1\rangle$,
with $\gamma/\Delta=10$ and
$(\varepsilon/\Delta,\eta/\Delta,\beta\Delta)
=(0,0.1,1)$ and $(1,0.2,0.75)$, respectively.
Each trajectory contains 401 observations over
$0\leq t\leq20/\Delta$, with sampling interval
$0.05/\Delta$ and $\hbar=1$.

Given their applicability to quantum dynamics forecasting
\cite{lin2021simulation,lin2022automatic,zeng2024sophisticated},
LSTM networks serve as a representative autoregressive
ML approach.
Both methods use identical Bloch coefficients,
observations, and validation cutoffs.
The LSTM architecture, lookback length, and training
epochs are selected by recursive validation within the
learning window (Sec.~S2.2 and Table~S4 of the SM).
Accuracy is quantified by the RDM MAE, $\mathrm{MAE}_{\rho}$,
over the four real RDM components and forecast times,
and the basis-independent matrix deviation
\begin{equation}
 D(t)=\frac{1}{2}
 \left\|
 \widehat{\rho}_{\mathrm S}(t)-
 \rho_{\mathrm S}^{\mathrm{ref}}(t)
 \right\|_1,
 \label{eq:safe_trace_distance}
\end{equation}
where $\|\cdot\|_1$ denotes the trace norm.
For physical density matrices, $D$ is the trace distance
(Sec.~S2.3 of the SM).

\begin{figure*}[t]
\centering
\includegraphics[width=0.96\textwidth]
{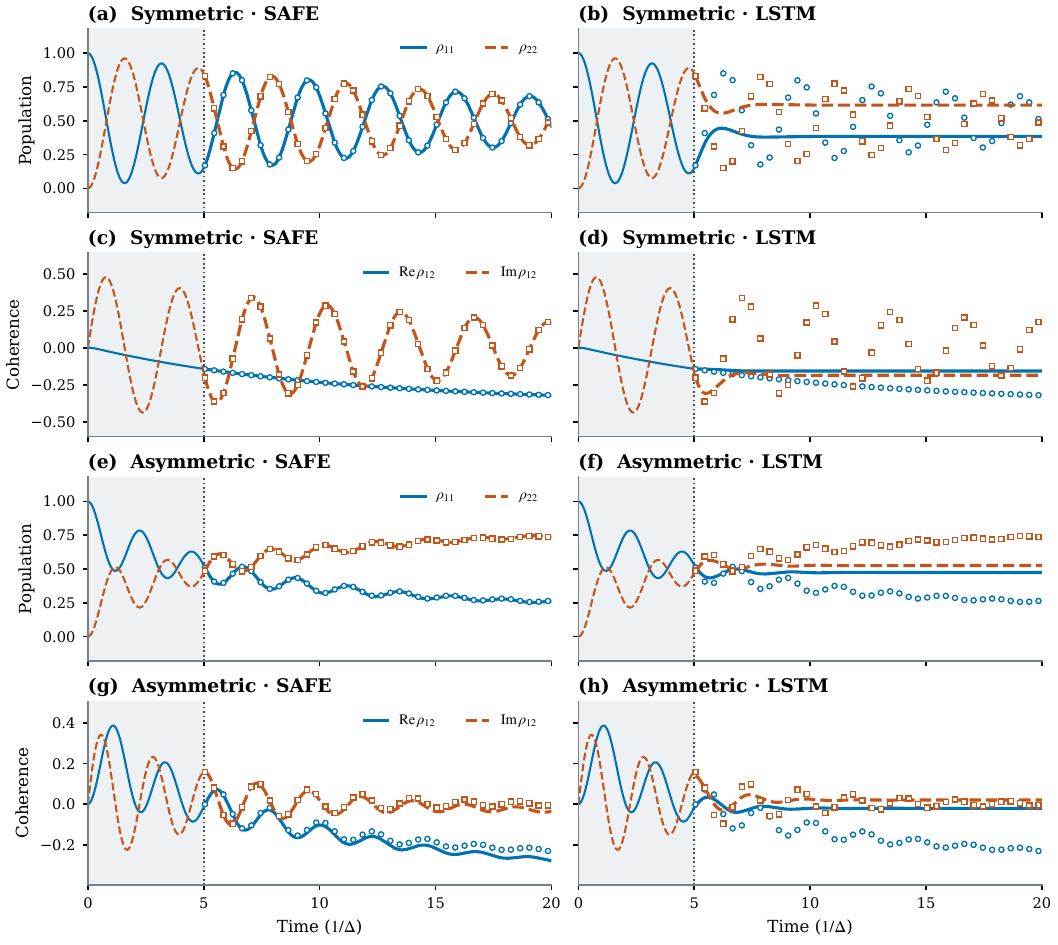}
\caption{Extrapolation of symmetric [(a)--(d)] and
asymmetric [(e)--(h)] spin--boson dynamics using
SAFE (left) and validation-selected LSTM (right,
seed 2026).
Blue solid and vermilion dashed curves denote
$\rho_{11}$ and $\rho_{22}$ in the population panels
and $\operatorname{Re}\rho_{12}$ and
$\operatorname{Im}\rho_{12}$ in the coherence panels.
Shading denotes the learning window through
$T_L=5/\Delta$; open symbols denote HEOM references.}
\label{fig:heom_forecasts}
\end{figure*}

From observations through $T_L=5/\Delta$, SAFE
accurately reproduces the symmetric population
oscillations and coherence relaxation over a forecast
interval three times the learning duration, whereas
LSTM exhibits substantial deviations
[Figs.~\ref{fig:heom_forecasts}(a)--(d)].
SAFE also captures population relaxation and coherence
attenuation in the asymmetric system, although
deviations emerge at longer times
[Figs.~\ref{fig:heom_forecasts}(e)--(h)].
Relative to LSTM, SAFE reduces $\mathrm{MAE}_{\rho}$
by nearly three orders of magnitude for the symmetric
system ($1.74\times10^{-4}$ versus $0.158$) and one
order for the asymmetric system ($0.0104$ versus
$0.103$), with LSTM errors averaged over three
initializations (Table~S5 of the SM).

To isolate the role of analytical structure selection,
we restrict Eq.~\eqref{eq:ansatz} to damped oscillations
about a constant center ($b_1=0$).
Allowing independent relaxation of the oscillation
center, as identified by SAFE, reduces forecast errors
by factors of approximately 55 and 20 for the symmetric
and asymmetric systems, respectively.
Independent and sharing-enabled searches yield identical
predictions, establishing the importance of the selected
structure rather than parameter sharing in these
benchmarks (Sec.~S2.4 and Table~S5 of the SM).

The analytical representations also expose characteristic
dynamical time scales.
For the symmetric system, independent searches recover
nearly identical frequencies ($\omega/\Delta\simeq1.9755$)
and damping rates ($g_2/\Delta\simeq0.0531$) for the
population difference and imaginary-coherence coordinate.
For the asymmetric system, relaxation of the oscillation
center provides a substantial additional contribution.
Although the extracted parameters need not be uniquely
identifiable, they provide direct insight into the
temporal contributions underlying the forecasts
(Sec.~S2.5 and Table~S6 of the SM).

\textit{How short can the learning window be?---}
To quantify data efficiency, we vary $T_L\Delta$ from
2.5 to 17.5 in increments of 0.5 and compare fixed
forecast durations $T_F\Delta=2.5$, 5, and 10, subject
to $T_L+T_F\leq20/\Delta$.
LSTM errors are averaged over ten independent
initializations of the validation-selected configuration
for each learning window
(Secs.~S3.1 and S3.5 and Table~S8 of the SM).

\begin{figure*}[t]
\centering
\includegraphics[width=0.96\textwidth]
{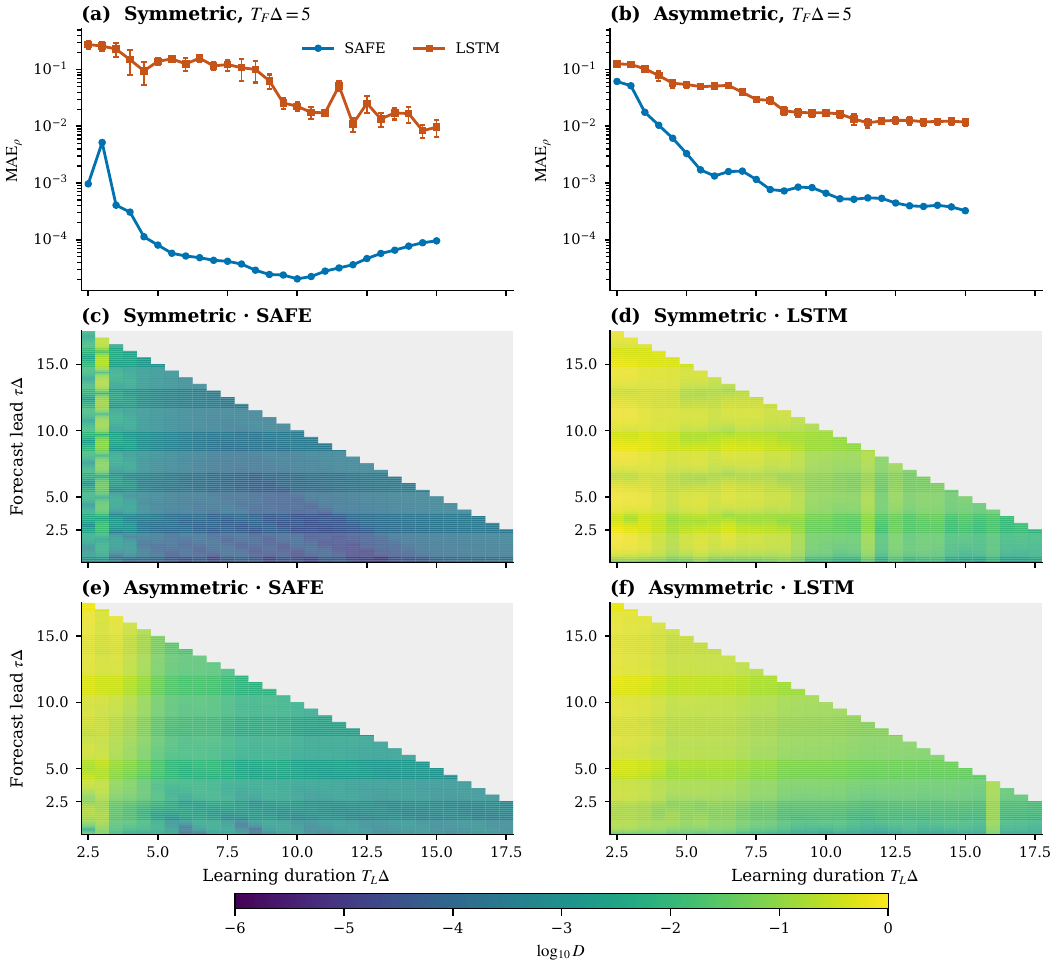}
\caption{Dependence of extrapolation accuracy on learning
duration.
(a),(b) RDM MAE over $T_F=5/\Delta$ for the symmetric
and asymmetric systems, respectively.
Error bars denote one standard deviation over ten
LSTM initializations.
(c)--(f) Matrix deviation $D$ versus learning duration
$T_L$ and forecast lead $\tau=t-T_L$.
LSTM errors are averaged over ten forecasts.
The heatmaps share a logarithmic color scale; gray
regions lie beyond the available HEOM references.
Results for $T_F\Delta=2.5$ and 10 are shown in
Fig.~S2 of the SM.}
\label{fig:heom_windows}
\end{figure*}

SAFE yields lower RDM MAEs than the ten-seed LSTM mean
in all 146 comparisons, comprising overlapping windows
from two physical trajectories
[Figs.~\ref{fig:heom_windows}(a,b) and Fig.~S2 of the SM].
At $T_L=2.5/\Delta$ and $T_F=5/\Delta$, SAFE and LSTM
yield errors of $9.67\times10^{-4}$ and $0.277$ for
the symmetric system, and $0.0618$ and $0.126$ for
the asymmetric system, respectively.
The accuracy gap generally narrows with increasing
learning duration.

For $T_F=5/\Delta$ and $\mathrm{MAE}_{\rho}\leq10^{-2}$,
the shortest qualifying window contains 51 observations
for SAFE and 291 for LSTM in the symmetric system,
a 5.71-fold reduction.
For the asymmetric system, SAFE reaches this tolerance
at $T_L=4.5/\Delta$, whereas the mean LSTM error remains
above it for all eligible windows.
Since accuracy need not improve monotonically with
$T_L$, we distinguish first from sustained attainment
of prescribed error tolerances
(Sec.~S3.2 and Table~S7 of the SM).

Figures~\ref{fig:heom_windows}(c)--(f) resolve the
prediction errors with forecast lead.
For both methods, the mean $D$ in the tenth unit of
forecast lead exceeds that in the first for nearly
all eligible windows (Sec.~S3.3 of the SM).
Thus, eliminating recursive propagation does not
eliminate error growth arising from inaccuracies in
the identified temporal structures and parameters.
At $T_L=5/\Delta$, SAFE maintains $D\leq10^{-2}$ for
at least $15/\Delta$ in the symmetric system but only
$2.4/\Delta$ in the asymmetric system.
All predictions are evaluated without positivity
projection (Sec.~S3.4 of the SM).

These results suggest that the observations required
for reliable extrapolation depend not simply on their
duration but on their ability to constrain the relevant
temporal structures.

\textit{SAFE meets SEOM: Beyond stochastic propagation.---}
In SEOM, converging long-time dynamics may require
prohibitively large stochastic ensembles.
We investigate whether short-time dynamics obtained
from limited ensembles retain sufficient information
for reliable analytical extrapolation.

We consider four spin--boson systems with
$\eta/\Delta=0.1$, $\varepsilon/\Delta=0,1$,
and bath conditions $(\gamma/\Delta,\beta\Delta)=(6,1)$
and $(9,0.75)$, denoted I and II, respectively.
For each system, 20 independent ensembles are generated
at seven path counts between 100 and 10\,000 using
constrained Fourier filtering~\cite{matos2020efficient}.
SAFE extrapolates the ensemble-averaged dynamics from
$T_L=5/\Delta$ to $20/\Delta$.
The simulation and extrapolation protocols are detailed
in Secs.~S4.1--S4.4 of the SM.

\begin{figure*}[t]
\centering
\includegraphics[width=0.96\textwidth]
{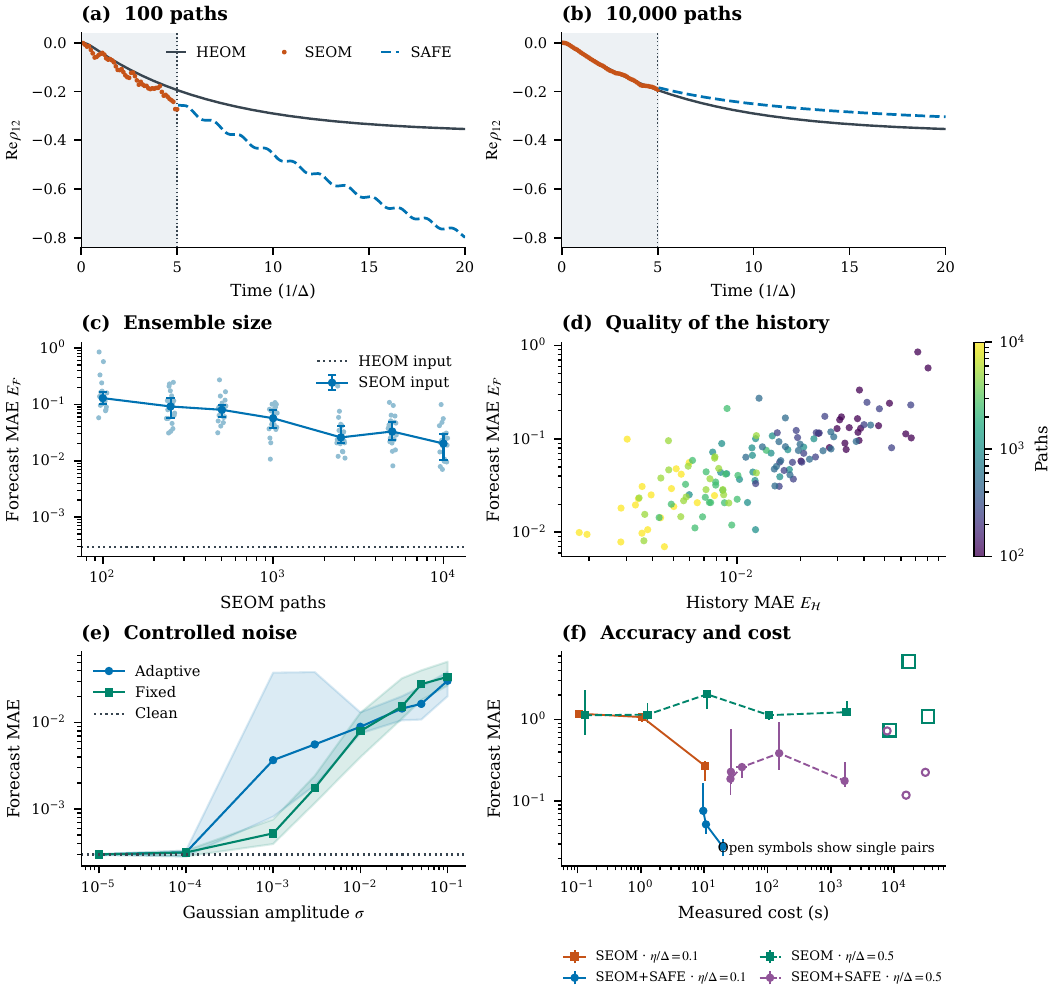}
\caption{Analytical extrapolation of SEOM dynamics.
(a),(b) Real coherence of symmetric system I for
realizations closest to the median forecast MAE
at 100 and 10\,000 paths.
(c) Forecast MAE versus ensemble size; the dotted line
denotes extrapolation error from HEOM observations.
(d) Learning-window versus forecast MAE for 140 ensembles.
(e) Noise sensitivity with adaptive and fixed analytical
structures, the latter identified from noise-free data.
(f) Forecast MAE versus computational cost for direct
SEOM (squares) and SEOM followed by SAFE (circles).
Solid curves denote symmetric system I
($\eta/\Delta=0.1$, $\gamma/\Delta=6$; wall seconds)
and dashed curves denote stronger coupling
($\eta/\Delta=0.5$, $\gamma/\Delta=5$; worker seconds).
Both have $\varepsilon=0$ and $\beta\Delta=1$.
Filled symbols and whiskers denote medians and
interquartile ranges over five paired ensembles,
with path counts increasing tenfold from $10^2$
to $10^4$ (solid) or $10^6$ (dashed).
Open symbols denote one stronger-coupling realization
extended to 5, 10, and 20 million paths.
The stronger-coupling ensembles are nested.}
\label{fig:seom_ensembles}
\end{figure*}

Statistical fluctuations obscure the underlying temporal
structures at small ensemble sizes, compromising
extrapolation [Fig.~\ref{fig:seom_ensembles}(a,b)].
While sampling fluctuations approximately follow
$M^{-1/2}$ scaling with path count $M$, forecast errors
need not inherit this scaling.
Increasing $M$ from 100 to 10\,000 reduces the median
forecast MAE from $0.129$ to $0.0202$ for symmetric
system I and from $0.165$ to $0.0489$ for asymmetric
system I, although both remain above their HEOM-based
counterparts [Fig.~\ref{fig:seom_ensembles}(c);
Sec.~S4.5 and Tables~S9 and S10 of the SM].
Moreover, histories of comparable accuracy yield
markedly different forecasts
[Fig.~\ref{fig:seom_ensembles}(d)], indicating that
predictability depends not only on the magnitude of
statistical fluctuations but also on their distortion
of the underlying temporal structures.

To distinguish noise-induced errors in structure
selection and parameter identification, we perturb
the HEOM Bloch trajectories with Gaussian noise and
compare adaptive selection with fixed noise-free
structures, re-estimating parameters in both cases.
At $\sigma=0.1$, fixing the structures reduces the
median forecast MAE from $0.108$ to $0.0586$ for
asymmetric system I, whereas adaptive selection
performs better for symmetric system I
[Fig.~\ref{fig:seom_ensembles}(e)].
For the latter, all 30 realizations retain the
noise-free oscillatory structure for $a_y$, yet
the estimated damping rates span
$0.063\Delta$--$0.093\Delta$, compared with the
noise-free value of $0.079\Delta$.
Noise can thus compromise extrapolation even when
the analytical structure is correctly retained
(Sec.~S4.6 and Figs.~S3--S6 of the SM).

We next compare direct SEOM with SEOM followed by
SAFE at matched path counts using separate paired
timing ensembles [Fig.~\ref{fig:seom_ensembles}(f)].
SAFE reduces the median forecast MAE in all twelve
weaker-coupling comparisons.
For symmetric system I at $M=10^4$, the MAE decreases
from $0.268$ to $0.0278$, although wall time increases
from $10.4$ to $19.6$~s.
Across all four systems, SAFE attains median MAEs
below $0.1$ with 100--1000 paths, a tolerance not
reached by direct SEOM at any tested path count
(Sec.~S4.7 and Table~S11 of the SM).

At stronger coupling ($\eta/\Delta=0.5$,
$\gamma/\Delta=5$, $\beta\Delta=1$, $\varepsilon=0$),
the median learning-window MAE remains $0.0731$
at $M=10^6$, exceeding the prescribed tolerance
of $0.01$.
Nevertheless, SAFE reduces the median forecast MAE
from $1.23$ to $0.177$ and computational work from
$1.77\times10^3$ to $1.65\times10^3$ worker seconds.
The analytical optimization cost becomes small
relative to stochastic propagation.

Extending one realization to 5, 10, and 20 million
paths yields learning-window MAEs of $0.937$, $0.326$,
and $0.126$, respectively.
At 10 and 20 million paths, SAFE reduces forecast
MAEs from $5.12$ to $0.119$ and from $1.09$ to $0.226$,
while reducing computational work by $9.27\%$ and
$9.39\%$, respectively
[Fig.~\ref{fig:seom_ensembles}(f)].
Both analytical continuations preserve positivity
within numerical tolerance, whereas direct SEOM
violates positivity at 224 and 206 of the 300
forecast times, respectively
(Sec.~S4.7, Table~S12, and Fig.~S7 of the SM).
These extended results concern one nested realization;
the computational gains refer to matched path counts,
not matched forecast accuracy.

Thus, useful long-time dynamical information can be
extracted before the prescribed learning-window
accuracy is attained, circumventing continued
stochastic propagation.

\textit{Multilevel dynamics: Expressivity and mode
identifiability.---}
To distinguish analytical expressivity from temporal-mode
identifiability, we consider nested two-, three-, and
four-site chains with nearest-neighbor coupling and local
dephasing, initially excited at site 1.
We compare $\mathcal L_2$ with extended libraries
$\mathcal L_3$ and $\mathcal L_4$, admitting up to three
and four temporal modes per Bloch coefficient,
respectively.
SAFE receives only the observed RDM dynamics, without
knowledge of the Lindblad generator or its spectrum
(Sec.~S5.1 and Table~S13 of the SM).

\begin{figure*}[t]
\centering
\includegraphics[width=0.98\textwidth]
{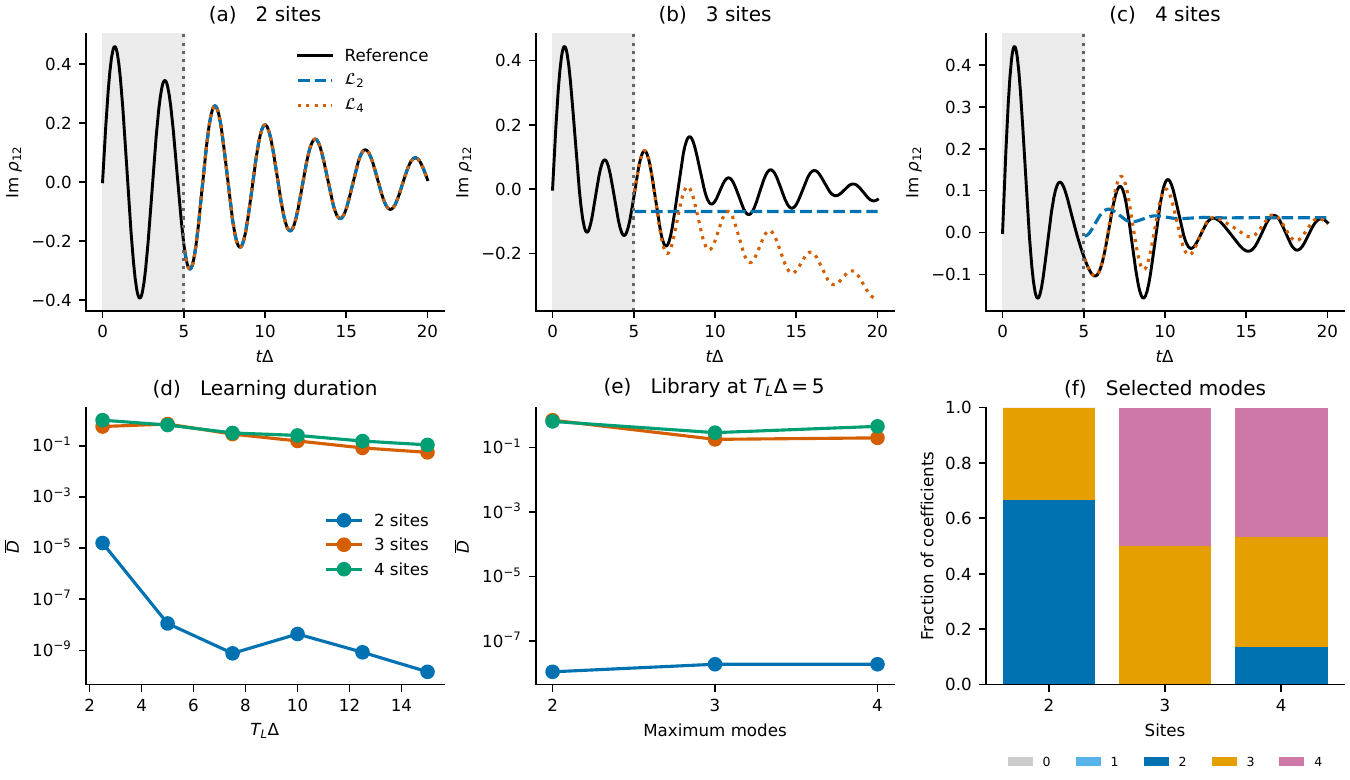}
\caption{Multilevel extrapolation using SAFE.
(a)--(c) Imaginary part of the same coherence for
two-, three-, and four-site systems, respectively;
shading denotes the learning window through $5/\Delta$.
(d) Mean half trace norm $\overline D$ over
$T_F=5/\Delta$ versus learning duration for
$\mathcal L_2$.
(e) Comparison of temporal libraries at $T_L=5/\Delta$.
(f) Distribution of active modes per Bloch coefficient
for $\mathcal L_4$ at the same learning duration,
excluding the constant offset.
Full RDM forecasts and positivity diagnostics are
shown in Figs.~S8--S12 of the SM.}
\label{fig:safe_transfer}
\end{figure*}

While $\mathcal L_2$ accurately extrapolates the two-site
dynamics, errors increase substantially for the three-
and four-site systems
[Figs.~\ref{fig:safe_transfer}(a)--(c)].
At $T_L=T_F=5/\Delta$, the corresponding deviations
are $\overline D=1.13\times10^{-8}$, $0.706$, and $0.646$
[Figs.~\ref{fig:safe_transfer}(d,e)].
For the three-site system, extending $T_L$ to $15/\Delta$
and employing $\mathcal L_4$ reduces $\overline D$
to $3.36\times10^{-5}$.
Library enrichment alone, however, can degrade
extrapolation: for the four-site system at
$T_L=12.5/\Delta$, $\overline D$ increases from $0.153$
to $1.11$ upon replacing $\mathcal L_2$ with $\mathcal L_4$
(Sec.~S5.2 and Table~S14 of the SM).

Comparison with the Liouvillian spectra provides
insight into these limitations.
At the 1\% activity threshold, extending $T_L$ from
$5/\Delta$ to $15/\Delta$ increases the number of
matched contributions for the three-site system
with $\mathcal L_4$ from 12 to 29 out of 31.
For the four-site system, only 31 of 123 contributions
are matched at $T_L=15/\Delta$.
Indeed, $\mathcal L_4$ accommodates at most 60 modes
across 15 Bloch coefficients, precluding complete
recovery under the adopted matching criterion
(Sec.~S5.3 and Table~S15 of the SM).
The mode comparison at $T_L=5/\Delta$ is shown in
Fig.~S13 of the SM.
Despite their different physical mode content,
the three- and four-site systems retain comparable
numbers of active modes per coefficient (3.50 and
3.33, respectively, at $T_L=5/\Delta$)
[Fig.~\ref{fig:safe_transfer}(f)].
Mode count alone is therefore insufficient to establish
physical mode recovery.

Limited mode resolution manifests strikingly in the
three-site coherence $2\operatorname{Re}\rho_{13}$.
A nearly zero-frequency oscillation
($\omega/\Delta=1.32\times10^{-5}$) with cosine
amplitude $5.03\times10^8$ nearly cancels the constant
offset within the learning window.
Despite a root-mean-square residual of $0.0077$,
neither extracted oscillation matches an active
Liouvillian contribution
(Table~S16 and Fig.~S14 of the SM).
For $\omega u\ll1$,
\begin{equation}
 b_0+B\cos(\omega u)
 \simeq (b_0+B)-\frac{1}{2}B\omega^2u^2,
 \label{eq:unresolved_frequency}
\end{equation}
so the observations constrain parameter combinations
rather than individual parameters.
Increasing the smaller frequency to $0.01\Delta$
reduces the cosine amplitude by nearly six orders
of magnitude with negligible change in the residual
(Table~S17 of the SM).
Accurate short-time reconstruction can thus conceal
poor parameter identifiability.

To mitigate such failures, we examine optional
screening based on the temporal-basis condition
number $\kappa$ and the cancellation indicator
$A_{\rm cancel}$.
Their combined application (SAFE-CA) restricts
candidate admissibility at every nonconstant training
prefix and after full-window refinement, without
altering the library or predictive selection criterion
(Sec.~S5.4 of the SM).

\begin{figure*}[t]
\centering
\includegraphics[width=0.90\textwidth]
{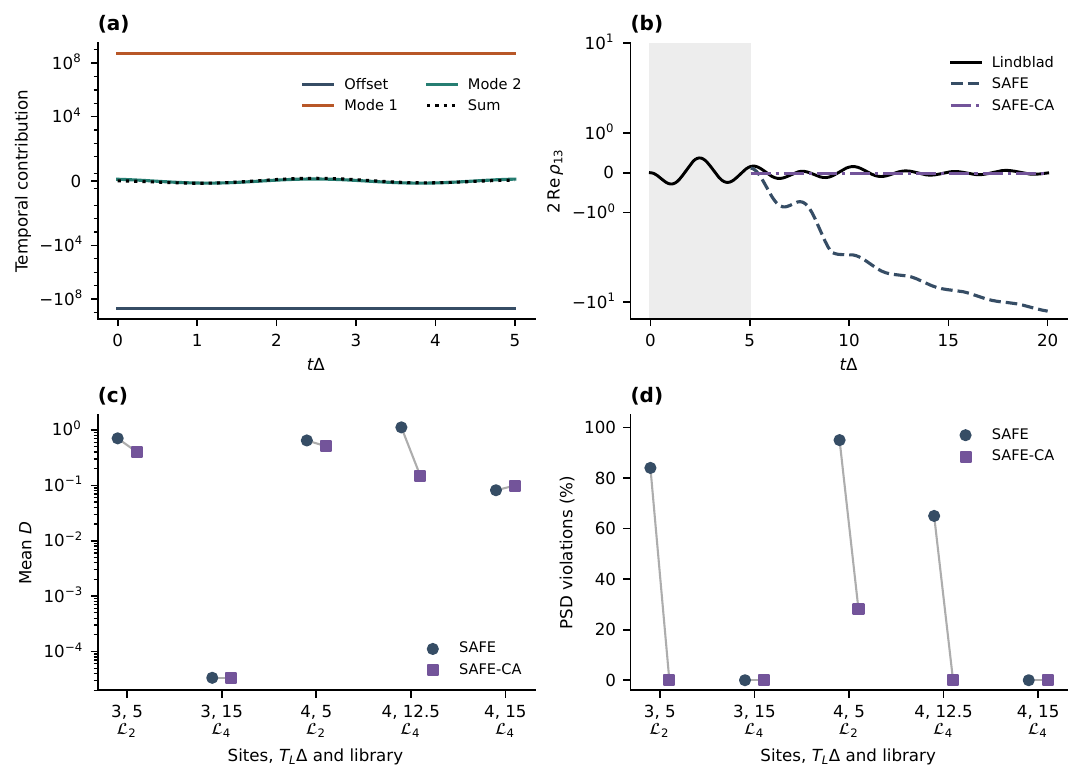}
\caption{Screening poorly constrained expressions.
(a) Individual contributions and their sum for the
original three-site expression for
$2\operatorname{Re}\rho_{13}$.
(b) SAFE and SAFE-CA extrapolations against the reference
dynamics; shading denotes the learning window.
The ordinate in (a),(b) is linear near zero and
logarithmic at large magnitudes.
(c) Mean half trace norm and (d) percentage of positivity
violations over $T_F=5/\Delta$.
Each comparison uses identical observations and libraries.}
\label{fig:conditioning}
\end{figure*}

The poorly constrained three-site expression exhibits
$\kappa=1.44\times10^{10}$ and
$A_{\rm cancel}=4.95\times10^9$
[Fig.~\ref{fig:conditioning}(a)].
Screening selects a constant continuation that misses
the coherence oscillations but suppresses large
unphysical excursions [Fig.~\ref{fig:conditioning}(b)].
Consequently, $\overline D$ decreases from $0.706$
to $0.402$ over $T_F=5/\Delta$ and from $2.61$ to $0.368$
over the full forecast interval, eliminating all 284
positivity violations without RDM projection.
For the four-site system with $\mathcal L_4$ at
$T_L=12.5/\Delta$, screening reduces $\overline D$
from $1.11$ to $0.148$ and eliminates all 65 positivity
violations over $T_F=5/\Delta$
[Figs.~\ref{fig:conditioning}(c,d) and Table~S18 of the SM].

Improved extrapolation need not imply improved mode
recovery: screening reduces the matched Liouvillian
contributions from 27 to 23 out of 123 in the latter
four-site configuration (Table~S19 of the SM).
While preserving the accurate two-site and symmetric
spin--boson forecasts, screening degrades the asymmetric
spin--boson prediction ($\mathrm{MAE}_{\rho}$ increases
from $0.0104$ to $0.166$).
At the adopted thresholds, cancellation screening
alone yields the same predictions as SAFE-CA
(Sec.~S5.4, Table~S20, and Figs.~S15 and S16 of the SM).

These findings distinguish analytical expressivity,
temporal-mode identifiability, and predictive accuracy.
Greater expressivity alone cannot ensure reliable
extrapolation, while numerical conditioning cannot
substitute for resolving the relevant temporal
structures.

\textit{Conclusions.---}
We have introduced SAFE, an approach to long-time open
quantum dynamics that exploits the temporal structures
encoded in short-time observations.
SAFE identifies explicit analytical expressions that
can be evaluated directly beyond the observed interval.
In the stronger-coupling benchmark, these expressions
improved SEOM forecasts even when the learning trajectory
had yet to converge statistically. At matched path counts,
the combined approach also reduced computational work.
The cost at a prescribed forecast accuracy remains undetermined.

Our findings reveal a fundamental distinction between
reproducing observed dynamics and resolving the temporal
structures governing their subsequent evolution.
Greater analytical expressivity does not necessarily
enhance predictability, while screening poorly
constrained expressions can mitigate severe
extrapolation failures but cannot recover information
absent from the observations.

These findings motivate the development of quantitative
criteria for temporal-mode resolution, adaptive
determination of the required learning duration,
and positivity-preserving analytical reconstruction.
Such developments could enable quantum dynamics
simulations to terminate once sufficient predictive
information has been acquired, rather than at a
prescribed propagation time.
More broadly, extracting long-time dynamical information
from finite-time observations may offer new opportunities
for investigating relaxation, decoherence, and equilibration
in regimes where prolonged simulations or experimental
measurements are inaccessible.

\textit{Supplemental Material.---}
The Supplemental Material is available as a separate PDF on the arXiv abstract page.
Section~S1 describes the SAFE workflow, including the generalized
Bloch representation, temporal library, parameter estimation,
and validation-based selection. Section~S2 specifies the QD3SET-1
benchmark and compares the analytical controls and LSTM architectures.
Section~S3 examines forecast accuracy versus learning duration and
forecast lead, including the observation counts required at prescribed
error tolerances. Section~S4 gives the SEOM protocol, matched HEOM
references, sampling and noise tests, and paired accuracy--cost
benchmarks through 20 million paths. Section~S5 describes the multilevel
Lindblad benchmarks, library comparisons, positivity diagnostics,
Liouvillian mode recovery, and tests of conditioning and cancellation
screening.

\begin{acknowledgments}
\textit{Acknowledgments.---}
A.U. acknowledges funding from the National Natural Science Foundation
of China (No.~W2433037) and the Natural Science Foundation of Anhui
Province (No.~2408085QA002). M.Y. acknowledges funding from Scientific
Research Projects of Anhui Provincial Department of Education under
Grant Nos.~2025AHGXZK20126 and 2025AHGXZK50054.
\end{acknowledgments}

\textit{Data and code availability.---}
The SAFE implementation, simulation settings, saved forecasts, and
data underlying the figures will be made available in the public
SAFE GitHub repository~\cite{safe_github}.
The two published HEOM trajectories used to benchmark SAFE against LSTM
are from QD3SET-1~\cite{ullah2023qd3set}.

\bibliographystyle{apsrev4-2}
\bibliography{ref}
\end{document}

\begin{center}
{\large Supplemental Material for}\\[5pt]
{\Large\bfseries Decoding Long-Time Open Quantum Dynamics from Short-Time Observations}\\[8pt]
Muhammad Atif, Ming Yang, and Arif Ullah\\
School of Physics, Anhui University, Hefei, 230601, Anhui, China\\[4pt]
Correspondence: Ming Yang (\href{mailto:mingyang@ahu.edu.cn}{mingyang@ahu.edu.cn})
and Arif Ullah (\href{mailto:arif@ahu.edu.cn}{arif@ahu.edu.cn})
\end{center}
\setcounter{tocdepth}{2}
\tableofcontents
\clearpage

\section{Sparse analytical function extraction (SAFE)}
\label{sec:safe_method}

\subsection{Trajectory representation}
\label{subsec:suN_expansion}

\begin{figure*}[t]
\centering
\includegraphics[width=0.96\textwidth]{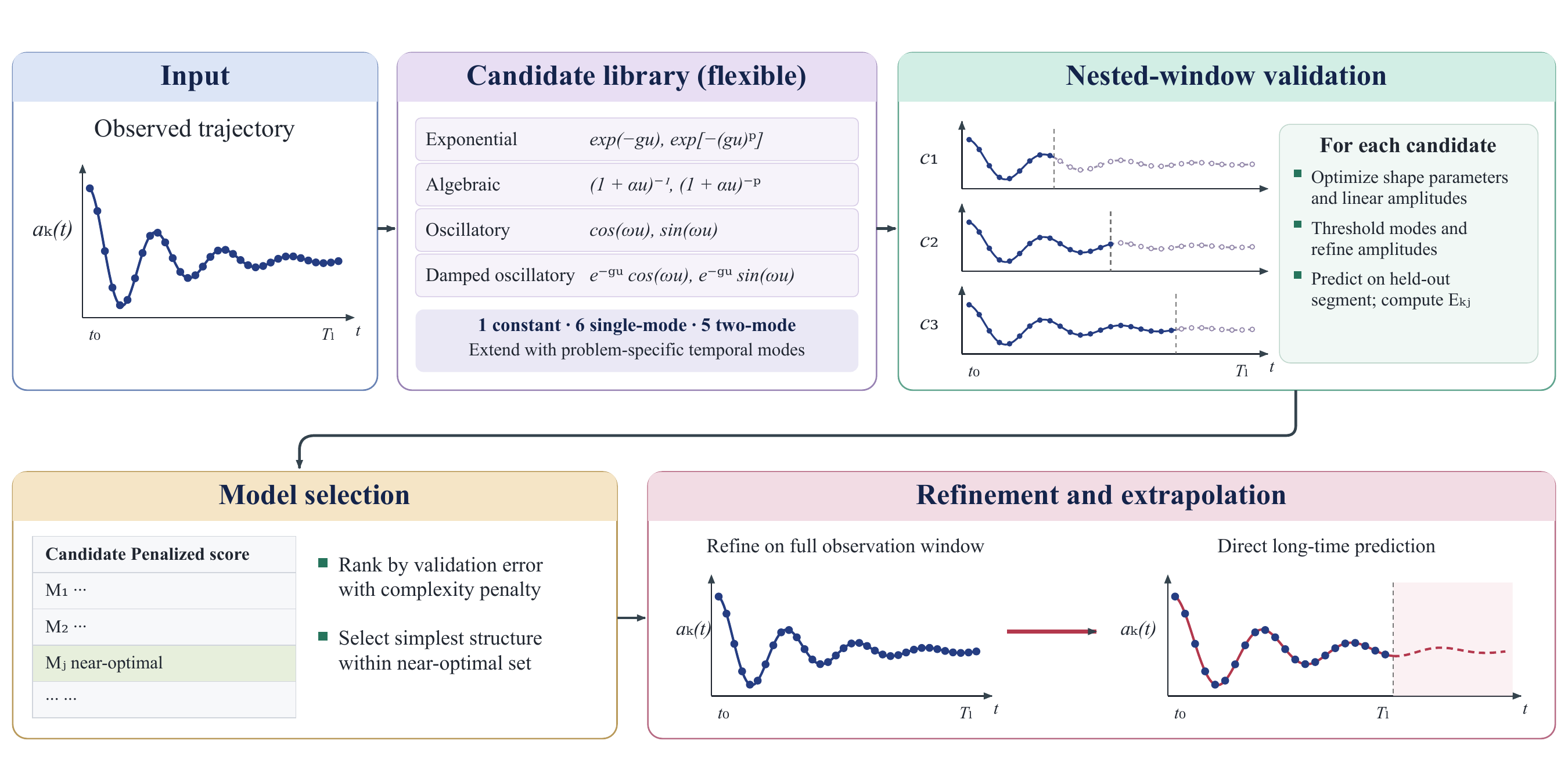}
\caption{Schematic overview of the SAFE framework.
The observed RDM trajectory is transformed into
generalized Bloch coordinates. Candidate analytical
expressions are constructed from an extensible library
of temporal modes and optimized over progressively
longer training segments. Predictive validation
against the remaining observations, together with
a structural complexity criterion, determines the
selected analytical representations. Following
parameter refinement over the complete learning
window, these representations are evaluated directly
beyond $T_L$ to reconstruct the long-time RDM dynamics.}
\label{fig:safe_workflow}
\end{figure*}

The input to SAFE is a single reduced density matrix
(RDM) trajectory comprising $N_{\mathrm{obs}}$ observations
at strictly increasing times
$t_0<t_1<\cdots<t_{N_{\mathrm{obs}}-1}=T_L$.
All benchmarks start at $t_0=0$, so $T_L$ is the learning duration.
Figure~\ref{fig:safe_workflow} illustrates the overall
framework, comprising the representation of the observed
RDM in generalized Bloch coordinates, construction of
candidate analytical expressions from a library of
temporal modes, parameter identification through sparse
optimization, and analytical structure selection through
predictive validation. The selected representations are
refined using the complete learning window and evaluated
directly beyond $T_L$ to reconstruct the long-time
RDM dynamics.

We first describe the representation of the RDM
in generalized Bloch coordinates.
For an $N$-level system, we employ the generalized
Gell-Mann generators $\mathfrak S_k$, as in
Refs.~\cite{ullah2025machine,runeson2020generalized},
which are traceless and Hermitian, with normalization

\begin{equation}
 \operatorname{Tr}(\mathfrak S_j\mathfrak S_k)
 =\frac12\delta_{jk}.
\end{equation}
The RDM is represented by $N^2-1$ independent
real-valued coefficients,
\begin{equation} \label{eq:affine-recon}
\begin{split}
 a_k(t)&=2\operatorname{Tr}[\rho_{\mathrm S}(t)\mathfrak S_k],\\
 \rho_{\mathrm S}(t)&=\frac{\mathbb I_N}{N}
 +\sum_{k=1}^{N^2-1}a_k(t)\mathfrak S_k.
\end{split}
\end{equation}

Here $\mathbb I_N$ is the identity, and $\rho_{jk}(t)$ denotes
the $(j,k)$ element of $\rho_{\mathrm S}(t)$.
For each pair $1\leq j<k\leq N$, the symmetric
and antisymmetric generators are
\begin{align}
 \mathfrak S_{jk}^{+}
 &=\frac12
 (|j\rangle\langle k|+|k\rangle\langle j|),\\
 \mathfrak S_{jk}^{-}
 &=\frac{1}{2\mathrm i}
 (|j\rangle\langle k|-|k\rangle\langle j|),
\end{align}
with corresponding coefficients
\begin{align}
 a_{jk}^{+}(t)&=2\operatorname{Re}\rho_{jk}(t),\\
 a_{jk}^{-}(t)&=-2\operatorname{Im}\rho_{jk}(t).
\end{align}

The remaining $N-1$ diagonal generators are
\begin{equation}
 \mathfrak S_l^{\mathrm d}
 =
 \frac{
 \displaystyle\sum_{j=1}^{l}|j\rangle\langle j|
 -l|l+1\rangle\langle l+1|
 }{\sqrt{2l(l+1)}},
\end{equation}
where $l=1,\ldots,N-1$, yielding
\begin{equation}
 a_l^{\mathrm d}(t)
 =
 \sqrt{\frac{2}{l(l+1)}}
 \left[
 \sum_{j=1}^{l}\rho_{jj}(t)
 -l\rho_{l+1,l+1}(t)
 \right].
\end{equation}

For a two-level system, these coordinates reduce to
\begin{equation}
\begin{split}
 a_x(t)&=2\operatorname{Re}\rho_{12}(t),\\
 a_y(t)&=-2\operatorname{Im}\rho_{12}(t),\\
 a_z(t)&=\rho_{11}(t)-\rho_{22}(t),
\end{split}
\end{equation}
describing the coherence dynamics and population
imbalance.

Let $\widehat a_k(t)$ denote the analytical prediction
of $a_k(t)$. The predicted RDM $\widehat{\rho}_{\mathrm S}(t)$
is obtained from Eq.~\eqref{eq:affine-recon} by
replacing $a_k(t)$ with $\widehat a_k(t)$.
This reconstruction preserves unit trace and
Hermiticity but does not guarantee positive
semidefiniteness. All predictions are evaluated
without positivity projection.

Although the RDM is independent of the choice of
normalized generator basis, different bases may
yield coefficient trajectories with different
analytical complexities. Consequently, the
identified structures and their predictive accuracy
may depend on the chosen basis. We employ the
generalized Gell-Mann basis throughout this work.

\subsection{Temporal modes and candidate expressions}
Let $u=t-t_0$ and $\bm h_\omega(u)=(\cos\omega u,\sin\omega u)^{\mathsf T}$. Table~\ref{tab:blocks} lists the elementary functions. Table~\ref{tab:safe_library} gives the candidate structures in the original library $\mathcal L_2$. An oscillator contributes two columns to the linear fit but counts as one mode. Each occurrence carries its own shape parameters unless explicitly shared across observables.
\begin{table}[ht]
\centering
\caption{Temporal blocks and their structural costs. The free intercept is included in every candidate.}
\label{tab:blocks}
\begin{tabular}{@{}c p{0.37\linewidth} l c c@{}}
\toprule
Block & What it represents & Function of $u$ & Shape parameters & Cost\\
\midrule
$E$ & Decay by the same fraction in equal time intervals & $\exp(-gu)$ & $g$ & 2\\
$R$ & Decay with a long tail proportional to $1/u$ at late times & $(1+\alpha u)^{-1}$ & $\alpha$ & 2\\
$P$ & An oscillation of constant amplitude & $\bm h_\omega(u)$ & $\omega$ & 3\\
$S$ & Exponential decay stretched ($p<1$) or compressed ($p>1$) in time & $\exp[-(gu)^p]$ & $g,p$ & 3\\
$A$ & Decay with a long tail whose falloff is set by $p$ & $(1+\alpha u)^{-p}$ & $\alpha,p$ & 3\\
$O$ & An oscillation with an exponentially decaying amplitude & $\exp(-gu)\bm h_\omega(u)$ & $g,\omega$ & 4\\
\bottomrule
\end{tabular}
\end{table}

The sine and cosine amplitudes determine the phase: $B\cos(\omega u)+C\sin(\omega u)=H\cos(\omega u-\phi)$, where $B=H\cos\phi$ and $C=H\sin\phi$. Thus observables with a common frequency may peak at different times. The block $P$ describes a persistent oscillation, while $O$ allows its amplitude to decay. In the two-mode expression $E+O$, the relaxation of the baseline and the attenuation of the oscillation have independently fitted rates.

\begin{table*}[t]
\centering
\caption{Candidate analytical structures in the original
SAFE library $\mathcal L_2$. Repeated modes have independent
shape parameters. The library contains one constant,
six single-mode, and five two-mode expressions.}
\label{tab:safe_library}
\begin{tabular}{@{}cllc@{}}
\toprule
Index & Structure & Analytical expression & Modes\\
\midrule
1 & Constant
& $b_0$ & 0\\

2 & $E$
& $b_0+b_1e^{-gu}$ & 1\\

3 & $R$
& $b_0+b_1(1+\alpha u)^{-1}$ & 1\\

4 & $P$
& $b_0+B\cos(\omega u)+C\sin(\omega u)$ & 1\\

5 & $S$
& $b_0+b_1e^{-(gu)^p}$ & 1\\

6 & $A$
& $b_0+b_1(1+\alpha u)^{-p}$ & 1\\

7 & $O$
& $b_0+e^{-gu}[B\cos(\omega u)+C\sin(\omega u)]$ & 1\\

8 & $E+P$
& $b_0+b_1e^{-gu}
+B\cos(\omega u)+C\sin(\omega u)$ & 2\\

9 & $P+R$
& $b_0+B\cos(\omega u)+C\sin(\omega u)
+b_1(1+\alpha u)^{-1}$ & 2\\

10 & $E+O$
& $b_0+b_1e^{-g_1u}
+e^{-g_2u}[B\cos(\omega u)+C\sin(\omega u)]$ & 2\\

11 & $O+R$
& $b_0+e^{-gu}[B\cos(\omega u)+C\sin(\omega u)]
+b_1(1+\alpha u)^{-1}$ & 2\\

12 & $P+P$
& $b_0+\displaystyle\sum_{m=1}^{2}
[B_m\cos(\omega_m u)+C_m\sin(\omega_m u)]$ & 2\\
\bottomrule
\end{tabular}
\end{table*}

A candidate expression specifies which of these modes may contribute to an observable. The benchmark search admits twelve expressions: a constant, the six individual modes in Table~\ref{tab:blocks}, and five pairs ($E+P$, $P+R$, $E+O$, $O+R$, and $P+P$). Every expression includes a constant offset. Thus $P+P$ allows two oscillations with independently fitted frequencies. The list is fixed before parameter estimation and is used at every fitting cutoff. It is obtained by enumerating combinations with replacement in order of increasing mode count, giving precedence to oscillator-containing pairs and then to lower summed mode cost, up to the twelve-expression limit.

\subsection{Amplitude and time-scale estimation for a given expression}
For a given expression, the rates, frequencies, and exponents determine the shapes of the modes. Once these parameters are specified, the amplitudes enter linearly. We exploit this separation when fitting each observable $a_k$ to the first $c$ observations.

We express each observable in units of its own variation over the fitted segment. With $u_i=t_i-t_0$, we use
\begin{equation}
 \mu_{kc}=\frac1c\sum_{i<c}a_k(t_i),\qquad
 s_{kc}^2=\frac1c\sum_{i<c}[a_k(t_i)-\mu_{kc}]^2,\qquad
 z_{ik}^{(c)}=\frac{a_k(t_i)-\mu_{kc}}{s_{kc}},
\end{equation}
where the sums begin at $i=0$. The normalization permits a common amplitude threshold across observables and prevents a large excursion in one observable from dominating a shared fit solely by its magnitude. Sampling noise also contributes to $s_{kc}$. If the segment is constant, its continuation is the observed constant and it supplies no information about a shared time scale.

For trial shape parameters $\bm\theta$, let $X_{im}=\phi_m(u_i;\bm\theta)$ be the value of fitting function $m$ at observation $i$, with $\phi_0=1$ for the offset. A damped oscillation contributes two columns with the same envelope, one sine and one cosine. A rapidly decaying column can have a much smaller norm over the sampled times than a persistent oscillation. We therefore scale each column before comparing the magnitudes of its fitted amplitudes:
\begin{equation}
 \begin{gathered}
 q_m=\begin{cases}
 \|X_{\cdot m}\|_2,&\|X_{\cdot m}\|_2\geq10^{-12},\\
 1,&\|X_{\cdot m}\|_2<10^{-12},
 \end{cases}
 \qquad U_{im}=X_{im}/q_m,\\
 \min_{\widetilde{\mathbf b}}\sum_{i<c}
 \Big[z_{ik}^{(c)}-\sum_m U_{im}\widetilde b_m\Big]^2 .
 \end{gathered}
 \label{eq:si_amplitudes}
\end{equation}
Starting with all columns, we remove contributions with $|\widetilde b_m|<10^{-4}$ and repeat the least-squares fit on the remaining columns. The offset is always retained. For an oscillator the threshold acts on $(\widetilde b_{\cos}^2+\widetilde b_{\sin}^2)^{1/2}$, so that a small sine or cosine projection alone cannot eliminate the wave. Iteration ends when the retained set stabilizes or after 20 iterations, followed by a final threshold.

Let $\widetilde b_m(\bm\theta)$ denote the resulting amplitudes. Each new trial $\bm\theta$ changes the sampled functions and requires a new amplitude fit. The standardized residual and the objective used to estimate the shape are
\begin{align}
 r_{ik}(\bm\theta)&=\sum_m U_{im}(\bm\theta)\widetilde b_m(\bm\theta)-z_{ik}^{(c)},\\
 \mathcal L_k^{(c)}(\bm\theta)&=\sum_{i<c}\left[\sqrt{1+r_{ik}(\bm\theta)^2}-1\right].
 \label{eq:si_shape}
\end{align}
This soft-$\ell_1$ loss gives approximately quadratic penalties near zero and approximately linear penalties for large residuals. The bounded nonlinear search retains the successful fit of lowest loss among its starts. Restoring the original scale yields the continuation for candidate $j$,
with the dependence of the fitted shape and amplitudes on $k$, $j$, and $c$
left implicit:
\begin{equation}
 f_{kj}^{(c)}(t)=\mu_{kc}+s_{kc}\sum_m
 \frac{\widetilde b_m}{q_m}\,\phi_m(t-t_0;\bm\theta).
\end{equation}
The same mean, scale, and column divisors apply at every prediction time. Table~\ref{tab:worked_fit} illustrates the calculation for one trial shape.

\begin{table}[htbp]
\centering
\caption{From eight observations to a one-step forecast for the two-mode candidate $E+P$ (exponential relaxation plus a persistent oscillation). The observations are synthetic and illustrate one amplitude fit at fixed trial values $g=\ln 2$ and $\omega=\pi/2$ in the chosen time units. The four columns represent the offset, the decay $2^{-u}$, and the two quadratures $\cos(\pi u/2)$ and $\sin(\pi u/2)$. Entries are rounded after fitting.}
\label{tab:worked_fit}
\small
\begin{tabular}{@{}rrrrrrr@{}}
\toprule
\multicolumn{7}{l}{\textbf{(a) Standardize the observable and sample the candidate functions}}\\
$u$ & Observed $a_k$ & Standardized $z$ & $1$ & $2^{-u}$ & $\cos(\pi u/2)$ & $\sin(\pi u/2)$\\
\midrule
0 & 0.8400 & 2.2584 & 1.0000 & 1.0000 & 1.0000 & 0\\
1 & 0.5000 & 0.1273 & 1.0000 & 0.5000 & 0 & 1.0000\\
2 & 0.3600 & -0.7502 & 1.0000 & 0.2500 & -1.0000 & 0\\
3 & 0.5000 & 0.1273 & 1.0000 & 0.1250 & 0 & -1.0000\\
4 & 0.5400 & 0.3780 & 1.0000 & 0.0625 & 1.0000 & 0\\
5 & 0.3500 & -0.8129 & 1.0000 & 0.0312 & 0 & 1.0000\\
6 & 0.2850 & -1.2203 & 1.0000 & 0.0156 & -1.0000 & 0\\
7 & 0.4625 & -0.1077 & 1.0000 & 0.0078 & 0 & -1.0000\\
\midrule
\multicolumn{3}{r}{Column norm $q_m$} & 2.8284 & 1.1547 & 2.0000 & 2.0000\\
\bottomrule
\end{tabular}

\medskip
\begin{tabular}{@{}rrrrrr@{}}
\toprule
\multicolumn{6}{l}{\textbf{(b) Scale each column and fit the four amplitudes together}}\\
$u$ & Offset & Decay & Cosine & Sine & Fitted $\widehat z$\\
\midrule
0 & 0.3536 & 0.8660 & 0.5000 & 0 & 2.2584\\
1 & 0.3536 & 0.4330 & 0 & 0.5000 & 0.1273\\
2 & 0.3536 & 0.2165 & -0.5000 & 0 & -0.7502\\
3 & 0.3536 & 0.1083 & 0 & -0.5000 & 0.1273\\
4 & 0.3536 & 0.0541 & 0.5000 & 0 & 0.3780\\
5 & 0.3536 & 0.0271 & 0 & 0.5000 & -0.8129\\
6 & 0.3536 & 0.0135 & -0.5000 & 0 & -1.2203\\
7 & 0.3536 & 0.0068 & 0 & -0.5000 & -0.1077\\
\midrule
$\widetilde b_m$ & -1.4127 & 2.3160 & 1.5043 & -0.7522 &\\
\bottomrule
\end{tabular}

\medskip
\begin{tabular}{@{}lrrrrr@{}}
\toprule
\multicolumn{6}{l}{\textbf{(c) Add the fitted contributions in the original units}}\\
Time & Offset & Decay & Cosine & Sine & Total $\hat a_k$\\
\midrule
$u=0$ (fit) & 0.40 & 0.32 & 0.12 & 0 & 0.84\\
$u=1$ (fit) & 0.40 & 0.16 & 0 & $-0.06$ & 0.50\\
$u=8$ (forecast) & 0.40 & 0.00125 & 0.12 & 0 & 0.52125\\
\bottomrule
\end{tabular}
\end{table}

In Table~\ref{tab:worked_fit}(a), we subtract the mean $\mu=0.4797$ of the eight observations and divide by their population standard deviation $s=0.1595$ (rounded). For example, the observation at $u=0$ becomes $z=(0.84-\mu)/s=2.2584$. In panel (b), each function value is divided by its own column norm from panel (a). Thus the first decay entry becomes $1/1.1547=0.8660$. The fitted $\widehat z$ in each row is the sum of its four scaled entries multiplied by their respective amplitudes $\widetilde b_m$ in the bottom row. The decay amplitude has magnitude $2.3160$ and the paired cosine and sine amplitudes have combined magnitude $1.6819$. Both exceed the pruning threshold $10^{-4}$, so the refit retains both modes. Changing a trial rate or frequency changes the corresponding columns and requires a new amplitude fit.

To obtain panel (c), each amplitude on the original function scale is $s\widetilde b_m/q_m$, with $\mu$ added to the offset. The resulting curve is
\[
 \hat a_k(t)=0.40+0.32\,2^{-u}+0.12\cos(\pi u/2)-0.06\sin(\pi u/2).
\]
At $u=8$, the fitted decay contributes $0.32/256$ and the oscillation contributes $0.12$. Their sum with the baseline gives $0.52125$. Only the eight observations at $u=0,\ldots,7$ enter the fit or either normalization.

\paragraph{Search ranges and initialization.}
Several starting points allow different decay times or oscillation periods to be explored when the observed segment is short. Each start is allowed up to 1500 evaluations.

For prefix duration $\tau=\max(t_{c-1}-t_0,10^{-8})$, the numerical rate bounds are $[0,\max(5,20/\tau)]$ for $g$ and $\alpha$, and the angular-frequency bounds are $[10^{-12},\max(20,20\pi/\tau)]$. Exponents lie in $[0.2,2.5]$. The following initialization rules apply in the numerical time units of the input:
\begin{itemize}
\item Exponential and rational rates start from the grid $(0.001,0.005,0.01,0.05,0.1,0.2,0.5,1)$. Algebraic tails combine this grid with $p=0.5,1,2$; stretched exponentials combine its first five entries with $p=0.5,1,1.5$.
\item For at least eight samples, up to three nonzero Fourier frequencies of largest magnitude are obtained from the centered prefix using its median time spacing and converted to angular frequencies. These precede generic guesses $(0.1,0.5,1,2,5,10)$ in a deduplicated list capped at six. Shorter prefixes use the generic list. Damped oscillators combine the frequency guesses with rates $0,0.1,1$.
\item The per-block guesses form a Cartesian product. Up to three starts are taken at evenly spaced integer indices in its flattened ordering and clipped to the bounds. The successful start of lowest robust cost is retained.
\end{itemize}

\subsection{Independent and shared fits}
Each structure is fitted independently to every channel. A single block with nonlinear parameters also admits a group fit in which all group members share the entire shape vector. For example, if two observables respond to the same oscillation, both histories can constrain its frequency even when the oscillation is weak in one of them. Channel-specific amplitudes and intercepts accommodate differences in magnitude, phase, and baseline. The optimizer concatenates the varying channels' residuals after division by their standardized prefix standard deviations (floored at $10^{-8}$). Under the benchmark's standardization each varying channel has unit variance up to roundoff. The shared search interleaves the proposed starts from group members, skips duplicates, and retains the same three-start budget.

For two through six channels, the search tests every pair and the complete group, omitting duplicate groups. For more than six channels the earliest training prefix is interpolated onto an equally spaced grid of the same length. Centered Fourier magnitudes with the zero-frequency bin removed are normalized to unit Euclidean norm for nonzero spectra. Testing all pairs would require a number of group fits that grows quadratically with the number of observables. We therefore use overlap in spectral magnitude to identify plausible partners even when their oscillations differ in phase. Each channel nominates two partners by spectral cosine similarity. Distinct nominated pairs and the full group are then tested. For each observable, the independent candidates compete with the shared candidates from every tested group containing it, under the selection rule below. For example, a pair fit may supply the selected frequency for one member while the other selects an independent expression. The two forecasts use the same fitted frequency when both select the same pair fit.

\subsection{Validation, model selection and refitting}
Two expressions that fit the early oscillations equally well can predict different phases later in the same record. We compare their continuations at several cutoffs within the observed history. Each cutoff uses the same library, but the means, scales, amplitudes, and shape parameters are estimated anew from the observations preceding it. A term may therefore survive thresholding at one cutoff and disappear at another. All parameters remain fixed while the fitted expression predicts the rest of that record through $T_L$.

The cutoff rule is
\begin{equation}
 \begin{split}
 c_*&=\min(N_{\mathrm{obs}}-1,\max(4,\lfloor0.8N_{\mathrm{obs}}\rfloor)),\\
 \mathcal C&=\{\max(4,\lfloor q c_*\rfloor):q=0.625,0.8125,1\}.
 \end{split}
 \label{eq:si_cutoffs}
\end{equation}
At each cutoff, the first $c$ observations supply all parameter estimates; validation begins at $t_c$ and ends at $T_L$. For observable $k$, let $\mathcal C_k=\{c\in\mathcal C:s_{kc}>0\}$. When this set is nonempty, the standardized validation loss for candidate $j$ is
\begin{align}
 w_{ic}&=\frac{t_i-t_{c-1}}{\sum_{\ell=c}^{N_{\mathrm{obs}}-1}(t_\ell-t_{c-1})},\\
 E_{kj}&=\frac{1}{|\mathcal C_k|}\sum_{c\in\mathcal C_k}
 \sum_{i=c}^{N_{\mathrm{obs}}-1}w_{ic}
 \left[\frac{f_{kj}^{(c)}(t_i)-a_k(t_i)}{s_{kc}}\right]^2 .
 \label{eq:si_loss}
\end{align}
Here $a_k(t_i)$ is the observed value and $f_{kj}^{(c)}(t_i)$ is its prediction in physical units from candidate $j$ fitted to the first $c$ observations. We divide their difference by $s_{kc}$, the standard deviation of observable $k$ over those $c$ observations. The weight $w_{ic}$ is proportional to the elapsed time since the last fitted observation at $t_{c-1}$. The index $\ell$ runs over all validation times for that cutoff, making the weights sum to one. Later predictions thus carry greater weight within each cutoff, while the cutoffs in $\mathcal C_k$ contribute equally to $E_{kj}$. If a population stays at 0.50 throughout a fitting segment and reaches 0.60 at the next observation, every candidate predicts 0.50 and incurs a squared error of 0.01 at that time. This error enters the validation record in squared physical units. Since the fitting segment has zero variance, the cutoff is omitted from both the sum and the count in $E_{kj}$ for that observable alone. If $\mathcal C_k$ is empty, neither $E_{kj}$ nor the selection score is defined. SAFE then uses the constant expression and estimates its offset from the complete observed history in the final fit. Thus observations that first change after the last fitting cutoff still contribute to that offset.

At the latest prefix, $A_{kj}$ counts the intercept plus active blocks and $Q_j$ counts proposed nonlinear parameters. The complexity $C_{kj}$ and ranking score $J_{kj}$ are
\begin{align}
 C_{kj}&=1+\sum_{\ell}\kappa_{j\ell}+Q_j+A_{kj},\\
 J_{kj}&=\log(E_{kj}+10^{-12})+0.002(C_{kj}+A_{kj}),
\end{align}
where $\ell$ runs over the proposed temporal blocks, with costs
$\kappa_{j\ell}$ from Table~\ref{tab:blocks}. The active count includes the intercept even when its amplitude is zero. All candidates within $\log(1.05)$ of the minimum score for a channel are retained. They are ordered by increasing $C_{kj}$ and then by increasing $J_{kj}$; the first candidate supplies the selected forecast.

Once selection is complete, we refit each retained expression using all observations through $T_L$, including those that supplied the validation errors. Shared fits are reused for members of the same group and structure. If the full-history fit fails, the corresponding latest-prefix model is used. At each requested time the selected expression gives the point forecast, while the minimum and maximum across retained candidates give the componentwise range. Their separation shows how far expressions with similar validation scores diverge on extrapolation. Several expressions can share a systematic error, so even a narrow range has no assigned coverage probability.
For example, in the asymmetric spin--boson benchmark with $T_L\Delta=2.5$,
at a lead $t-T_L=0.8/\Delta$ the spread measured by
$\tfrac12\|\mathbf a_{\max}(t)-\mathbf a_{\min}(t)\|_2$, where the extrema
are taken separately for each Bloch coefficient, is $8.53\times10^{-6}$,
while the actual matrix error against HEOM is $D(t)=0.0518$
[Eq.~\eqref{eq:si_heom_matrix_deviation}].
Flags for nonfinite predictions or large excursions are evaluated after selection. For descriptive purposes, the descriptive mean squared error averages the unweighted fold errors in squared physical units. Model selection uses the standardized, lead-weighted error in Eq.~\eqref{eq:si_loss}.

In the optional screening study, only candidates that pass the prescribed conditioning or cancellation limits on every varying fitting segment enter this ranking. If the selected expression fails the full-history check, the remaining candidates are ranked again. Section~\ref{sec:conditioning_screen} defines both limits and compares their effects on the forecasts.

\paragraph{Illustrative example of structure selection and refitting.}
To illustrate the procedure, consider ten synthetic observations
generated from
\begin{equation}
 a(t_i)=0.20+0.64\,2^{-i},
 \qquad t_i=i,\quad i=0,\ldots,9.
\end{equation}
The sampled values are
\[
\begin{array}{c|ccccc}
t_i & 0 & 1 & 2 & 3 & 4\\ \hline
a(t_i) & 0.84 & 0.52 & 0.36 & 0.28 & 0.24\\[2pt]
t_i & 5 & 6 & 7 & 8 & 9\\ \hline
a(t_i) & 0.22 & 0.21 & 0.205 & 0.2025 & 0.20125
\end{array}
\]
Only the sampled times and values are supplied to the
algorithm; the underlying analytical expression is unknown
to the search.

\medskip
\noindent\textit{(i) Training and validation partitions.}
For $N_{\mathrm{obs}}=10$, the cutoff rule gives
$c_*=8$ and $\mathcal C=\{5,6,8\}$.
The corresponding chronological partitions are
\[
\begin{array}{c|c|c}
\text{Cutoff} & \text{Training times} & \text{Validation times}\\
\hline
c=5 & 0,\ldots,4 & 5,\ldots,9\\
c=6 & 0,\ldots,5 & 6,\ldots,9\\
c=8 & 0,\ldots,7 & 8,9
\end{array}
\]
At each cutoff, the parameters of every candidate are
identified independently using only the training observations.
The remaining observations are used exclusively to assess
the resulting analytical continuation.

\medskip
\noindent\textit{(ii) Parameter identification.}
For simplicity, consider two members of the candidate
library: a constant and an ordinary exponential,
\begin{align}
 f_{\mathrm{const}}(t)&=b_0,\\
 f_{\mathrm E}(t)&=b_0+b_1e^{-gt}.
\end{align}
At the first cutoff ($c=5$), the constant candidate
returns the mean of the training observations,
\[
 b_0=\frac{0.84+0.52+0.36+0.28+0.24}{5}
 =0.448.
\]
For the exponential candidate, the linear amplitudes
$b_0$ and $b_1$ are determined for each trial value
of the nonlinear decay rate $g$.
Two illustrative evaluations are
\[
\begin{array}{c|rrc}
g & b_0 & b_1 & \text{Shape loss}\\
\hline
0.2   & -0.3067 & 1.0821 & 0.15284\\
\ln 2 &  0.2000 & 0.6400 & \simeq 0
\end{array}
\]
where the amplitudes are reported in the original
observable units. The nonlinear optimization therefore
recovers the decay rate $g=\ln 2$ to numerical precision
for this synthetic example.

\medskip
\noindent\textit{(iii) Predictive validation.}
The identified expressions are evaluated at the withheld
times without further parameter adjustment.
For $c=5$, the constant candidate predicts $0.448$
at every validation time, whereas the exponential
candidate reproduces the withheld observations.

The training standard deviation is $s_{k5}=0.21821$,
and the normalized time weights are
$(1,2,3,4,5)/15$.
For example, the first withheld observation,
$a(5)=0.220$, contributes
\[
 \frac{1}{15}
 \left(\frac{0.448-0.220}{0.21821}\right)^2
 =0.0728
\]
to the standardized validation error.
The contributions from all five validation observations
are listed below.
\[
\begin{array}{c|ccc}
t_i & a(t_i) & w_{i5} &
w_{i5}\left(\dfrac{f_{\mathrm{const}}(t_i)-a(t_i)}
{s_{k5}}\right)^2\\[4pt]
\hline
5 & 0.22000 & 1/15 & 0.0728\\
6 & 0.21000 & 2/15 & 0.1586\\
7 & 0.20500 & 3/15 & 0.2480\\
8 & 0.20250 & 4/15 & 0.3375\\
9 & 0.20125 & 5/15 & 0.4262\\
\hline
 & & 1 & 1.2432
\end{array}
\]
The larger weights assigned to later observations
emphasize predictive accuracy at longer forecast leads.

Repeating the procedure for $c=6$ and $c=8$ gives
the following cutoff errors and their arithmetic mean,
$E_{kj}$:
\[
\begin{array}{lcccc}
\text{Candidate} & c=5 & c=6 & c=8 & E_{kj}\\
\hline
\text{Constant} & 1.2432 & 0.9116 & 0.5802 & 0.9117\\
\text{Exponential} & <10^{-14} & <10^{-14}
                   & <10^{-14} & <10^{-14}
\end{array}
\]

\medskip
\noindent\textit{(iv) Analytical structure selection.}
In the complete twelve-candidate search, the structures
$\mathrm E$, $\mathrm S$, $\mathrm E+\mathrm P$, and
$\mathrm E+\mathrm O$ fall within the prescribed
tolerance of the minimum complexity-penalized score.
Among these near-optimal candidates, the ordinary
exponential $\mathrm E$ has the lowest structural
complexity and is therefore selected.
This avoids introducing additional temporal modes
or shape parameters that are not required by the
observed dynamics.

\medskip
\noindent\textit{(v) Full-history refinement and extrapolation.}
Following structure selection, the parameters of the
selected exponential are identified again using all
ten observations, yielding
\[
 b_0=0.20,\qquad b_1=0.64,\qquad g=\ln 2.
\]
The resulting analytical continuation is
\begin{equation}
 \widehat a(t)=0.20+0.64e^{-(\ln 2)t},
 \qquad t>9.
\end{equation}
The first unobserved value is consequently
\[
 \widehat a(10)=0.20+0.64\,2^{-10}
 =0.200625.
\]
Predictions at subsequent times are obtained by direct
evaluation of the same expression, without recursive
time stepping.

This example illustrates the distinction between
parameter identification and analytical structure
selection. The internal training windows determine
the candidate parameters, the validation windows
determine the preferred analytical structure, and
the complete learning window determines its final
parameters.

\clearpage
\section{Single-trajectory spin--boson extrapolation}
\label{sec:si_heom_benchmark}

\subsection{Reference trajectories and SAFE settings}
\label{subsec:si_safe_heom_protocol}

In Fig.~1 of the main text, we used symmetric and asymmetric spin--boson trajectories from
QD3SET-1~\cite{ullah2023qd3set}, calculated using the hierarchical
equations of motion (HEOM). Both systems have $\gamma/\Delta=10$,
$\hbar=1$, and initial state $\rho_{\mathrm S}(0)=|1\rangle\langle1|$.
The remaining parameters $(\varepsilon/\Delta,\eta/\Delta,\beta\Delta)$
are $(0,0.1,1)$ and $(1,0.2,0.75)$, respectively. Each reference
contains 401 samples at $t_i=i\delta t$ ($i=0,\ldots,400$), with
$\delta t=0.05/\Delta$. Both methods use the same three real Bloch
coefficients (Sec.~\ref{subsec:suN_expansion}), with
$\mathbf a(0)=(0,0,1)^{\mathsf T}$, and reconstruct the RDM using
Eq.~\eqref{eq:affine-recon}. No positivity projection is applied.

SAFE uses the twelve structures of $\mathcal L_2$
(Table~\ref{tab:safe_library}) and the parameter-identification and
structure-selection procedure of Sec.~\ref{sec:safe_method}.
In the independent search, each coefficient is treated separately.
The sharing-enabled search additionally tests the single-mode
structures for the groups $\{a_x,a_y\}$, $\{a_x,a_z\}$,
$\{a_y,a_z\}$, and $\{a_x,a_y,a_z\}$, sharing nonlinear shape
parameters but retaining individual linear amplitudes and offsets.
Two-mode candidates are optimized independently. The optional
screening criteria in Sec.~\ref{sec:conditioning_screen} are not
imposed in the baseline calculations.

For a learning duration $T_L$, the record contains $N_{\mathrm{obs}}=1+T_L/\delta t$ observations.
At $T_L=5/\Delta$, the 101 observations give $c_*=80$ and
$\mathcal C=\{50,65,80\}$ according to Eq.~\eqref{eq:si_cutoffs}.
The chronological partitions, also used for the long short-term memory (LSTM) network, are
\begin{center}
\begin{tabular}{@{}rrrr@{}}
\toprule
$c$ & Training endpoint $t_{c-1}\Delta$ & First validation time $t_c\Delta$ & Validation samples\\
\midrule
50 & 2.45 & 2.50 & 51\\
65 & 3.20 & 3.25 & 36\\
80 & 3.95 & 4.00 & 21\\
\bottomrule
\end{tabular}
\end{center}
All three coefficients have nonzero variance at these cutoffs.
The same cutoff rule is applied to each learning duration in
Sec.~\ref{sec:si_learning_duration}.

At $T_L\Delta=5$, the full-history bounds in Sec.~\ref{sec:safe_method} give upper limits of $5\Delta$ for decay rates and $20\Delta$ for angular frequencies.

Both SAFE searches select $E+O$ for all six coefficient trajectories
at $T_L=5/\Delta$. Following full-history refinement, the selected
expressions are evaluated directly at the 300 withheld samples,
$i=101,\ldots,400$. Neither the physical parameters of the model
nor future HEOM values enter the analytical search. The selected
parameters and the effect of restricting the analytical form are
examined below.

\subsection{Autoregressive comparator}
\label{subsec:si_lstm_comparator}

\paragraph{Training sequences and objective.}
To compare our SAFE approach with machine learning, the LSTM network serves as the autoregressive comparator, following earlier applications to open quantum dynamics~\cite{lin2021simulation,lin2022automatic}.
For a prefix of $c$ observations, each Bloch coefficient is
standardized using its prefix mean $\mu_{kc}$ and population
standard deviation $s_{kc}$, as in Sec.~S1. The scaling divisor
$\widetilde s_{kc}$ equals $s_{kc}$ for varying coefficients and one for
constant coefficients. The standardized Bloch vector at $t_i$ is
$\mathbf z_i^{(c)}$, with entries
$z_{ik}^{(c)}=[a_k(t_i)-\mu_{kc}]/\widetilde s_{kc}$. For a lookback of $L$ vectors,
the $c-L$ overlapping input--target pairs are
\begin{equation}
 \mathbf X_i^{(c)}=(\mathbf z_{i-L}^{(c)},\ldots,\mathbf z_{i-1}^{(c)}),
 \qquad \mathbf y_i^{(c)}=\mathbf z_i^{(c)},
 \quad i=L,\ldots,c-1.
\end{equation}
Each input has dimensions $L\times3$ and is processed with a fresh
recurrent state. For the network map $\mathcal M_{\bm\vartheta}$,
the one-step loss minimized with Adam is
\begin{equation}
 \mathcal L_{\rm LSTM}^{(c)}(\bm\vartheta)
 =\frac{1}{3(c-L)}\sum_{i=L}^{c-1}
 \|\mathcal M_{\bm\vartheta}(\mathbf X_i^{(c)})-\mathbf z_i^{(c)}\|_2^2.
 \label{eq:si_lstm_training_loss}
\end{equation}
Training sequences contain observed rather than predicted vectors.

\paragraph{Architectures and optimization.}
We test one recurrent layer with 16, 32, or 64 units and two
stacked recurrent layers with 16 or 32 units per layer. Each
architecture has a 16-unit dense readout with hyperbolic tangent
activation and three linear outputs; dropout is zero. The two
lookbacks $L=7$ and 15 give ten architecture--lookback combinations.
The batch size is 16, and the learning rate starts at 0.003 and
is halved after epochs 20 and 40. Validation is performed at epoch
1 and every fifth epoch through epoch 60, with early stopping after
20 epochs without an improved validation checkpoint. Seed 2026 is
used for model selection.

\paragraph{Recursive validation.}
The network is selected according to multistep rather than one-step
accuracy, using the same cutoffs $\mathcal C$ as SAFE and requiring
$L<\min_{c\in\mathcal C}c$. With fixed network weights, predictions
are generated recursively from the final $L$ observed vectors:
\begin{align}
 \mathbf v_i^{(c)}&=\begin{cases}
 \mathbf z_i^{(c)},&i<c,\\
 \widehat{\mathbf z}_i^{(c)},&i\geq c,
 \end{cases}\\
 \widehat{\mathbf z}_i^{(c)}&=\mathcal M_{\bm\vartheta}
 (\mathbf v_{i-L}^{(c)},\ldots,\mathbf v_{i-1}^{(c)}),
 \qquad i\geq c.
 \label{eq:si_lstm_recursive}
\end{align}
Only the predictions at $i=c,\ldots,N_{\mathrm{obs}}-1$ enter
validation. The recursion feeds back predictions throughout this interval. With the prefix-based
standardization applied also to the validation targets, the
recursive score used in the implementation is
\begin{equation}
 E_{\mathrm{LSTM}}
 =\frac{1}{3|\mathcal C|}\sum_{c\in\mathcal C}\sum_{k:s_{kc}>0}
 \sum_{i=c}^{N_{\mathrm{obs}}-1}w_{ic}
 \left[\frac{\widehat a_k^{(c)}(t_i)-a_k(t_i)}{s_{kc}}\right]^2.
 \label{eq:si_lstm_validation}
\end{equation}
Here $\widehat a_k^{(c)}(t_i)$ is the recursive prediction in the original
Bloch-coordinate units. The lead weights are those in Eq.~\eqref{eq:si_loss}. A constant channel would contribute zero to that cutoff's three-channel average. All three channels vary at every cutoff in these benchmarks. Architecture, lookback, and epoch are chosen
by minimizing this score over the evaluated checkpoints, without
an additional complexity penalty.

\paragraph{Final forecasts and architecture comparison.}
Each final fit uses all $N_{\mathrm{obs}}$ observations, their
normalization statistics, and the selected epoch count. The recursion
in Eq.~\eqref{eq:si_lstm_recursive} then applies with
$c=N_{\mathrm{obs}}$ at future sample indices $i\geq N_{\mathrm{obs}}$.
The predictions in the original Bloch-coordinate units are
\[
 \widehat a_k(t_i)=\mu_{k,N_{\mathrm{obs}}}
 +\widetilde s_{k,N_{\mathrm{obs}}}\widehat z_{ik}^{(N_{\mathrm{obs}})}.
\]
For the $T_L=5/\Delta$ benchmark in the Letter,
errors are averaged after scoring the three individual refits
(seeds 2026--2028); the plotted trajectory uses seed 2026.
The learning-duration sweep in S3 instead uses ten refits.

Table~\ref{tab:lstm_selected} gives the retrospective forecast mean absolute error (MAE)
for each of the five architectures at seven learning durations.
At $T_L\Delta=5$, recursive validation selects two 32-unit layers
for both systems, with $(L,\mathrm{epoch})=(7,60)$ and $(15,10)$,
respectively. The single 64-unit architecture has slightly lower
held-out errors at this duration, but selecting it using those
errors would require access to the future reference. The bold
entries identify the validation-selected comparator used in the
Letter, not the lowest retrospective forecast error.

\begin{table}[!ht]
\caption{RDM MAE over the full remaining HEOM record ($T_L<t\leq20/\Delta$), averaged over three seeds for each recurrent architecture. Column headings give the number of LSTM layers and units per layer. Bold entries identify the architecture of lowest recursive validation error. The last two columns give its input lookback and refit epoch.}
\label{tab:lstm_selected}
\centering
\small
\begin{tabular}{@{}lrrrrrrrr@{}}\toprule
System & $T_L\Delta$ & $1\times16$ & $1\times32$ & $1\times64$ & $2\times16$ & $2\times32$ & $L$ & Epoch\\
\midrule
Symmetric & 2.5 & 0.2464 & 0.2499 & \textbf{0.3016} & 0.2414 & 0.2590 & 7 & 60 \\
Symmetric & 5 & 0.2092 & 0.1658 & 0.1563 & 0.1916 & \textbf{0.1578} & 7 & 60 \\
Symmetric & 7.5 & 0.1616 & 0.1540 & 0.1383 & 0.1304 & \textbf{0.1456} & 7 & 60 \\
Symmetric & 10 & 0.0568 & 0.0462 & \textbf{0.0410} & 0.0418 & 0.0345 & 15 & 60 \\
Symmetric & 12.5 & \textbf{0.0346} & 0.0230 & 0.0204 & 0.0193 & 0.0253 & 15 & 30 \\
Symmetric & 15 & 0.0130 & 0.0372 & \textbf{0.0118} & 0.0142 & 0.0147 & 7 & 60 \\
Symmetric & 17.5 & 0.0058 & 0.0134 & 0.0057 & 0.0075 & \textbf{0.0025} & 7 & 25 \\
Asymmetric & 2.5 & 0.2419 & 0.2410 & \textbf{0.2367} & 0.2461 & 0.2392 & 15 & 35 \\
Asymmetric & 5 & 0.1258 & 0.1080 & 0.0952 & 0.1107 & \textbf{0.1029} & 15 & 10 \\
Asymmetric & 7.5 & 0.0813 & 0.0840 & 0.0867 & 0.0662 & \textbf{0.0611} & 7 & 60 \\
Asymmetric & 10 & 0.0678 & 0.0345 & \textbf{0.0351} & 0.0348 & 0.0343 & 15 & 60 \\
Asymmetric & 12.5 & 0.0256 & 0.0196 & \textbf{0.0207} & 0.0205 & 0.0189 & 15 & 60 \\
Asymmetric & 15 & 0.0153 & 0.0137 & 0.0513 & 0.0111 & \textbf{0.0121} & 7 & 60 \\
Asymmetric & 17.5 & 0.0074 & 0.0047 & 0.0514 & \textbf{0.0058} & 0.0056 & 15 & 60 \\
\bottomrule
\end{tabular}
\end{table}

\subsection{Prediction-error metrics}
\label{subsec:si_prediction_metrics}

For the two-level systems, define
$\mathbf x(t)=(\rho_{11},\rho_{22},\operatorname{Re}\rho_{12},
\operatorname{Im}\rho_{12})^{\mathsf T}$ and
$e_{ih}=\widehat x_h(t_i)-x_h^{\mathrm{ref}}(t_i)$, where the $m$ forecast
samples start at $i=N_{\mathrm{obs}}$. The mean and maximum componentwise errors are
\begin{align}
 \mathrm{MAE}_{\rho}&=\frac{1}{4m}\sum_{i=N_{\mathrm{obs}}}^{N_{\mathrm{obs}}+m-1}
 \sum_{h=1}^{4}|e_{ih}|,\\
 e_{\max}&=\max_{i,h}|e_{ih}|.
 \label{eq:si_max_error}
\end{align}
For $T_L\Delta=5$ and $T_F\Delta=15$, $m=300$. Errors for LSTM
are evaluated separately for each refit before averaging.
The basis-independent matrix deviation in the Letter is measured
against the reference RDM $\rho_{\mathrm S}^{\mathrm{ref}}(t)$,
which is the HEOM result for this benchmark:
\begin{equation}
 D(t)=\tfrac12\|\widehat{\rho}_{\mathrm S}(t)-\rho_{\mathrm S}^{\mathrm{ref}}(t)\|_1.
 \label{eq:si_heom_matrix_deviation}
\end{equation}
In the two-level representation, the difference of the matrices
is $\delta\mathbf a\cdot\boldsymbol\sigma/2$, with eigenvalues
$\pm\|\delta\mathbf a\|_2/2$, where
$\delta\mathbf a=\widehat{\mathbf a}-\mathbf a^{\mathrm{ref}}$. Thus
\begin{equation}
 D(t)=\tfrac12\|\delta\mathbf a(t)\|_2.
 \label{eq:si_qubit_matrix_deviation}
\end{equation}
This identity holds even for nonpositive predictions; $D$ is the
trace distance only when both matrices are physical density operators.
All predicted matrices enter the error calculations.

\subsection{Contribution of analytical structure selection}
\label{subsec:si_structure_ablation}

To isolate the role of structure selection from the use of an
analytical representation, we compare SAFE with an oscillator
having a fixed center,
\begin{equation}
 f_{\rm O}(t)=b_0+e^{-g_2u}[B\cos(\omega u)+C\sin(\omega u)],
 \qquad u=t-t_0.
 \label{eq:si_restricted_oscillator}
\end{equation}
Its five parameters are identified independently for each coefficient
from the observed history. This control sets $b_1=0$ in the $E+O$
structure selected by SAFE,
\begin{equation}
 \begin{split}
 f_{\rm E+O}(t)={}&b_0+b_1e^{-g_1u}\\
 &+e^{-g_2u}[B\cos(\omega u)+C\sin(\omega u)].
 \end{split}
 \label{eq:si_ablation_eo}
\end{equation}
The additional exponential permits relaxation of the oscillation
center independently of the oscillatory envelope. As shown in
Table~\ref{tab:si_heom_ablation}, this reduces the forecast MAE by
factors of approximately 55 and 20 for the symmetric and asymmetric
systems. Independent and sharing-enabled searches give identical
predictions in both cases; no two-mode parameters are shared.
The improvement is therefore attributable to the selected analytical
structure rather than parameter sharing in these benchmarks.

\begin{table}[htbp]\centering
\caption{Errors over $5<t\Delta\leq20$. The oscillator control fits its offset, quadrature amplitudes, frequency, and damping independently for each observable. For the validation-selected LSTM, each column averages the indicated metric over seeds 2026--2028.}
\label{tab:si_heom_ablation}
\begin{tabular}{lrrrr}\toprule
 & \multicolumn{2}{c}{Symmetric} & \multicolumn{2}{c}{Asymmetric}\\
 & $\mathrm{MAE}_\rho$ & $e_{\max}$ & $\mathrm{MAE}_\rho$ & $e_{\max}$\\\midrule
Oscillator with constant center & .00961 & .0766 & .204 & .401\\
SAFE, independent & .000174 & .000913 & .0104 & .0451\\
SAFE, sharing allowed & .000174 & .000913 & .0104 & .0451\\
Autoregressive LSTM & .158 & .426 & .103 & .215\\\bottomrule
\end{tabular}\end{table}

\subsection{Interpretation of the identified analytical contributions}

Table~\ref{tab:heom_modes} lists the full-window $E+O$ parameters
in the original Bloch-coordinate units. In the symmetric system,
$a_y$ and $a_z$ have nearly identical oscillation frequencies
($\omega/\Delta\simeq1.9755$) and damping rates
($g_2/\Delta\simeq0.0531$), with different quadrature amplitudes
reflecting their phase difference. The real-coherence coordinate
$a_x$ is dominated by its relaxing baseline. In the asymmetric
system, the population imbalance contains substantial baseline
relaxation as well as a damped oscillation. This illustrates why
a fixed center is particularly restrictive for biased dynamics.
The fitted rates and frequencies describe the identified functions;
they are not independently established microscopic parameters.
Full-precision fitted coefficients are needed to reconstruct a forecast when large terms nearly cancel. In particular, rates at the upper search bound $5\Delta$ should
not be interpreted as uniquely resolved physical rates.

\begin{table}[htbp]\centering\small
\caption{Full-history SAFE fits in the original Bloch-coordinate units. Rates and angular frequencies are in units of $\Delta$. Values are rounded for display.}\label{tab:heom_modes}
\setlength{\tabcolsep}{3pt}\begin{tabular}{llrrrrrrr}\toprule
System & & $b_0$ & $b_1$ & $g_1/\Delta$ & $g_2/\Delta$ & $\omega/\Delta$ & $B$ & $C$\\\midrule
Symmetric & $a_x$ & $-0.74547$ & $0.75969$ & $0.10036$ & $5$ & $1.6482$ & $-0.014372$ & $0.012821$\\
Symmetric & $a_y$ & $-3.2715\!\times\!10^{-5}$ & $0.0098528$ & $5$ & $0.053119$ & $1.9755$ & $-0.0097944$ & $-0.99256$\\
Symmetric & $a_z$ & $1.6620\!\times\!10^{-5}$ & $-0.0042074$ & $5$ & $0.053079$ & $1.9755$ & $1.0043$ & $0.016149$\\
Asymmetric & $a_x$ & $-0.68008$ & $1.186$ & $0.10844$ & $0.18279$ & $2.7993$ & $-0.4929$ & $-0.028768$\\
Asymmetric & $a_y$ & $6.7174\!\times\!10^{7}$ & $-6.7174\!\times\!10^{7}$ & $9.5370\!\times\!10^{-11}$ & $0.17804$ & $2.805$ & $0.060455$ & $-0.6818$\\
Asymmetric & $a_z$ & $-0.56918$ & $1.0912$ & $0.12976$ & $0.17637$ & $2.8038$ & $0.47968$ & $0.07159$\\
\bottomrule\end{tabular}\end{table}

The asymmetric $a_y$ expression illustrates the distinction between
parameter resolution and finite-interval predictive accuracy. Its
baseline $b(u)=b_0+b_1e^{-g_1u}$ contains nearly cancelling terms
$b_0\simeq-b_1\simeq6.72\times10^7$ with
$g_1/\Delta\simeq9.54\times10^{-11}$. For $g_1u\ll1$,
\begin{equation}
 b(u)=(b_0+b_1)-b_1g_1u+\tfrac12 b_1g_1^2u^2
 +\mathcal O(b_1g_1^3u^3).
 \label{eq:si_near_linear_baseline}
\end{equation}
The observed trajectory may constrain the baseline and its slope
more closely than the individual parameters. The unrounded expression
gives $b(0)=-0.06765$ and $b'(0)=0.00641\Delta$. The rounded values
of $b_0$ and $b_1$ in Table~\ref{tab:heom_modes} cannot reproduce
this small difference; full-precision coefficients are necessary
for the reported forecast. Despite the poorly resolved parameters,
the combined contribution remains predictive over the tested interval.
This behavior motivates the distinction between numerical conditioning
and predictive reliability examined in Sec.~\ref{sec:conditioning_screen}.

\clearpage

\section{Learning duration and extrapolation accuracy}
\label{sec:si_learning_duration}

\subsection{Comparison at fixed forecast duration}
\label{subsec:si_fixed_duration}

To assess the amount of observed dynamics required
for extrapolation, we vary the learning duration over
\begin{equation}
 \mathcal T=
 \{T_L:T_L\Delta=2.5,3.0,\ldots,17.5\}.
\end{equation}
Since increasing $T_L$ shortens the remaining reference
trajectory, we compare SAFE and LSTM over fixed forecast
durations $T_F\Delta=2.5$, 5, and 10. The eligible
learning durations for each comparison are
\begin{equation}
 \mathcal T_F=
 \{T_L\in\mathcal T:T_L+T_F\leq20/\Delta\}.
 \label{eq:si_eligible_windows}
\end{equation}

At the sampling interval $\delta t=0.05/\Delta$,
these forecast durations correspond to 50, 100, and
200 future samples, yielding 31, 26, and 16 eligible
learning windows per system, respectively.

For each system and learning duration, SAFE and LSTM
use identical observations and internal validation
cutoffs. The selected LSTM architecture, input sequence
length, and training epoch are fixed before refitting
the network using ten random initializations
(seeds 2026--2035).

Let $E_{\mathrm{LSTM}}^{(b)}(T_L,T_F)$ denote the
RDM MAE of initialization $b$ over the specified
forecast interval. The reported mean error and
standard deviation are
\begin{align}
 E_{\mathrm{LSTM}}(T_L,T_F)
 &=
 \frac{1}{B}\sum_{b=1}^{B}
 E_{\mathrm{LSTM}}^{(b)}(T_L,T_F),\\
 s_{\mathrm{LSTM}}(T_L,T_F)
 &=
 \left[
 \frac{1}{B}\sum_{b=1}^{B}
 \left(
 E_{\mathrm{LSTM}}^{(b)}-E_{\mathrm{LSTM}}
 \right)^2
 \right]^{1/2},
\end{align}
where $B=10$. Each predicted RDM trajectory is
evaluated separately; the reported error is not
the error of an ensemble-averaged prediction.

\begin{figure}[!ht]
\centering
\includegraphics[width=.92\linewidth]
{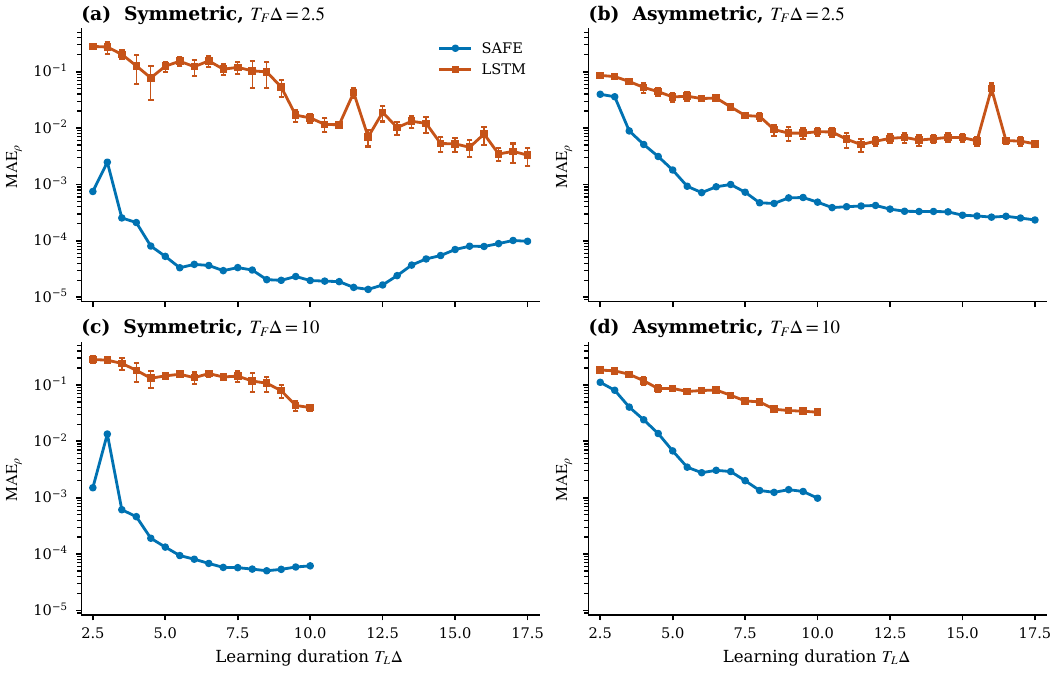}
\caption{Dependence of extrapolation accuracy on learning
duration for fixed forecast durations
$T_F\Delta=2.5$ (a,b) and 10 (c,d).
The RDM MAE is evaluated over both populations,
the real and imaginary parts of $\rho_{12}$,
and all samples within the forecast interval.
Left and right panels correspond to the symmetric
and asymmetric HEOM trajectories, respectively.
LSTM results give the mean error and one standard
deviation across ten independently initialized
networks.}
\label{fig:si_fixed}
\end{figure}

Figure~\ref{fig:si_fixed} gives the
$T_F\Delta=2.5$ and 10 results, complementing the
$T_F\Delta=5$ comparison in Fig.~2 of the Letter. SAFE yields a
lower RDM MAE than the mean LSTM error in all
62, 52, and 32 comparisons at
$T_F\Delta=2.5$, 5, and 10, respectively.
These 146 comparisons pair the two methods on
identical observations and forecast intervals.
Since learning windows from the same trajectory
overlap, they characterize performance across the
tested grid rather than 146 independent physical
realizations.

\subsection{Learning duration required for a prescribed accuracy}
\label{subsec:si_learning_efficiency}

To quantify data efficiency, we determine the
learning duration required to attain a prescribed
RDM MAE over a fixed forecast interval.
Let $E_X(T_L,T_F)$ denote the forecast MAE of
method $X\in\{\mathrm{SAFE},\mathrm{LSTM}\}$,
where the LSTM error is averaged over ten
initializations.

The first qualifying learning duration at error
tolerance $\epsilon$ is defined as
\begin{equation}
 T_{L,X}^{\mathrm{first}}(\epsilon;T_F)
 =
 \min\left\{
 T_L\in\mathcal T_F:
 E_X(T_L,T_F)\leq\epsilon
 \right\}.
 \label{eq:si_first_duration}
\end{equation}

Predictive accuracy need not improve monotonically
with learning duration. In addition to providing
more observations, increasing $T_L$ shifts the
physical time interval being forecast.
We therefore introduce a second criterion,
the earliest sustained qualifying duration,
\begin{equation}
\begin{split}
 T_{L,X}^{\mathrm{sus}}(\epsilon;T_F)
 =
 \min\bigl\{T_L\in\mathcal T_F:\,
 &E_X(T_L',T_F)\leq\epsilon\\
 &\forall\,T_L'\in\mathcal T_F,\;
 T_L'\geq T_L\bigr\}.
\end{split}
\label{eq:si_sustained_duration}
\end{equation}

The first criterion measures the shortest tested
history attaining the prescribed accuracy, whereas
the sustained criterion requires this accuracy to
be maintained across all subsequent eligible windows.

When both methods attain the tolerance, we define
the ratio
\begin{equation}
 R(\epsilon;T_F)
 =
 \frac{
 T_{L,\mathrm{LSTM}}^{\mathrm{first}}(\epsilon;T_F)
 }{
 T_{L,\mathrm{SAFE}}^{\mathrm{first}}(\epsilon;T_F)
 }.
 \label{eq:si_learning_ratio}
\end{equation}
The corresponding number of observed samples is
\begin{equation}
 N_{\mathrm{obs}}=1+\frac{T_L}{\delta t}.
 \label{eq:si_observation_count}
\end{equation}

\begin{table}[!ht]
\centering
\caption{Learning durations in units of $1/\Delta$
required to attain an RDM MAE not exceeding
$\epsilon$ over $T_F=5/\Delta$.
First and sustained durations are defined in
Eqs.~\eqref{eq:si_first_duration}
and~\eqref{eq:si_sustained_duration}, respectively.
The LSTM criterion uses the mean error across
ten initializations.
Seeds denotes the number of individual LSTM
initializations attaining the tolerance at the
first qualifying duration.
$R$ is the learning-duration ratio defined in
Eq.~\eqref{eq:si_learning_ratio}.
A dash denotes an unattained tolerance or an
undefined quantity.}
\label{tab:si_efficiency}
\begin{tabular}{llrrrrcr}
\toprule
 & & \multicolumn{2}{c}{SAFE}
 & \multicolumn{2}{c}{LSTM} & &\\
\cmidrule(lr){3-4}
\cmidrule(lr){5-6}
System & $\epsilon$ & First & Sustained
& First & Sustained & Seeds & $R$\\
\midrule
Symmetric & $10^{-1}$ & 2.5 & 2.5
& 4.5 & 9 & 7/10 & 1.80\\
 & $10^{-2}$ & 2.5 & 2.5
 & 14.5 & 14.5 & 9/10 & 5.80\\
 & $10^{-3}$ & 2.5 & 3.5
 & -- & -- & -- & --\\
 & $10^{-4}$ & 5 & 5
 & -- & -- & -- & --\\
\addlinespace
Asymmetric & $10^{-1}$ & 2.5 & 2.5
& 4 & 4 & 9/10 & 1.60\\
 & $10^{-2}$ & 4.5 & 4.5
 & -- & -- & -- & --\\
 & $10^{-3}$ & 8 & 8
 & -- & -- & -- & --\\
 & $10^{-4}$ & -- & --
 & -- & -- & -- & --\\
\bottomrule
\end{tabular}
\end{table}

Table~\ref{tab:si_efficiency} compares the two criteria
for four error tolerances.
For the symmetric system at $\epsilon=10^{-2}$,
SAFE requires 51 observations, compared with 291
for LSTM, corresponding to a 5.8-fold difference
in learning duration.
For the asymmetric system, SAFE attains tolerances
of $10^{-2}$ and $10^{-3}$ with observations through
$4.5/\Delta$ and $8/\Delta$, respectively, whereas
the mean LSTM error attains neither tolerance.

The distinction between first and sustained accuracy
is particularly evident at $\epsilon=10^{-1}$
for the symmetric LSTM: the tolerance is first
attained at $T_L=4.5/\Delta$ but is maintained
across all subsequent eligible windows only from
$T_L=9/\Delta$ onward.

These learning durations characterize the tested
grid and should not be interpreted as absolute
minimum observation requirements. In particular,
$2.5/\Delta$ is the shortest learning duration
examined here.

\subsection{Dependence of extrapolation error on forecast lead}
\label{subsec:si_forecast_lead}

The interval-averaged RDM MAE characterizes overall
forecast accuracy but does not reveal how errors
develop with increasing forecast lead.
To complement the time-resolved errors in the Letter,
we examine the mean half trace norm over successive
intervals of duration $1/\Delta$.

For the $q$th interval of dimensionless forecast lead,
define
\begin{equation}
 \overline D_q(T_L)
 =
 \frac{1}{20}
 \sum_{i=20(q-1)+1}^{20q}
 D(T_L+i\delta t),
 \qquad q=1,\ldots,10,
 \label{eq:si_lead_error}
\end{equation}
where the pointwise deviation of Eq.~\eqref{eq:si_heom_matrix_deviation}
uses the HEOM reference:
\begin{equation}
 D(t)=\tfrac12
 \left\|\widehat{\rho}_{\mathrm S}(t)-\rho_{\mathrm S}^{\mathrm{ref}}(t)\right\|_1.
\end{equation}
For LSTM, $\overline D_q$ is evaluated separately
for each initialization before averaging.

Among the 16 learning windows per system permitting
a forecast of $10/\Delta$, the mean LSTM error over
the tenth unit exceeds that over the first unit
($\overline D_{10}>\overline D_1$) in 15 symmetric
and 16 asymmetric cases.
The corresponding counts for SAFE are 16 and 16.

Thus, error growth with forecast lead is not
exclusive to autoregressive prediction.
In LSTM, inaccuracies in predicted values can
affect subsequent predictions through recursive
feedback. SAFE avoids this mechanism through direct
evaluation of the identified analytical expressions.
Nevertheless, inaccuracies in analytical structures,
relaxation rates, and oscillation frequencies may
produce increasing deviations at longer times.
The observed error growth alone does not distinguish
these mechanisms.

A complementary measure of predictive accuracy is
the consecutive forecast horizon over which every
predicted sample satisfies a prescribed tolerance.
For tolerance $\epsilon_D$, we define
\begin{equation}
 \tau_{\epsilon_D}(T_L)
 =
 \delta t\max\left\{
 m\in\{0,\ldots,m_{\max}\}:
 D(T_L+i\delta t)\leq\epsilon_D
 \;\;\forall\,i=1,\ldots,m
 \right\},
 \label{eq:si_consecutive_horizon}
\end{equation}
where
$m_{\max}=(20/\Delta-T_L)/\delta t$.

Unlike the mean forecast error, this criterion
terminates the accurate forecast horizon at the
first sample exceeding the tolerance.

For the two-level system, the affine Bloch
representation gives
\begin{equation}
 \widehat{\rho}_{\mathrm S}(t)-\rho_{\mathrm S}^{\mathrm{ref}}(t)
 =
 \frac12
 \left[
 \widehat{\mathbf a}(t)-\mathbf a^{\mathrm{ref}}(t)
 \right]\cdot\boldsymbol{\sigma},
\end{equation}
and hence
\begin{equation}
 D(t)
 =
 \frac12
 \left\|
 \widehat{\mathbf a}(t)-\mathbf a^{\mathrm{ref}}(t)
 \right\|_2.
 \label{eq:si_horizon_bloch}
\end{equation}
This identity holds for Hermitian, unit-trace
two-level matrices irrespective of their positivity.

For SAFE at $T_L=5/\Delta$ and
$\epsilon_D=0.01$, the symmetric forecast satisfies
the tolerance throughout the available reference
interval, establishing a lower bound of
$15/\Delta$ on the consecutive accurate horizon.
For the asymmetric system, the corresponding
horizon is $2.4/\Delta$.

\subsection{Positivity of the predicted RDMs}
\label{subsec:si_learning_positivity}

All errors are evaluated without positivity projection.
A forecast is classified as containing a positivity
violation if
\begin{equation}
 \min_{t_i>T_L}
 \lambda_{\min}\left[\widehat{\rho}_{\mathrm S}(t_i)\right]
 <-10^{-10},
\end{equation}
where the minimum is evaluated over the remaining
reference trajectory through $20/\Delta$.

Among the 31 SAFE forecasts per system, three
asymmetric forecasts and no symmetric forecasts
violate this criterion.
For LSTM, eight of the 310 symmetric forecasts
and none of the 310 asymmetric forecasts contain
a violation.

All predictions, including those violating positivity,
are retained in the accuracy comparisons.
Consequently, $D(t)$ is interpreted as a half trace
norm, becoming the trace distance when both matrices
are physical density operators.

\subsection{LSTM configurations selected at different learning durations}
\label{subsec:si_dense_lstm}

Table~\ref{tab:dense_choice} reports the LSTM
configurations selected independently for each
system and learning duration using the internal
predictive validation procedure described in
Sec.~S2.
The selected architecture, input sequence length,
and training epoch are retained for all ten
full-history refits. No observations beyond $T_L$
enter configuration selection.

\begin{table}[htbp]
\centering
\small
\caption{LSTM configurations selected using observations
through $T_L$.
Architecture denotes the number of recurrent layers
times the number of units per layer, $L$ denotes
the number of input vectors, and Epoch is the
selected number of training epochs used for each
full-history refit.}
\label{tab:dense_choice}
\begin{tabular}{rrrrrrr}
\toprule
&\multicolumn{3}{c}{Symmetric}
&\multicolumn{3}{c}{Asymmetric}\\
\cmidrule(lr){2-4}
\cmidrule(lr){5-7}
$T_L\Delta$ & Architecture & $L$ & Epoch
& Architecture & $L$ & Epoch\\
\midrule
2.5  & $1\times64$ & 7  & 60 & $1\times64$ & 15 & 35\\
3    & $1\times64$ & 15 & 40 & $1\times32$ & 7  & 60\\
3.5  & $2\times32$ & 15 & 60 & $1\times64$ & 15 & 10\\
4    & $2\times32$ & 15 & 60 & $2\times32$ & 15 & 10\\
4.5  & $2\times32$ & 15 & 60 & $1\times64$ & 7  & 30\\
5    & $2\times32$ & 7  & 60 & $2\times32$ & 15 & 10\\
5.5  & $2\times32$ & 7  & 10 & $2\times32$ & 7  & 60\\
6    & $2\times32$ & 15 & 60 & $1\times64$ & 15 & 10\\
6.5  & $2\times32$ & 7  & 60 & $1\times16$ & 15 & 60\\
7    & $2\times32$ & 15 & 60 & $1\times64$ & 7  & 60\\
7.5  & $2\times32$ & 7  & 60 & $2\times32$ & 7  & 60\\
8    & $1\times16$ & 15 & 60 & $1\times64$ & 15 & 60\\
8.5  & $1\times16$ & 15 & 10 & $2\times32$ & 7  & 60\\
9    & $2\times32$ & 15 & 5  & $1\times64$ & 15 & 60\\
9.5  & $2\times32$ & 7  & 60 & $1\times64$ & 15 & 60\\
10   & $1\times64$ & 15 & 60 & $1\times64$ & 15 & 60\\
10.5 & $1\times64$ & 15 & 60 & $1\times64$ & 15 & 60\\
11   & $1\times64$ & 15 & 35 & $1\times64$ & 15 & 60\\
11.5 & $1\times64$ & 15 & 5  & $1\times64$ & 15 & 60\\
12   & $1\times64$ & 15 & 60 & $1\times64$ & 15 & 60\\
12.5 & $1\times16$ & 15 & 30 & $1\times64$ & 15 & 60\\
13   & $1\times64$ & 15 & 20 & $2\times32$ & 7  & 40\\
13.5 & $1\times64$ & 15 & 10 & $2\times32$ & 7  & 60\\
14   & $1\times64$ & 15 & 10 & $2\times32$ & 7  & 60\\
14.5 & $1\times64$ & 15 & 60 & $2\times32$ & 7  & 60\\
15   & $1\times64$ & 7  & 60 & $2\times32$ & 7  & 60\\
15.5 & $1\times64$ & 15 & 60 & $2\times16$ & 15 & 60\\
16   & $2\times32$ & 15 & 10 & $1\times64$ & 15 & 1\\
16.5 & $1\times64$ & 15 & 60 & $2\times16$ & 15 & 60\\
17   & $1\times64$ & 15 & 40 & $2\times16$ & 15 & 60\\
17.5 & $2\times32$ & 7  & 25 & $2\times16$ & 15 & 60\\
\bottomrule
\end{tabular}
\end{table}

\clearpage

\section{SAFE meets SEOM: Extrapolation of stochastic quantum dynamics}
\label{sec:si_seom}

As discussed in the main text, stochastic simulations
of open quantum dynamics require averaging over many
realizations to suppress statistical fluctuations,
making long-time propagation computationally demanding.
By combining SAFE with stochastic equations of motion
(SEOM), we investigate whether this computational
burden can be reduced by analytically extrapolating
short, finite-ensemble trajectories instead of
continuing stochastic propagation. Here, we describe
the numerical methods, statistical sampling,
noise-sensitivity analysis, and computational-cost
benchmarks underlying the results presented in the
main text.

\subsection{Physical model and simulation parameters}
\label{subsec:seom_model}

We consider the spin--boson Hamiltonian
\begin{equation}
 H=H_{\mathrm S}+H_{\mathrm B}+H_{\mathrm{SB}},
 \qquad
 H_{\mathrm S}=\varepsilon\sigma_z+\Delta\sigma_x,
 \label{eq:seom_system_hamiltonian}
\end{equation}
with system--bath coupling
$H_{\mathrm{SB}}=\sigma_z\otimes B$ and the
Drude--Lorentz spectral density
\begin{equation}
 J(\omega)=\frac{2\eta\gamma\omega}{\omega^2+\gamma^2},
 \label{eq:seom_spectral_density}
\end{equation}
With this normalization, the reorganization energy is
$\eta=\pi^{-1}\int_0^\infty J(\omega)/\omega\,\mathrm d\omega$.
The cutoff frequency $\gamma$ sets the Drude bath relaxation rate.
The system is initially localized at site 1 and
factorized from the thermal bath,
\begin{equation}
 \rho_{\mathrm{tot}}(0)=
 |1\rangle\langle1|\otimes
 \frac{e^{-\beta H_{\mathrm B}}}
 {\operatorname{Tr}_{\mathrm B}(e^{-\beta H_{\mathrm B}})},
\end{equation}
where $\beta$ is the inverse temperature.

Four weaker-coupling systems are considered with
$\eta/\Delta=0.1$ by combining symmetric
($\varepsilon/\Delta=0$) and asymmetric
($\varepsilon/\Delta=1$) configurations with two
bath conditions:
\begin{align}
 \mathrm{I}: \quad
 (\gamma/\Delta,\beta\Delta)&=(6,1),\\
 \mathrm{II}: \quad
 (\gamma/\Delta,\beta\Delta)&=(9,0.75).
\end{align}
An additional stronger-coupling system is considered
to assess the computational cost of stochastic
propagation under more demanding sampling conditions,
with
\[
 (\varepsilon/\Delta,\eta/\Delta,\gamma/\Delta,\beta\Delta)
 =(0,0.5,5,1).
\]

\subsection{SEOM force generation and propagation}
\label{subsec:seom_propagation}

The stochastic forces entering the SEOM are generated
from a 50-pole Pad\'e representation of the bath
correlation function using constrained Fourier
filtering \cite{matos2020efficient}.
The filters act on a common real Gaussian stream,
while an independent stream enters the response
force in quadrature such that its unconjugated
self-covariance vanishes. For Fourier filter
amplitudes $F_k$ and $G_k$, the shared stream
generates the mixed spectrum
\begin{equation}
 S_{FG}(k)\propto F_kG_{-k},
 \label{eq:seom_mixed_spectrum}
\end{equation}
since the Fourier coefficients of the real Gaussian
input satisfy $\xi_{-k}=\xi_k^*$.
The relative filter phase is therefore essential
for reproducing the causal mixed covariance.
The inverse transform of the mixed spectrum agrees
with the discrete causal target to within
$1.2\times10^{-16}$. This agreement verifies the
numerical construction of the covariance rather
than its convergence under finite-ensemble sampling.

Individual stochastic paths are propagated using
Heun's method with an integration step of
$\delta t_{\rm int}=0.005/\Delta$.
For an ensemble of $M$ stochastic density operators
$R^{(m)}(t)$, the ensemble mean is Hermitized and
normalized to unit trace according to
\begin{align}
 R_M(t)&=\frac1M\sum_{m=1}^M R^{(m)}(t),
 \nonumber\\
 R_M^{\rm H}(t)&=\frac12
 \left[R_M(t)+R_M^\dagger(t)\right],
 \nonumber\\
 \rho_{\mathrm S,M}^{\mathrm{SEOM}}(t)
 &=\frac{R_M^{\rm H}(t)}
 {\operatorname{Tr}R_M^{\rm H}(t)}.
 \label{eq:seom_ensemble_preprocess}
\end{align}
The resulting RDM trajectories are sampled at
intervals of $\delta t=0.05/\Delta$.

To test step-size sensitivity, we use five paired ensembles of
250 stochastic paths for each weaker-coupling system. Each pair
uses the same fine-grid stochastic forces, sampled at steps
of $0.0025/\Delta$ and $0.005/\Delta$, respectively. We compare the
two normalized SEOM ensemble means at common times in the learning
window, averaging the absolute differences over both populations
and the real and imaginary parts of $\rho_{12}$. The mean of these
pairwise MAEs across the five ensembles ranges from $0.0034$ to
$0.0062$ across the four systems. This measures the sensitivity of
SEOM to the integration step on the learning window.
No positivity projection is applied to either
the SEOM trajectories or their analytical
continuations.

\subsection{HEOM reference trajectories and numerical convergence}
\label{subsec:seom_heom_reference}

To assess the accuracy of the SEOM trajectories
and their analytical continuations, we generate
HEOM reference trajectories under identical
physical parameters and initial conditions.
Unlike the published QD3SET-1 trajectories employed
in Sec.~\ref{sec:si_heom_benchmark}, these references
are generated specifically for the present
investigation.

For the four weaker-coupling systems, the HEOM
calculations employ five Pad\'e poles, a hierarchy
depth of six, and the bath terminator.
Time integration is performed using a backward
differentiation formula with relative and absolute
tolerances of $10^{-9}$ and $10^{-11}$, respectively.

Numerical convergence is assessed using the maximum
discrepancy between trajectories obtained with
different numerical settings,
\begin{equation}
 d_{\max}=\max_i\frac12
 \left\|
 \rho_{\mathrm S}^{(1)}(t_i)
 -\rho_{\mathrm S}^{(2)}(t_i)
 \right\|_1,
 \label{eq:seom_heom_convergence}
\end{equation}
where $\|\cdot\|_1$ denotes the trace norm.
Increasing the number of Pad\'e poles from four
to five at depth six, increasing the hierarchy
depth from five to six at four poles, and tightening
the relative and absolute integration tolerances
to $2\times10^{-11}$ and $2\times10^{-13}$ yield
maximum discrepancies of $9.85\times10^{-5}$,
$1.84\times10^{-7}$, and $8.63\times10^{-7}$,
respectively.

For the stronger-coupling system, the HEOM reference
employs five Pad\'e poles and a hierarchy depth
of eight. Over the interval $0\leq t\Delta\leq20$,
increasing the number of poles from four to five
at depth seven gives $d_{\max}=8.5\times10^{-5}$,
while increasing the hierarchy depth from seven
to eight at five poles yields
$d_{\max}=4.7\times10^{-8}$.

These comparisons quantify the sensitivity of
the reference trajectories to the investigated
numerical settings rather than establish absolute
bounds on the HEOM error.

\subsection{Analytical extrapolation of SEOM trajectories}
\label{subsec:safe_seom_protocol}

For each weaker-coupling system, we generate 20
independent ensembles at each of seven path counts,
$M=100$, 250, 500, 1000, 2500, 5000, and 10\,000.
Each normalized ensemble mean provides a single
RDM trajectory comprising 101 observations over
the learning window $0\leq t\leq T_L=5/\Delta$.
The trajectories are transformed into the three
Bloch coefficients according to
Sec.~\ref{subsec:suN_expansion}.

SAFE is applied independently to each observed
trajectory, yielding 140 forecasts per system
and 560 forecasts in total. We employ the original
temporal library $\mathcal L_2$ and the
parameter-identification and structure-selection
protocol described in Sec.~S1, with automatic
parameter sharing. The internal validation cutoffs
are $\mathcal C=\{50,65,80\}$, corresponding to
training endpoints $t_{c-1}\Delta=2.45$, 3.20,
and 3.95, respectively. Following structure
selection, the parameters are refined using all
101 observations. The resulting analytical
expressions are evaluated at the 300 subsequent
times $t_i\Delta=5.05,5.10,\ldots,20$ to reconstruct
the RDM dynamics.

The same temporal library and structure-selection
protocol are employed for the stronger-coupling
system. No information about the system--bath
parameters or HEOM reference dynamics enters the
analytical search. To distinguish the effect of
statistical fluctuations from the intrinsic
extrapolation error, we also apply SAFE to the
corresponding HEOM learning windows.

All stochastic benchmarks employ the baseline
SAFE selection protocol without the conditioning
and cancellation screening introduced separately
in Sec.~\ref{sec:conditioning_screen}.

\subsection{Sampling fluctuations and extrapolation accuracy}
\label{subsec:seom_sampling}

We first examine how the statistical quality of the SEOM
learning trajectories affects their analytical extrapolation.
For each system and path count $M$, let $x_{ih}^{(b)}$
denote component $h$ of the RDM representation
\begin{equation}
 \mathbf{x}(t_i)=
 \left(
 \rho_{11}(t_i),\rho_{22}(t_i),
 \operatorname{Re}\rho_{12}(t_i),
 \operatorname{Im}\rho_{12}(t_i)
 \right)^{\mathsf T}
\end{equation}
at time $t_i$ in ensemble realization $b$.
The mean across $B=20$ independent realizations is
$\bar{x}_{ih}=B^{-1}\sum_{b=1}^{B}x_{ih}^{(b)}$.
We quantify the statistical dispersion among the ensemble
means using the root-mean-square (RMS) sampling fluctuation
over the learning window,
\begin{equation}
 \sigma_{\mathcal H}=
 \left[
 \frac{1}{4\cdot101}
 \sum_{i=0}^{100}\sum_{h=1}^{4}
 \frac{1}{B-1}
 \sum_{b=1}^{B}
 \left(x_{ih}^{(b)}-\bar{x}_{ih}\right)^2
 \right]^{1/2}.
 \label{eq:seom_sampling_rms}
\end{equation}
This quantity measures sampling fluctuations independently
of deviations from the HEOM reference. Its dependence on
the number of stochastic paths is characterized by
$\sigma_{\mathcal H}\propto M^\nu$, with the exponent
$\nu$ estimated from the linear regression
\begin{equation}
 \log\sigma_{\mathcal H}=d_0+\nu\log M,
 \label{eq:seom_sampling_scaling}
\end{equation}
where $d_0$ is the regression intercept.

The accuracy of the observed trajectories and their
analytical continuations is quantified by the corresponding
RDM MAEs relative to HEOM,
\begin{align}
 \mathrm{MAE}_{\mathcal H}^{(b)}
 &=
 \frac{1}{4\cdot101}
 \sum_{i=0}^{100}\sum_{h=1}^{4}
 \left|x_{ih}^{(b)}-x_{ih}^{\rm HEOM}\right|,
 \label{eq:seom_history_mae}\\
 \mathrm{MAE}_{\rho}^{(b)}
 &=
 \frac{1}{4\cdot300}
 \sum_{i=101}^{400}\sum_{h=1}^{4}
 \left|\widehat{x}_{ih}^{(b)}
 -x_{ih}^{\rm HEOM}\right|.
 \label{eq:seom_forecast_mae}
\end{align}
Here, $\widehat{x}_{ih}^{(b)}$ denotes the reconstructed
RDM component obtained from the analytical continuation
of realization $b$. For direct SEOM propagation, the
corresponding propagated ensemble mean replaces the
analytical prediction in Eq.~\eqref{eq:seom_forecast_mae}.
Errors are evaluated separately for each realization
before calculating the statistical summaries.

Figures~\ref{fig:seom_quality_sym_i},
\ref{fig:seom_quality_sym_ii}, \ref{fig:seom_quality_asym_i},
and \ref{fig:seom_quality_asym_ii} show symmetric I, symmetric II,
asymmetric I, and asymmetric II, respectively.
The upper-left panels compare the sampling RMS $\sigma_{\mathcal H}$ with
two measures of agreement with HEOM: the median of
$\mathrm{MAE}_{\mathcal H}^{(b)}$ across the 20 independent
realizations and the MAE of the mean history,
\begin{equation}
 \mathrm{MAE}_{\mathcal H}^{\rm mean}
 =
 \frac{1}{4\cdot101}
 \sum_{i=0}^{100}\sum_{h=1}^{4}
 \left|\bar{x}_{ih}-x_{ih}^{\rm HEOM}\right|.
\end{equation}
The latter characterizes the agreement with HEOM after
averaging the 20 normalized ensemble histories, whereas
the former characterizes the accuracy of a typical
individual history supplied to SAFE.

The sampling RMS decreases with increasing $M$,
with fitted exponents ranging from $-0.526$ to $-0.476$
(Table~\ref{tab:seom_compare}). These values are
consistent with the expected $M^{-1/2}$ scaling of
sampling fluctuations, despite the nonlinear trace
normalization in Eq.~\eqref{eq:seom_ensemble_preprocess}.

\begin{table}[htbp]
\centering
\caption{Learning-window sampling RMS
$\sigma_{\mathcal H}$ and median SAFE forecast MAE
for $M=100$ and 10\,000 stochastic paths.
The clean-input MAE is obtained by applying SAFE
to the corresponding HEOM learning window.
The Spearman rank correlation coefficient $r_{\rm S}$
relates learning-window and forecast MAEs across
140 independent histories per system, pooled over
all seven path counts. The scaling exponent $\nu$
is estimated from Eq.~\eqref{eq:seom_sampling_scaling}
using all seven path counts.}
\label{tab:seom_compare}
\begin{tabular}{lrrrrrrr}
\toprule
 & \multicolumn{2}{c}{Sampling RMS}
 & \multicolumn{2}{c}{Forecast MAE} & & &\\
\cmidrule(lr){2-3}
\cmidrule(lr){4-5}
System & 100 & 10\,000 & 100 & 10\,000
 & Clean & $r_{\rm S}$ & $\nu$\\
\midrule
Symmetric I
 & 0.0695 & 0.00584 & 0.129 & 0.0202
 & 0.000297 & 0.788 & $-0.526$\\
Symmetric II
 & 0.0709 & 0.00837 & 0.139 & 0.0212
 & 0.000140 & 0.825 & $-0.476$\\
Asymmetric I
 & 0.0618 & 0.00560 & 0.165 & 0.0489
 & 0.0162 & 0.715 & $-0.498$\\
Asymmetric II
 & 0.0777 & 0.00684 & 0.215 & 0.0471
 & 0.00726 & 0.805 & $-0.506$\\
\bottomrule
\end{tabular}
\end{table}

The dependence of extrapolation accuracy on path count
is shown in the upper-right panels of
Figs.~\ref{fig:seom_quality_sym_i}--%
\ref{fig:seom_quality_asym_ii}, with the corresponding
medians and quartiles reported in
Table~\ref{tab:seom_quartiles}.
Increasing $M$ from 100 to 10\,000 reduces the median
forecast MAE from 0.129 to 0.0202 and from 0.139 to
0.0212 for symmetric systems I and II, respectively.
For asymmetric systems I and II, the corresponding
reductions are from 0.165 to 0.0489 and from 0.215 to
0.0471. The improvement is not strictly monotonic
across successive path counts, and the forecast errors
do not necessarily inherit the $M^{-1/2}$ scaling of
the sampling fluctuations.

\begin{table}[htbp]
\centering
\small
\caption{Dependence of SAFE extrapolation accuracy
on the number of stochastic paths $M$.
Forecast MAEs are evaluated relative to HEOM over
$5<t\Delta\leq20$ using Eq.~\eqref{eq:seom_forecast_mae}.
Each entry reports the median and the first and
third quartiles (in brackets) across 20 independent
SEOM histories.}
\label{tab:seom_quartiles}
\begin{tabular}{rcccc}
\toprule
$M$ & Symmetric I & Symmetric II
 & Asymmetric I & Asymmetric II\\
\midrule
100
 & 0.129 [0.101, 0.167]
 & 0.139 [0.111, 0.231]
 & 0.165 [0.129, 0.224]
 & 0.215 [0.185, 0.243]\\
250
 & 0.092 [0.056, 0.128]
 & 0.133 [0.083, 0.162]
 & 0.129 [0.097, 0.147]
 & 0.172 [0.129, 0.222]\\
500
 & 0.080 [0.060, 0.097]
 & 0.072 [0.043, 0.108]
 & 0.120 [0.094, 0.150]
 & 0.113 [0.085, 0.163]\\
1000
 & 0.057 [0.039, 0.081]
 & 0.057 [0.042, 0.077]
 & 0.091 [0.064, 0.127]
 & 0.085 [0.047, 0.125]\\
2500
 & 0.026 [0.021, 0.041]
 & 0.036 [0.027, 0.050]
 & 0.059 [0.048, 0.078]
 & 0.078 [0.062, 0.088]\\
5000
 & 0.033 [0.023, 0.049]
 & 0.037 [0.029, 0.041]
 & 0.055 [0.029, 0.075]
 & 0.063 [0.051, 0.083]\\
10\,000
 & 0.020 [0.010, 0.030]
 & 0.021 [0.017, 0.034]
 & 0.049 [0.039, 0.059]
 & 0.047 [0.031, 0.053]\\
\bottomrule
\end{tabular}
\end{table}

The lower-left panels of
Figs.~\ref{fig:seom_quality_sym_i}--%
\ref{fig:seom_quality_asym_ii}
relate the learning-window and forecast MAEs for
individual realizations. The corresponding Spearman
rank correlation coefficients range from 0.715 to
0.825 (Table~\ref{tab:seom_compare}), indicating that
more accurate learning histories are generally
associated with more accurate analytical continuations.
These correlations include variation across all seven
path counts and therefore do not establish the strength
of the association at fixed $M$.

Even at $M=10\,000$, the median forecast MAEs remain
above the clean-input values reported in
Table~\ref{tab:seom_compare} and indicated by the
horizontal dotted lines in the upper-right panels of
Figs.~\ref{fig:seom_quality_sym_i}--%
\ref{fig:seom_quality_asym_ii}.
Furthermore, 201 of the 560 forecasts contain at least
one predicted RDM with $\lambda_{\min}<-10^{-10}$.
All forecasts are included in the error statistics
without positivity projection.
These results motivate the controlled noise investigation
below, in which we examine the sensitivity of analytical
structure selection and parameter identification separately.

\subsection{Noise sensitivity of analytical structure selection
and parameter estimation}
\label{subsec:seom_gaussian_noise}

Statistical fluctuations in the observed trajectories
can affect analytical extrapolation through changes in
the selected temporal structure, inaccuracies in its
identified parameters, or both. To examine these effects
under controlled conditions, we introduce Gaussian
perturbations into the HEOM learning trajectories in
the generalized Bloch representation,
\begin{equation}
 a_{k,\sigma}^{(b)}(t_i)=
 \begin{cases}
 a_k^{\rm HEOM}(t_0), & i=0,\\[3pt]
 a_k^{\rm HEOM}(t_i)+\sigma\xi_{ik}^{(b)},
 & 1\leq i\leq100,
 \end{cases}
 \label{eq:seom_gaussian_perturbation}
\end{equation}
where $\xi_{ik}^{(b)}\sim\mathcal N(0,1)$ are independent
standard Gaussian random variables and $\sigma$ is the
noise amplitude. The initial condition and the HEOM
trajectory beyond $T_L$ remain unchanged.
For each system, we generate 30 independent perturbed
histories at each noise amplitude,
\[
 \sigma\in
 \{10^{-5},10^{-4},10^{-3},0.003,0.01,0.03,0.05,0.1\}.
\]
The perturbations provide a controlled test of noise
sensitivity rather than a statistical model of the
temporally correlated SEOM fluctuations.

Each perturbed history is examined using two protocols.
In the adaptive protocol, SAFE performs the complete
analytical search using the noisy observations.
In the fixed-structure protocol, the search is restricted
to the analytical expression and parameter-sharing group
identified from the corresponding noise-free HEOM history.
All continuous parameters are re-estimated from the
perturbed observations in both protocols.
This paired comparison probes the contribution of
adaptive structure selection to noise sensitivity,
but does not provide an additive decomposition of the
forecast error. The fixed-structure protocol serves
as a diagnostic because it uses structural information
from the clean trajectory.

\begin{figure}[!htbp]
\centering
\includegraphics[width=.88\linewidth,page=1]
{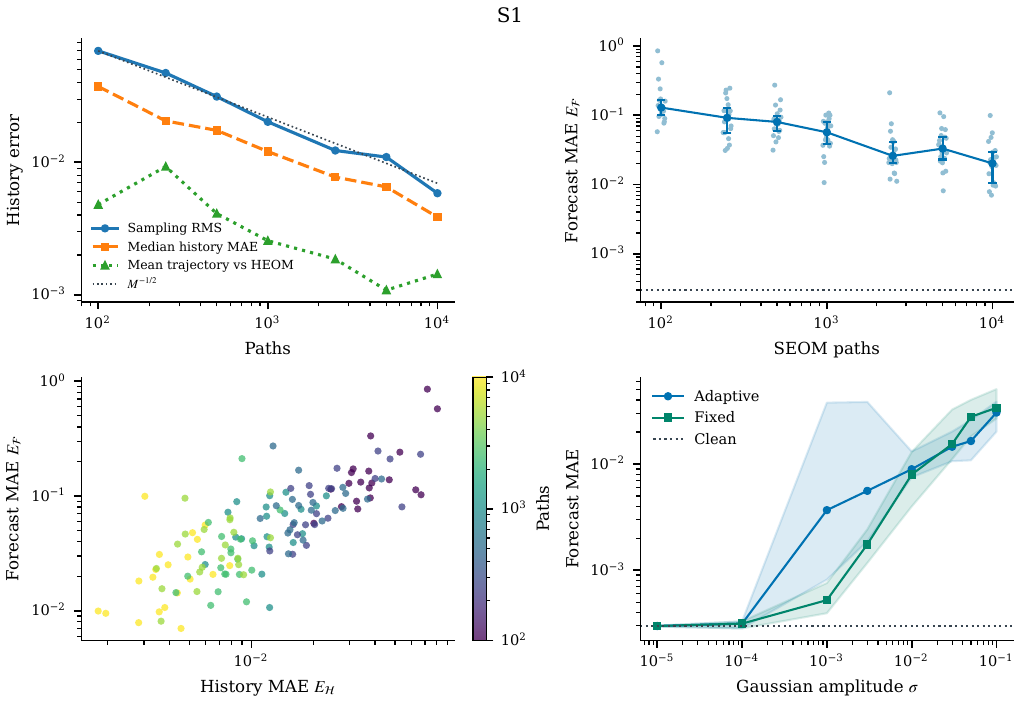}
\caption{Sampling fluctuations and extrapolation accuracy
for symmetric system I.
Upper left: learning-window sampling RMS, median history
MAE, and MAE of the mean history relative to HEOM.
The dotted guide shows $M^{-1/2}$ scaling.
Upper right: individual forecast MAEs, medians, and
interquartile ranges over 20 independent SEOM histories
at each path count. The horizontal dotted line denotes
the clean-input SAFE forecast MAE, and individual points
are displaced horizontally for visibility.
Lower left: learning-window versus forecast MAE for
individual histories, colored by path count.
Lower right: comparison of adaptive and fixed-structure
SAFE forecasts under Gaussian perturbations. The curves
show medians and the bands show interquartile ranges
over 30 independent histories at each nonzero noise amplitude.
The dotted line gives the clean-input forecast MAE.}
\label{fig:seom_quality_sym_i}
\end{figure}

The lower-right panels of
Figs.~\ref{fig:seom_quality_sym_i}--%
\ref{fig:seom_quality_asym_ii}
compare the two protocols as a function of $\sigma$.
At $\sigma=0.1$, the adaptive and fixed-structure median
forecast MAEs are $(0.0305,0.0338)$ and $(0.0359,0.0498)$
for symmetric systems I and II, and $(0.1084,0.0586)$
and $(0.0977,0.0786)$ for asymmetric systems I and II,
respectively.
Thus, at this noise amplitude, retaining the clean-input
structure improves the median extrapolation accuracy
of both asymmetric systems, whereas adaptive selection
gives lower median errors for the symmetric systems.
The influence of structure selection on noise sensitivity
is therefore system dependent.

Parameter sensitivity persists even when the selected
analytical structure remains unchanged.
For symmetric system I, all 30 adaptive searches at
$\sigma=0.1$ retain the oscillatory structure identified
from the clean $a_y$ trajectory. However, the identified
damping rates range from $0.063\Delta$ to $0.093\Delta$,
compared with the clean-input estimate of $0.079\Delta$.
For an exponential envelope $e^{-gu}$, where
$u=t-t_0$, a damping-rate error $\delta g$ changes
the envelope by the relative factor
\begin{equation}
 \frac{e^{-(g+\delta g)u}}{e^{-gu}}
 =e^{-\delta g u}.
\end{equation}
Consequently, even when the correct analytical form
is retained, inaccuracies in its parameters can
substantially alter the long-time continuation.
The results demonstrate the importance of both
structure selection and parameter identification
when extrapolating noisy quantum trajectories.

\begin{figure}[!htbp]
\centering
\includegraphics[width=.88\linewidth,page=2]
{results/safe_seom/figures/supplementary/quality.pdf}
\caption{Sampling fluctuations and extrapolation accuracy
for symmetric system II.
Upper left: learning-window sampling RMS, median history
MAE, and MAE of the mean history relative to HEOM.
The dotted guide shows $M^{-1/2}$ scaling.
Upper right: individual forecast MAEs, medians, and
interquartile ranges over 20 independent SEOM histories
at each path count. The horizontal dotted line denotes
the clean-input SAFE forecast MAE, and individual points
are displaced horizontally for visibility.
Lower left: learning-window versus forecast MAE for
individual histories, colored by path count.
Lower right: comparison of adaptive and fixed-structure
SAFE forecasts under Gaussian perturbations. The curves
show medians and the bands show interquartile ranges
over 30 independent histories at each nonzero noise amplitude.
The dotted line gives the clean-input forecast MAE.}
\label{fig:seom_quality_sym_ii}
\end{figure}

\begin{figure}[!htbp]
\centering
\includegraphics[width=.88\linewidth,page=3]
{results/safe_seom/figures/supplementary/quality.pdf}
\caption{Sampling fluctuations and extrapolation accuracy
for asymmetric system I.
Upper left: learning-window sampling RMS, median history
MAE, and MAE of the mean history relative to HEOM.
The dotted guide shows $M^{-1/2}$ scaling.
Upper right: individual forecast MAEs, medians, and
interquartile ranges over 20 independent SEOM histories
at each path count. The horizontal dotted line denotes
the clean-input SAFE forecast MAE, and individual points
are displaced horizontally for visibility.
Lower left: learning-window versus forecast MAE for
individual histories, colored by path count.
Lower right: comparison of adaptive and fixed-structure
SAFE forecasts under Gaussian perturbations. The curves
show medians and the bands show interquartile ranges
over 30 independent histories at each nonzero noise amplitude.
The dotted line gives the clean-input forecast MAE.}
\label{fig:seom_quality_asym_i}
\end{figure}

\begin{figure}[!htbp]
\centering
\includegraphics[width=.88\linewidth,page=4]
{results/safe_seom/figures/supplementary/quality.pdf}
\caption{Sampling fluctuations and extrapolation accuracy
for asymmetric system II.
Upper left: learning-window sampling RMS, median history
MAE, and MAE of the mean history relative to HEOM.
The dotted guide shows $M^{-1/2}$ scaling.
Upper right: individual forecast MAEs, medians, and
interquartile ranges over 20 independent SEOM histories
at each path count. The horizontal dotted line denotes
the clean-input SAFE forecast MAE, and individual points
are displaced horizontally for visibility.
Lower left: learning-window versus forecast MAE for
individual histories, colored by path count.
Lower right: comparison of adaptive and fixed-structure
SAFE forecasts under Gaussian perturbations. The curves
show medians and the bands show interquartile ranges
over 30 independent histories at each nonzero noise amplitude.
The dotted line gives the clean-input forecast MAE.}
\label{fig:seom_quality_asym_ii}
\end{figure}

\subsection{Accuracy and computational cost of SEOM followed by SAFE}
\label{subsec:seom_paired_cost}

As discussed in the main text, the motivation for combining
SEOM with SAFE is to replace computationally demanding
long-time stochastic propagation with analytical extrapolation
from short ensemble-averaged trajectories. Here, we examine
the accuracy and computational cost of this approach under
different system--bath coupling conditions and with ensemble
sizes extending to 20 million stochastic paths.

To ensure a direct comparison, conventional SEOM and SEOM
followed by SAFE use identical stochastic paths within the
learning window, $0\leq t\leq T_L=5/\Delta$.
Conventional SEOM continues the stochastic propagation to
$20/\Delta$, whereas the combined approach terminates
propagation at $T_L$ and applies SAFE to the normalized
ensemble mean. Both approaches are evaluated against HEOM
at the same 300 subsequent time points using
Eq.~\eqref{eq:seom_forecast_mae}.

For realization $b$, the total computational cost of
the combined approach is
\begin{equation}
 C_{\rm SEOM+SAFE}^{(b)}
 =
 C_{\mathcal H}^{(b)}+C_{\rm SAFE}^{(b)},
 \label{eq:seom_total_cost}
\end{equation}
where $C_{\mathcal H}^{(b)}$ includes stochastic force
generation and propagation through the learning window,
and $C_{\rm SAFE}^{(b)}$ includes conversion to Bloch
coordinates, analytical structure selection, parameter
refinement, extrapolation, and RDM reconstruction.
Since SAFE operates on the ensemble mean rather than
individual stochastic paths, its computational cost
does not directly scale with the number of paths.
When multiple realizations are considered, the total
cost is calculated for each realization before taking
the median.

In the paired benchmarks, both approaches generate
Fourier forces over the complete time grid through
$20/\Delta$ to preserve identical stochastic histories.
Consequently, terminating stochastic propagation at
$T_L$ reduces the propagation cost but not the cost
of force generation. The potential savings from
restricting force generation to the learning window
are examined separately below.

\paragraph{Weaker-coupling systems.}

For each of the four weaker-coupling systems, we consider
five independent paired ensembles at each path count
$M=10^2$, $10^3$, and $10^4$. These calculations are
independent of the 20-realization sampling study in
Sec.~\ref{subsec:seom_sampling}.
Wall times are measured using one numerical thread on
an Intel Xeon Gold 6230R, with alternating execution
order for the two approaches. Bath-filter setup,
compilation warm-up, disk access, and evaluation
against HEOM are excluded.

Table~\ref{tab:pairedcost} compares the forecast accuracy
and computational cost at identical path counts.
SEOM followed by SAFE yields lower median forecast
MAEs in all 12 comparisons. However, for the ensemble
sizes considered here, the computational cost of
analytical structure selection and parameter
identification exceeds the savings obtained by
terminating stochastic propagation early.

For example, at $M=10^4$ in symmetric system I,
analytical extrapolation reduces the median forecast
MAE from 0.268 to 0.0278, while the median wall time
increases from 10.4 to 19.6~s. Thus, the combined
approach improves extrapolation accuracy at equal
path count, although it is computationally more
expensive in this sampling regime.

\begin{table}[htbp]
\centering
\small
\caption{Forecast accuracy and wall time of direct SEOM
and SEOM followed by SAFE for the four weaker-coupling
systems at identical path counts.
Direct SEOM propagates the stochastic paths through
$20/\Delta$, whereas the combined approach generates
the observed history through $5/\Delta$ and subsequently
applies SAFE.
Forecast MAEs are evaluated against HEOM over
$5<t\Delta\leq20$.
All entries are medians over five independent paired
realizations.
The combined computational cost is calculated for each
realization using Eq.~\eqref{eq:seom_total_cost} before
taking the median.
Bold entries indicate the forecast MAE and corresponding
total wall time at the smallest tested ensemble size
yielding a median forecast MAE below 0.1.}
\label{tab:pairedcost}
\setlength{\tabcolsep}{4pt}
\begin{tabular}{lrrrrrrr}
\toprule
& & \multicolumn{2}{c}{Direct SEOM}
& \multicolumn{4}{c}{SEOM followed by SAFE}\\
\cmidrule(lr){3-4}
\cmidrule(lr){5-8}
System & Paths & MAE & Time (s)
& MAE & History (s) & SAFE (s) & Total (s)\\
\midrule
Symmetric I
 & 100 & 1.18 & 0.107
 & \textbf{0.0762} & 0.0956 & 9.57 & \textbf{9.66}\\
 & 1\,000 & 1.07 & 1.05
 & 0.052 & 0.945 & 9.72 & 10.7\\
 & 10\,000 & 0.268 & 10.4
 & 0.0278 & 9.45 & 10 & 19.6\\
\addlinespace
Symmetric II
 & 100 & 0.872 & 0.107
 & 0.142 & 0.0957 & 9.48 & 9.58\\
 & 1\,000 & 1.08 & 1.04
 & \textbf{0.0727} & 0.94 & 9.48 & \textbf{10.4}\\
 & 10\,000 & 0.203 & 10.5
 & 0.0142 & 9.46 & 10.1 & 19.6\\
\addlinespace
Asymmetric I
 & 100 & 0.297 & 0.107
 & 0.165 & 0.0952 & 10.1 & 10.2\\
 & 1\,000 & 0.46 & 1.05
 & \textbf{0.0897} & 0.945 & 10.5 & \textbf{11.4}\\
 & 10\,000 & 0.31 & 10.4
 & 0.0273 & 9.45 & 10.4 & 19.8\\
\addlinespace
Asymmetric II
 & 100 & 0.836 & 0.106
 & 0.237 & 0.0944 & 10.2 & 10.3\\
 & 1\,000 & 1.1 & 1.05
 & \textbf{0.066} & 0.948 & 10.4 & \textbf{11.4}\\
 & 10\,000 & 0.267 & 10.7
 & 0.0348 & 9.73 & 11.2 & 20.7\\
\bottomrule
\end{tabular}
\end{table}

A comparison at equal path count does not necessarily
reflect the computational cost required to achieve a
prescribed accuracy. To examine the latter, we define
the smallest tested ensemble size at which approach $X$
attains a median forecast MAE below a prescribed
tolerance $\epsilon_{\rm tar}$,
\begin{equation}
 M_X^{\rm first}(\epsilon_{\rm tar})
 =
 \min\left\{
 M\in\{10^2,10^3,10^4\}:
 \widetilde E_X(M)<\epsilon_{\rm tar}
 \right\},
 \label{eq:seom_target_ensemble}
\end{equation}
where $\widetilde E_X(M)$ denotes the median forecast
MAE at path count $M$. This quantity is defined only
when the set is nonempty and refers to the smallest
tested ensemble rather than the minimum ensemble size
in general.

For $\epsilon_{\rm tar}=0.1$, SEOM followed by SAFE
attains the prescribed accuracy with 100 paths for
symmetric system I and 1000 paths for each of the
remaining three systems. The corresponding median wall
times are 9.66, 10.4, 11.4, and 11.4~s, respectively
(bold entries in Table~\ref{tab:pairedcost}).
Direct SEOM does not attain this accuracy at any of
the tested ensemble sizes, and neither approach
attains a median forecast MAE below 0.01.
Consequently, although the combined approach achieves
an accuracy not reached by direct SEOM in these
benchmarks, a computational speedup at matched
accuracy cannot be quantified.

The computational cost of the combined approach can
be further reduced by generating stochastic forces
only over the learning window. In a separate
calculation for symmetric system I at $M=10^4$,
restricting the Fourier grid to $T_L=5/\Delta$
reduces the median history-generation cost from
9.45 to 2.88~s and the total cost from 19.6 to
13.8~s, with a median forecast MAE of 0.0309.
This calculation illustrates the additional savings
possible when both force generation and stochastic
propagation are restricted to the learning window.
However, changing the Fourier grid changes the
stochastic history associated with a given random
seed; the short-grid calculation therefore does
not constitute a paired comparison with the
full-grid benchmark.

\paragraph{Stronger-coupling system.}
\label{subsec:strong_seom}

The computational advantage of analytical extrapolation
is expected to become more pronounced when stochastic
sampling requires substantially larger ensembles.
To examine this regime, we consider the stronger-coupling
system introduced in Sec.~\ref{subsec:seom_model}, with
\[
 (\varepsilon/\Delta,\eta/\Delta,\gamma/\Delta,\beta\Delta)
 =(0,0.5,5,1).
\]
The initial preparation, integration step, learning
duration, and SAFE settings remain unchanged.

We first consider five independent realizations at
each tested path count through $M=10^6$. Within each
realization, larger ensembles retain the stochastic
paths of the smaller ensembles. To investigate the
behavior at substantially larger path counts, we
further extend realization~0 to $M=5\times10^6$,
$10^7$, and $2\times10^7$ by progressively adding
paths generated with new random seeds.

The first five million paths are propagated and timed
afresh. For the 10- and 20-million-path calculations,
the total computational work is obtained by summing
the measured work of the retained batches and the
newly generated paths. SAFE is applied and timed
independently at each ensemble size using the
corresponding complete ensemble-averaged history.

For these large-scale calculations, computational
cost is reported in accumulated single-thread worker
seconds rather than elapsed parallel wall time.
The reported work includes stochastic force generation
and path propagation, with force generation charged
to both approaches. Setup, compilation, disk access,
final ensemble normalization, and evaluation against
HEOM are excluded.

To assess the accuracy of the stochastic learning
histories, we require the median learning-window MAE
defined in Eq.~\eqref{eq:seom_history_mae} to remain
at or below 0.01 at two successive tested ensemble
sizes. This operational criterion measures agreement
with HEOM rather than establishing statistical
convergence in a rigorous sense. Since the ensembles
above $10^6$ paths correspond to a single nested
realization, they provide additional information about
the behavior of that realization but cannot establish
convergence across independent ensembles.

Table~\ref{tab:strongseom} summarizes the learning-window
MAEs, forecast MAEs, and computational work for direct
SEOM and SEOM followed by SAFE.
The entries through $M=10^6$ are medians over five
independent paired realizations, whereas the results
at 5, 10, and 20 million paths correspond to the
same extended realization.

\newcommand{\strongSeomRows}{%
100 & 0.264 & 1.13 & 0.229 & 0.131 & 0.0948 & 26.3 & 26.4 \\
1\,000 & 0.256 & 1.15 & 0.188 & 1.27 & 0.938 & 25 & 26 \\
10\,000 & 0.511 & 2.04 & 0.262 & 11.1 & 9.27 & 30.1 & 39.4 \\
100\,000 & 0.426 & 1.13 & 0.387 & 105 & 131 & 21.2 & 153 \\
1\,000\,000 & 0.0731 & 1.23 & 0.177 & 1\,771 & 1\,639 & 9.18 & 1\,648 \\%
}

\newcommand{\strongSeomSinglePairRows}{%
5\,000\,000$^{*}$ & 0.937 & 0.739 & 0.726 & 8\,500 & 7\,701 & 13.4 & 7\,714 \\
10\,000\,000$^{*}$ & 0.326 & 5.12 & 0.119 & 16\,960 & 15\,365 & 23.2 & 15\,388 \\
20\,000\,000$^{*}$ & 0.126 & 1.09 & 0.226 & 34\,214 & 30\,992 & 10.8 & 31\,003 \\%
}

\begin{table}[htbp]
\centering
\small
\caption{Forecast accuracy and computational work of
direct SEOM and SEOM followed by SAFE for the
stronger-coupling system.
The learning-window and forecast MAEs are evaluated
against HEOM over $0\leq t\Delta\leq5$ and
$5<t\Delta\leq20$, respectively.
Computational work is reported in accumulated
single-thread worker seconds.
Entries through $M=10^6$ are medians over five
independent paired realizations.
Asterisks identify the single paired results at
5, 10, and 20 million paths, obtained by extending
the same realization.
The combined computational cost includes stochastic
history generation and SAFE extrapolation, summed
for each realization before aggregation.}
\label{tab:strongseom}
\begin{tabular}{r r rr rrrr}
\toprule
 & History MAE
 & \multicolumn{2}{c}{Forecast MAE}
 & \multicolumn{4}{c}{Computational work (worker s)}\\
\cmidrule(lr){3-4}
\cmidrule(lr){5-8}
Paths & SEOM & Direct & Hybrid
 & Direct & History & SAFE & Hybrid\\
\midrule
\strongSeomRows
\addlinespace
\strongSeomSinglePairRows
\bottomrule
\end{tabular}
\end{table}

Increasing the ensemble size from $10^5$ to $10^6$
reduces the median learning-window MAE from 0.426
to 0.0731. Nevertheless, even at one million paths,
the prescribed learning-window accuracy is not
attained, with individual history MAEs ranging from
0.0583 to 1.26. These results indicate substantial
variability among independent stochastic realizations
in the stronger-coupling regime.

Despite the remaining inaccuracies in the observed
histories, applying SAFE at $M=10^6$ reduces the
median forecast MAE from 1.23 to 0.177 and the
median computational work from $1.77\times10^3$
to $1.65\times10^3$ worker seconds
(Table~\ref{tab:strongseom}).
The median costs of stochastic history generation
and SAFE extrapolation are 1639 and 9.18 worker
seconds, respectively. In contrast to the
weaker-coupling benchmarks, the computational cost
of SAFE is now small relative to that of stochastic
sampling, and the savings from terminating stochastic
propagation outweigh the additional analytical
optimization cost.

The extended realization allows us to examine whether
these observations persist at substantially larger
ensemble sizes. As the path count increases from
5 to 10 and 20 million, the learning-window MAE
decreases from 0.937 to 0.326 and 0.126, respectively.
Even at 20 million paths, the learning history does
not attain the prescribed error tolerance of 0.01.

The corresponding SAFE forecast MAEs are 0.726,
0.119, and 0.226. Thus, although increasing the
ensemble size improves the agreement of the observed
history with HEOM for this realization, the accuracy
of its analytical continuation does not improve
monotonically. This observation is consistent with
the noise-sensitivity analysis in
Sec.~\ref{subsec:seom_gaussian_noise}, where
perturbations of the observed trajectory affect
both analytical structure selection and the
identification of temporal parameters.

\begin{figure}[htbp]
\centering
\includegraphics[width=0.92\linewidth]
{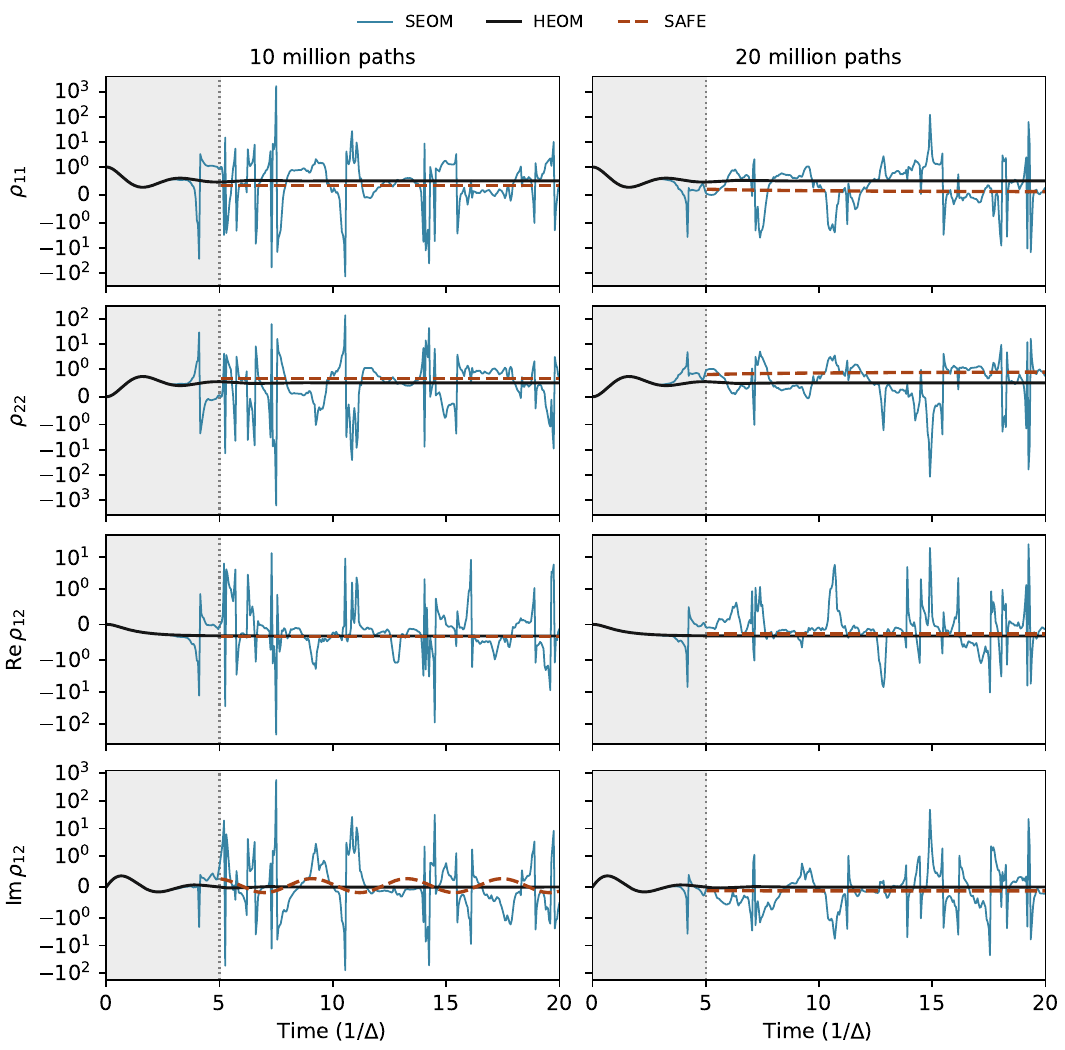}
\caption{Analytical extrapolation of SEOM dynamics
for the stronger-coupling spin--boson system using
10 million (left) and 20 million (right) stochastic
paths from the same nested realization.
The shaded region denotes the learning window
$0\leq t\Delta\leq5$, and the dashed curves show
the analytical continuation obtained by applying
SAFE to the corresponding ensemble-averaged
history.
Direct SEOM and HEOM reference trajectories are
shown over the complete time interval.
The ordinate is linear between $-1$ and 1 and
logarithmic outside this interval to resolve both
the underlying dynamics and the large stochastic
excursions.
Corresponding panels in the two columns use the
same vertical scale.}
\label{fig:strongseom_million}
\end{figure}

Figure~\ref{fig:strongseom_million} compares the
complete RDM dynamics obtained from the 10- and
20-million-path ensembles. Despite the exceptionally
large ensemble sizes, direct stochastic propagation
exhibits substantial deviations from the HEOM
reference at long times.

At $M=10^7$, a large excursion of the directly
propagated RDM at $t\Delta=7.50$ accounts for
67.5\% of the total absolute error over the forecast
window. At this time, the trace of the Hermitized
ensemble mean before normalization is 0.0593.
Division by this small trace in
Eq.~\eqref{eq:seom_ensemble_preprocess} amplifies
the matrix elements. The resulting excursion is
retained in the reported forecast MAE of 5.12.

Increasing the ensemble size to $2\times10^7$
reduces the direct SEOM forecast MAE to 1.09.
For both ensemble sizes, however, analytical
extrapolation from the short learning history
provides substantially lower forecast errors,
with MAEs of 0.119 and 0.226, respectively.

In addition to improving extrapolation accuracy,
SAFE reduces the computational work at both large
ensemble sizes.
At $M=10^7$, direct SEOM requires 16\,960 worker
seconds, whereas stochastic history generation
followed by SAFE requires 15\,388 worker seconds,
including 23.2 worker seconds for SAFE.
At $M=2\times10^7$, the corresponding computational
costs are 34\,214 and 31\,003 worker seconds,
with SAFE contributing only 10.8 worker seconds.
These results correspond to reductions in total
computational work of 9.27\% and 9.39\%,
respectively, at equal path count.

The relatively modest percentage reduction reflects
the timing convention of the paired benchmark,
in which both approaches generate stochastic forces
over the complete time interval. Additional savings
may be possible by restricting force generation
to the learning window, as demonstrated separately
for the weaker-coupling system.

We also examine the positive semidefiniteness of
the directly propagated and analytically reconstructed
RDMs using the numerical criterion
$\lambda_{\min}<-10^{-10}$.
Across the five direct SEOM realizations at
$M=10^6$, between 177 and 253 of the 300 forecast
matrices violate this criterion.
For the extended realization at 5, 10, and
20 million paths, the corresponding numbers of
violations are 229, 224, and 206 for direct SEOM,
and 300, 0, and 0 for SAFE, respectively.

Thus, the analytical continuations obtained from
the 10- and 20-million-path histories remain
positive semidefinite within the adopted numerical
tolerance over the entire forecast interval,
despite the substantial positivity violations in
the corresponding directly propagated SEOM
trajectories. The five-million-path result, however,
demonstrates that positivity is not guaranteed
by the analytical reconstruction.
All predicted matrices are retained in the error
statistics without positivity projection.

\paragraph{Comparison of the computational regimes.}

The accuracy--cost comparison in Fig.~3(f) of the
main text summarizes the results reported in
Tables~\ref{tab:pairedcost} and~\ref{tab:strongseom}.
The solid curves correspond to symmetric system I
at weaker coupling, whereas the dashed curves show
the stronger-coupling medians through $M=10^6$.
The open symbols represent the single paired
comparisons at 5, 10, and 20 million paths from
the extended nested realization.
Since the physical parameters and computational-cost
conventions differ between the weaker- and
stronger-coupling benchmarks, each pair of curves
should be interpreted within its respective benchmark.

These calculations illustrate the dependence of the
computational benefit of SAFE on the cost of generating
the stochastic trajectories.
For the smaller ensembles investigated at weaker
coupling, the additional analytical optimization
cost exceeds the savings from shorter stochastic
propagation, although the combined approach improves
forecast accuracy.
For the stronger-coupling system, stochastic sampling
dominates the computational cost at large ensemble
sizes. Replacing long-time stochastic propagation
with analytical extrapolation consequently improves
both forecast accuracy and computational efficiency
in the million-path median comparison and in the
individual 10- and 20-million-path comparisons.

The extended calculations also demonstrate that
improving the statistical quality of the learning
history does not necessarily produce a monotonic
improvement in analytical extrapolation accuracy.
Moreover, the results at 5, 10, and 20 million paths
characterize a single nested realization rather
than independent ensemble statistics.
The computational advantage demonstrated here
therefore concerns comparisons at equal path count;
the computational cost required by the two approaches
to attain a prescribed forecast accuracy remains
undetermined.

\clearpage

\section{Extension of SAFE to multilevel quantum dynamics}
\label{sec:si_multilevel}

As discussed in the main text, the applicability of
the generalized Bloch representation to arbitrary
finite-dimensional quantum systems does not necessarily
imply that their dynamics can be extrapolated with
comparable accuracy. As the system dimension increases,
individual Bloch coefficients may contain several
relaxation and oscillatory contributions whose
characteristic parameters are difficult to resolve
from a short trajectory.

To examine the interplay between temporal-library
expressivity, learning duration, and mode identifiability,
we consider locally dephased chains governed by
time-independent Lindblad generators. The known
generators provide an independent reference for
assessing both the reconstructed RDM dynamics and
the physical temporal contributions identified by SAFE.

\subsection{Reference dynamics and computational protocol}
\label{subsec:si_chain_model}

\paragraph{Physical model and reference dynamics.}
We consider nested chains of $N=2$, 3, and 4 sites
with nearest-neighbor coupling and local dephasing.
The Hamiltonian $H_N$ is the leading $N\times N$
principal submatrix of
\begin{equation}
 \frac{H_4}{\Delta}=
 \begin{pmatrix}
  0&1&0&0\\
  1&0.4&0.65&0\\
  0&0.65&-0.3&0.8\\
  0&0&0.8&0.2
 \end{pmatrix},
 \label{eq:si_chain_hamiltonian}
\end{equation}
where $\Delta$ sets the energy scale.
The nested construction preserves the site energies
and couplings of the smaller chain when an additional
site is introduced.

With $\hbar=1$, the RDM evolves according to the
Lindblad master equation
\begin{equation}
\begin{split}
 \dot{\rho}_{\mathrm S}
 =\mathcal L_N[\rho_{\mathrm S}]
 ={}&-\mathrm i[H_N,\rho_{\mathrm S}]\\
 &+\gamma_\phi\sum_{j=1}^{N}
 \left(
 P_j\rho_{\mathrm S}P_j
 -\tfrac12\{P_j,\rho_{\mathrm S}\}
 \right),
\end{split}
\label{eq:si_chain_lindblad}
\end{equation}
where $P_j=|j\rangle\langle j|$ denotes the projector
onto site $j$, and $\gamma_\phi=0.18\Delta$ is the
local dephasing rate. All systems are initially
localized at site 1, $\rho_{\mathrm S}(0)=P_1$.

Since $\sum_jP_j=\mathbb I_N$, the matrix elements
of the dissipative term are
\begin{equation}
 \bigl(\mathcal D[\rho_{\mathrm S}]\bigr)_{jk}
 =
 \begin{cases}
 0, & j=k,\\
 -\gamma_\phi\rho_{jk}, & j\ne k.
 \end{cases}
\end{equation}
Local dephasing thus directly damps the coherences
without directly redistributing populations.
The relaxation rates of the coupled Liouvillian
modes need not, however, coincide with $\gamma_\phi$.

The reference dynamics are obtained from
\begin{equation}
 \rho_{\mathrm S}^{\mathrm{ref}}(t)
 =
 e^{t\mathcal L_N}[P_1].
 \label{eq:si_chain_reference}
\end{equation}
Under column-wise vectorization, the matrix
representation of the Lindblad generator is
\begin{equation}
\begin{split}
 \mathbf L_N={}&
 -\mathrm i
 \left(
 \mathbb I_N\otimes H_N
 -H_N^{\mathsf T}\otimes\mathbb I_N
 \right)\\
 &+\gamma_\phi
 \left(
 \sum_{j=1}^{N}P_j^{\mathsf T}\otimes P_j
 -\mathbb I_{N^2}
 \right),
\end{split}
\end{equation}
where $\otimes$ denotes the Kronecker product and
$\mathbb I_d$ is the identity matrix of dimension $d$.
The reference trajectory is consequently evaluated as
\begin{equation}
 \operatorname{vec}\rho_{\mathrm S}^{\mathrm{ref}}(t)
 =
 e^{t\mathbf L_N}\operatorname{vec}P_1.
\end{equation}
For each system, we generate 401 samples at
$t_i=i\delta t$, $i=0,\ldots,400$, with
$\delta t=0.05/\Delta$, covering the interval
$0\leq t\Delta\leq20$.
Independent numerical integration agrees with the
matrix-exponential solution within
$6.4\times10^{-13}$ per matrix element.

\paragraph{Temporal libraries and SAFE settings.}
\label{subsec:si_chain_libraries}

To investigate whether the extrapolation of multilevel
dynamics requires richer temporal representations,
we construct three nested libraries,
\[
 \mathcal L_2\subset\mathcal L_3\subset\mathcal L_4,
\]
by augmenting the original twelve candidate structures
introduced in Sec.~S1 with combinations of exponential
relaxation ($E$) and exponentially damped oscillation
($O$).

For a diagonalizable, time-independent Lindblad generator,
these blocks correspond to the functional forms
associated with real nonzero eigenvalues and
complex-conjugate eigenvalue pairs, respectively.
Library enrichment therefore increases the number of
relaxation and oscillatory contributions that can be
represented within an individual Bloch coefficient.

Table~\ref{tab:chain_library_structures} summarizes
the construction of the three libraries.
Repeated temporal blocks have independent shape
parameters. For example, the candidate structure
$E+O+O$ is represented by
\begin{equation}
\begin{split}
 f(t)={}&b_0+b_1e^{-g_1u}\\
 &+\sum_{m=2}^{3}e^{-g_mu}
 \left[
 B_m\cos(\omega_mu)+C_m\sin(\omega_mu)
 \right],
\end{split}
\end{equation}
where $u=t-t_0$.
Each oscillatory block is counted as one temporal
mode, with its sine and cosine quadratures treated
together. The constant offset $b_0$ is excluded
from the mode count.

\begin{table*}[htbp]
\centering
\caption{Construction of the nested temporal libraries
used in the multilevel investigation.
$\mathcal L_2$ is the original library defined in
Sec.~S1, while $\mathcal L_3$ and $\mathcal L_4$
admit up to three and four temporal modes per
coefficient, respectively.
Additional candidate structures are listed relative
to the preceding library.
$E$ and $O$ denote exponential relaxation and
exponentially damped oscillation, respectively.
Every candidate includes a constant offset, which
is excluded from the mode count.}
\label{tab:chain_library_structures}
\begin{tabular}{@{}ccp{0.53\linewidth}c@{}}
\toprule
Library & Maximum modes & Additional candidate structures
& Total\\
\midrule
$\mathcal L_2$ & 2
 & Original library (Sec.~S1)
 & 12\\
$\mathcal L_3$ & 3
 & $E+E$, $O+O$, $E+E+E$, $E+E+O$,
   $E+O+O$, $O+O+O$
 & 18\\
$\mathcal L_4$ & 4
 & $E+E+E+E$, $E+E+E+O$, $E+E+O+O$,
   $E+O+O+O$, $O+O+O+O$
 & 23\\
\bottomrule
\end{tabular}
\end{table*}

The RDM trajectories are transformed into
$N^2-1=3$, 8, and 15 real-valued coefficients
for the two-, three-, and four-site systems,
respectively, using the generalized Gell-Mann
representation of Sec.~\ref{subsec:suN_expansion}.
SAFE receives only the sampled coefficients within
the learning window. Neither the Lindblad generator
nor its eigenvalues enter the analytical search.

All three libraries employ the parameter-identification
and structure-selection procedures described in
Sec.~S1, including basis normalization, the
sparse-amplitude threshold of $10^{-4}$ in normalized
coordinates, the nonlinear loss, predictive validation,
and the complexity criterion.
For the additional candidate structures, three
deterministic initializations are constructed by
staggering the initial decay rates and frequencies
of repeated temporal blocks.

At $T_L=5/\Delta$, the learning window contains
101 observations, giving the internal validation
cutoffs $\mathcal C=\{50,65,80\}$.
Other learning durations employ the same chronological
cutoff rule. Following structure selection, the
parameters are refined using the complete learning
window, and the resulting expressions are evaluated
at future times to reconstruct the RDM dynamics.

All baseline library comparisons use the original
SAFE selection protocol without the optional
conditioning and cancellation screening introduced
in Sec.~\ref{sec:conditioning_screen}.

\subsection{Library expressivity, extrapolation accuracy,
and positivity}
\label{subsec:si_chain_accuracy}

\paragraph{Extrapolation of population and coherence dynamics.}

Figure~4(a--c) of the Letter illustrates the effect of increasing system
dimension on the extrapolation of the same imaginary
coherence component. Here, we extend that comparison
to all independent RDM elements and all three
temporal libraries.

\begin{figure}[p]
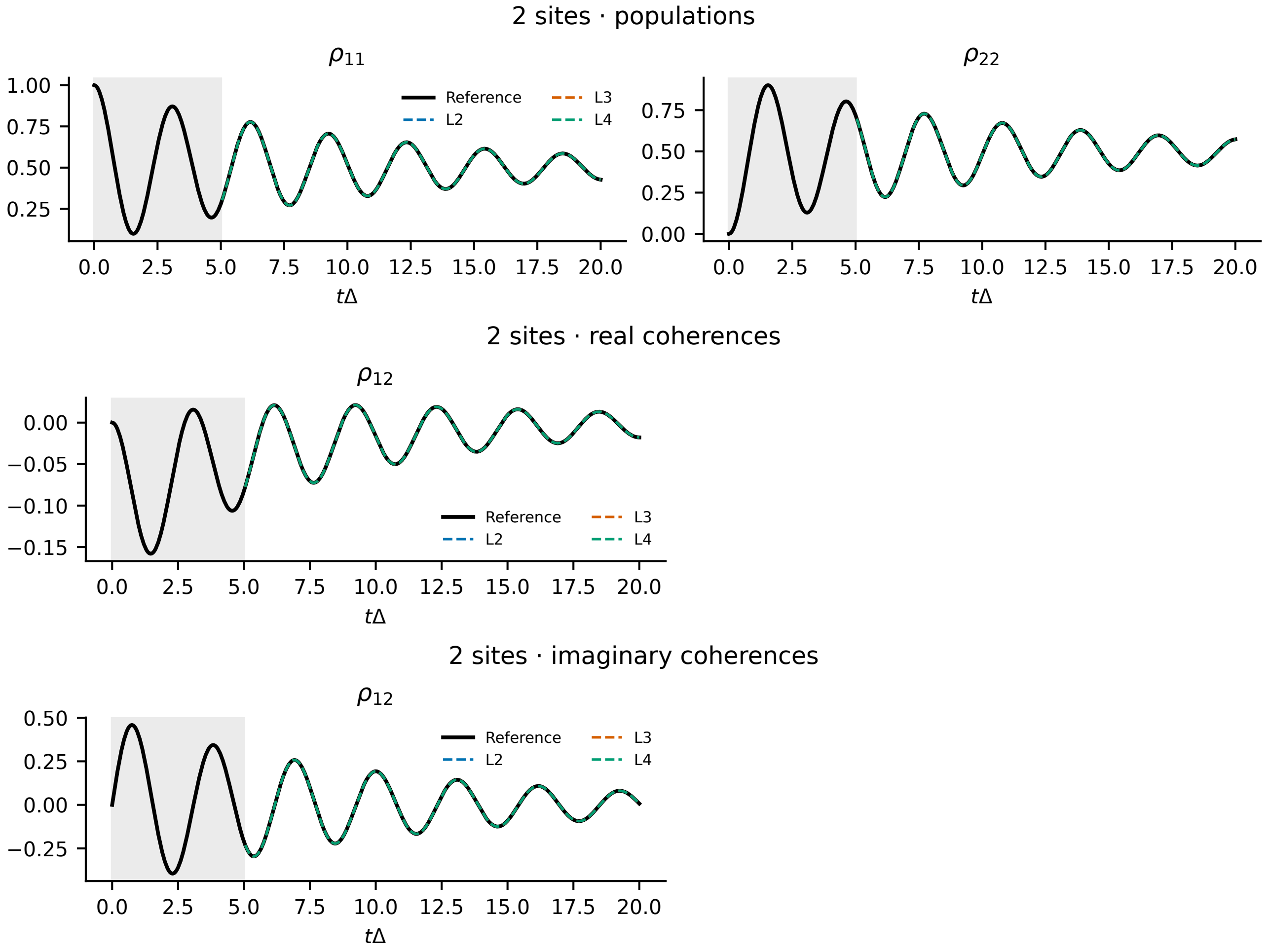

\centering
\includegraphics[width=\linewidth,page=7]
{results/multilevel_safe/figures/supplementary/multilevel.pdf}\par
\includegraphics[width=\linewidth,page=8]
{results/multilevel_safe/figures/supplementary/multilevel.pdf}\par
\includegraphics[width=\linewidth,page=9]
{results/multilevel_safe/figures/supplementary/multilevel.pdf}
\caption{Population and coherence dynamics of the
two-site chain.
From top to bottom: site populations, real part
of the coherence, and imaginary part of the coherence.
SAFE forecasts obtained using the temporal libraries
$\mathcal L_2$, $\mathcal L_3$, and $\mathcal L_4$
are compared with the Lindblad reference.
All forecasts use a learning duration of
$T_L=5/\Delta$.}
\label{fig:si_chain_two}
\end{figure}

\begin{figure}[p]
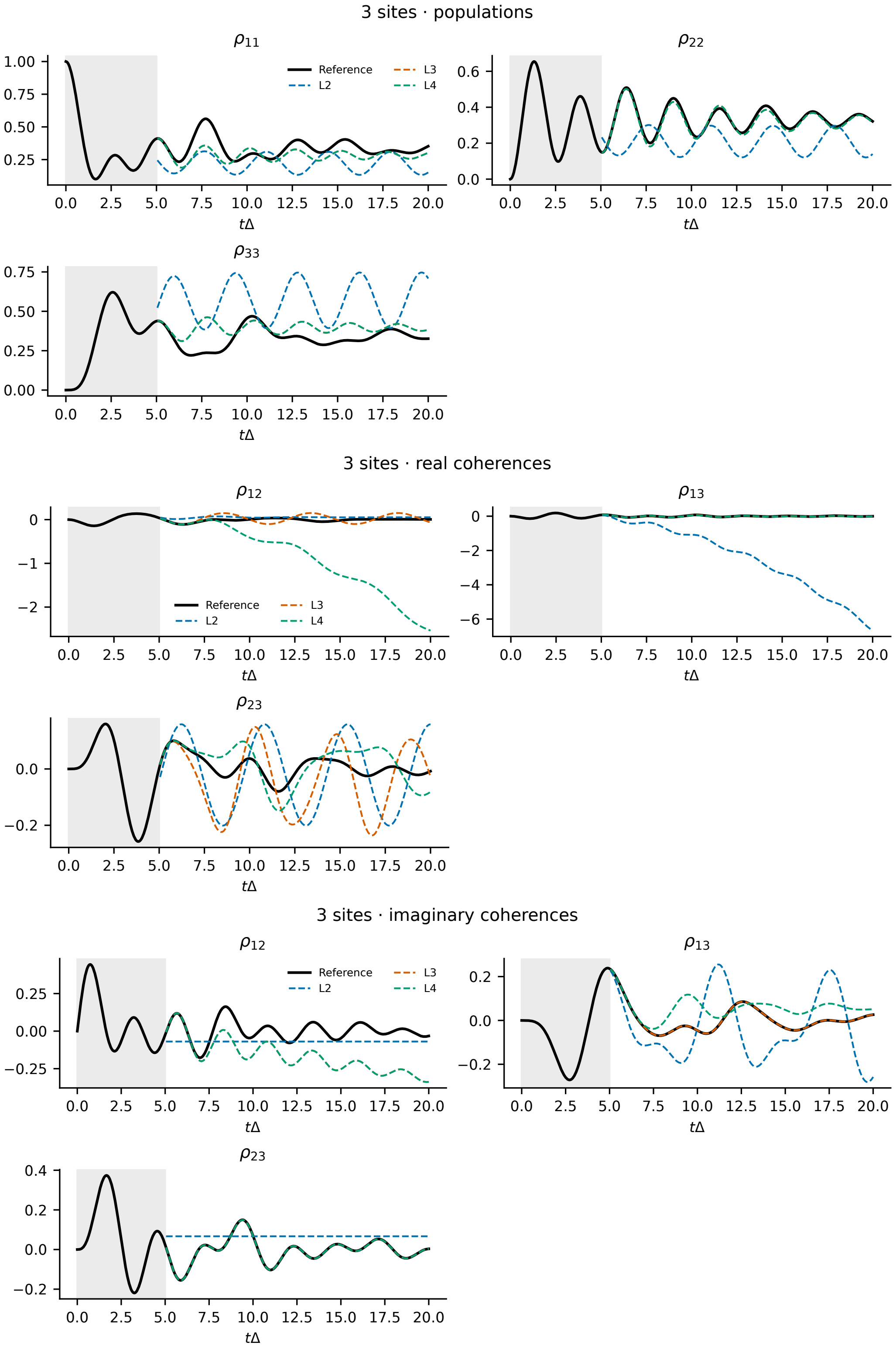

\centering
\includegraphics[width=0.80\linewidth,page=10]
{results/multilevel_safe/figures/supplementary/multilevel.pdf}\par
\includegraphics[width=0.80\linewidth,page=11]
{results/multilevel_safe/figures/supplementary/multilevel.pdf}\par
\includegraphics[width=0.80\linewidth,page=12]
{results/multilevel_safe/figures/supplementary/multilevel.pdf}
\caption{Population and coherence dynamics of the
three-site chain.
From top to bottom: site populations, real parts
of the three independent coherences, and their
imaginary parts.
The Lindblad reference is compared with SAFE forecasts
obtained using $\mathcal L_2$, $\mathcal L_3$, and
$\mathcal L_4$ from the same learning history through
$T_L=5/\Delta$.}
\label{fig:si_chain_three}
\end{figure}

\begin{figure}[p]
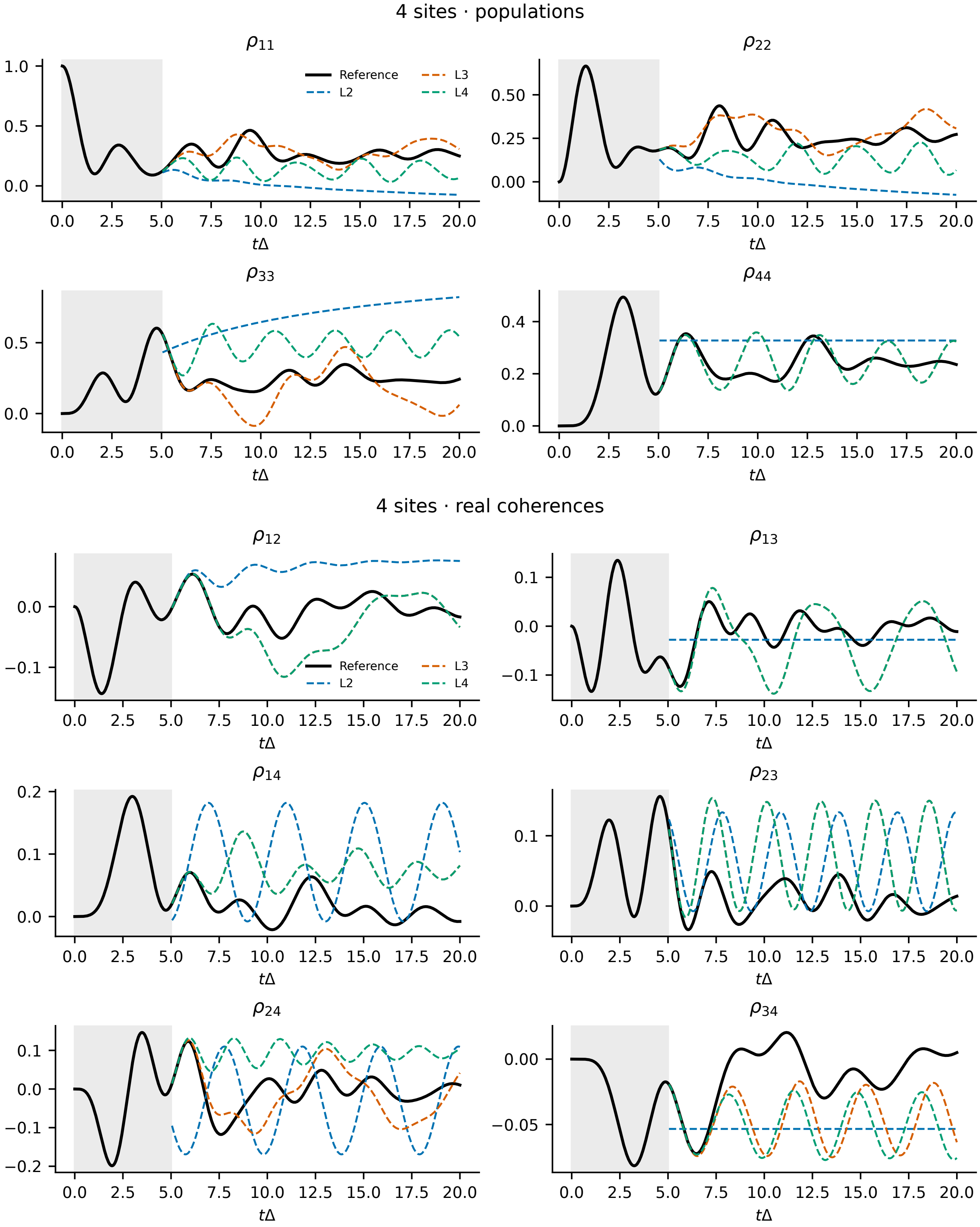

\centering
\includegraphics[width=0.96\linewidth,page=13]
{results/multilevel_safe/figures/supplementary/multilevel.pdf}\par
\includegraphics[width=0.96\linewidth,page=14]
{results/multilevel_safe/figures/supplementary/multilevel.pdf}
\caption{Population dynamics (top) and real parts
of the six independent coherences (bottom) for the
four-site chain.
SAFE forecasts obtained using $\mathcal L_2$,
$\mathcal L_3$, and $\mathcal L_4$ are compared
with the Lindblad reference at a fixed learning
duration of $T_L=5/\Delta$.
The corresponding imaginary coherence components
are shown in Fig.~\ref{fig:si_chain_four_imag}.}
\label{fig:si_chain_four_real}
\end{figure}

\begin{figure}[p]
\centering
\includegraphics[width=\linewidth,page=15]
{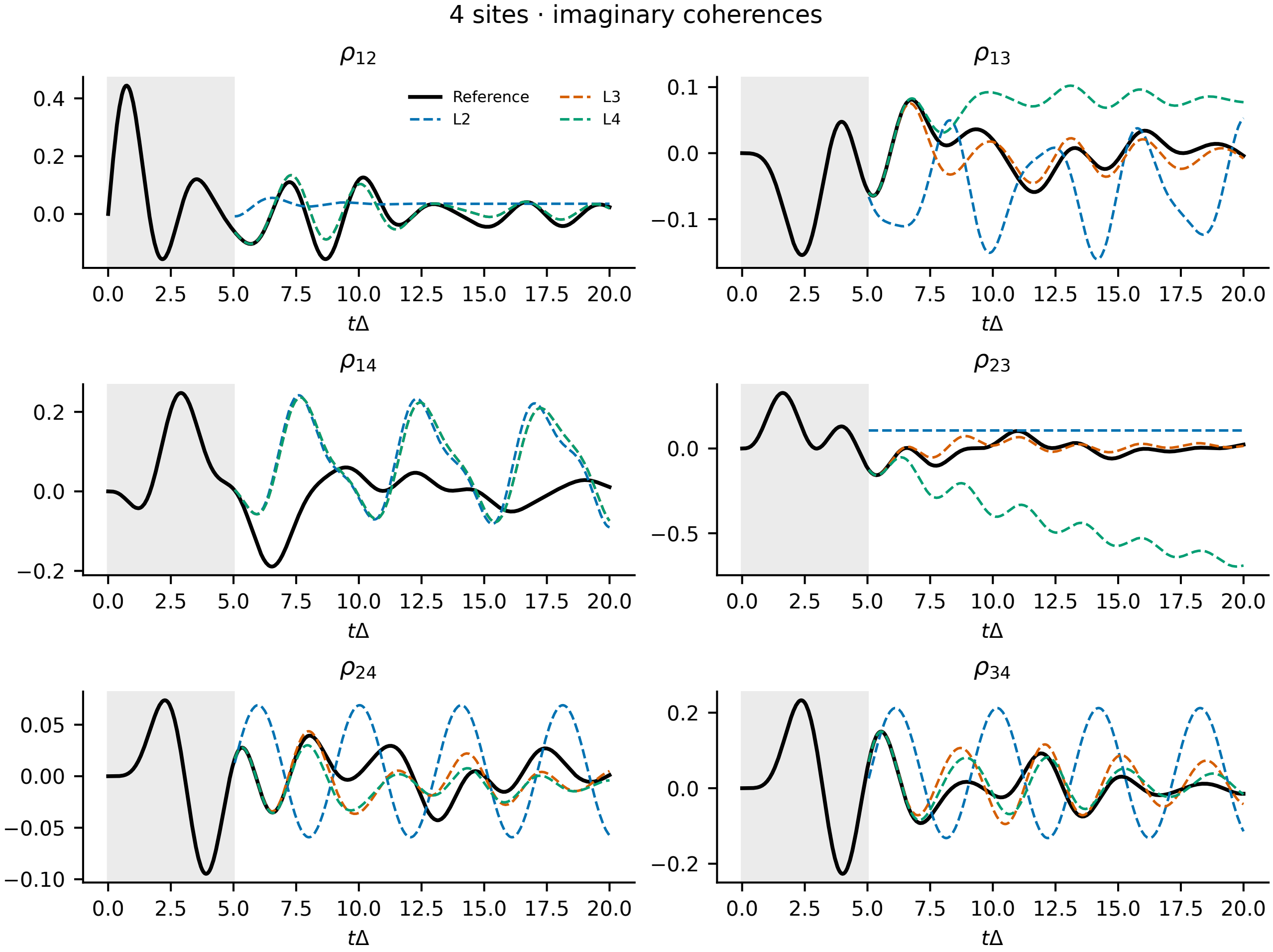}
\caption{Imaginary parts of the six independent
coherences of the four-site chain.
The Lindblad reference and SAFE forecasts correspond
to the same learning history and temporal libraries
as in Fig.~\ref{fig:si_chain_four_real},
with $T_L=5/\Delta$.
Together, the two figures provide the complete
population and coherence dynamics of the four-site
system.}
\label{fig:si_chain_four_imag}
\end{figure}

Figure~\ref{fig:si_chain_two} presents the complete
population and coherence dynamics of the two-site
system, while Fig.~\ref{fig:si_chain_three} gives
the corresponding results for the three-site system.
For the four-site system, the populations and real
parts of the coherences are shown in
Fig.~\ref{fig:si_chain_four_real}, and the imaginary
parts are shown in Fig.~\ref{fig:si_chain_four_imag}.
All forecasts use the same learning duration
$T_L=5/\Delta$.
Only the upper-triangular coherences are displayed,
since the remaining coherences follow from Hermiticity.

To quantify the accuracy of the reconstructed RDMs,
we calculate the mean half trace norm of the deviation
from the Lindblad reference over a forecast duration
$T_F$,
\begin{equation}
 \overline D(T_L,T_F)
 =
 \frac{1}{m}
 \sum_{i=1}^{m}D(T_L+i\delta t),
 \qquad
 m=\frac{T_F}{\delta t},
 \label{eq:si_chain_meanD}
\end{equation}
where $m$ is the number of future samples and
$D(t)$ is defined in
Eq.~\eqref{eq:si_heom_matrix_deviation}, using
the Lindblad reference of
Eq.~\eqref{eq:si_chain_reference}.
When the predicted matrices are physical density
operators, $\overline D$ corresponds to the mean
trace distance over the forecast interval.

\paragraph{Influence of learning duration and library expressivity.}

Figure~4(d) of the Letter
shows the dependence of $\overline D$ on the learning
duration for the original library $\mathcal L_2$,
whereas panel (e) compares the three libraries at
$T_L=5/\Delta$.
In both cases, the forecast duration is fixed at
$T_F=5/\Delta$, corresponding to 100 future samples.
Table~\ref{tab:chain_library} extends these comparisons
to selected longer learning durations.

\begin{table}[htbp]
\centering
\caption{Influence of learning duration and temporal-library
expressivity on multilevel extrapolation accuracy.
The reported quantity is the mean half trace norm
$\overline D(T_L,T_F)$ defined in
Eq.~\eqref{eq:si_chain_meanD}, evaluated over the
first 100 forecast samples ($T_F=5/\Delta$).
Within each row, the system, learning history,
and forecast interval are identical for all three
libraries.
All forecasts employ the original SAFE selection rule
without conditioning or cancellation screening.}
\label{tab:chain_library}
\begin{tabular}{rrrrr}
\toprule
Sites & $T_L\Delta$
& $\mathcal L_2$ & $\mathcal L_3$ & $\mathcal L_4$\\
\midrule
2 & 5
 & $1.13\times10^{-8}$
 & $1.93\times10^{-8}$
 & $1.93\times10^{-8}$\\
3 & 5
 & 0.706 & 0.18 & 0.2\\
3 & 15
 & 0.0551 & 0.00436 & $3.36\times10^{-5}$\\
4 & 5
 & 0.646 & 0.29 & 0.454\\
4 & 12.5
 & 0.153 & 0.159 & 1.11\\
4 & 15
 & 0.108 & 0.111 & 0.0816\\
\bottomrule
\end{tabular}
\end{table}

For $T_L=T_F=5/\Delta$, the original library
$\mathcal L_2$ reproduces the two-site dynamics
with $\overline D=1.13\times10^{-8}$.
Library enrichment produces no appreciable
improvement, indicating that the original library
is sufficiently expressive for the investigated
two-site dynamics.

For the three- and four-site systems, the corresponding
errors increase to 0.706 and 0.646, respectively.
Enriching the library reduces these errors, although
$\mathcal L_3$ outperforms $\mathcal L_4$ in both
systems at this learning duration.
The additional temporal modes therefore do not
necessarily improve extrapolation when the available
history is short.

At $T_L=15/\Delta$, extending $\mathcal L_2$ to
$\mathcal L_4$ reduces $\overline D$ from 0.0551
to $3.36\times10^{-5}$ for the three-site system
and from 0.108 to 0.0816 for the four-site system.
Conversely, for the four-site system at
$T_L=12.5/\Delta$, the same library enrichment
increases the error from 0.153 to 1.11.

These results demonstrate that greater representational
capacity alone does not guarantee improved extrapolation.
Its benefit depends on whether the observed dynamics
provide sufficient information to constrain the
additional temporal parameters.
Comparisons within each row of
Table~\ref{tab:chain_library} isolate the effect
of library enrichment, whereas varying $T_L$ also
changes the physical interval being forecast.

\paragraph{Physical consistency.}
\label{subsec:si_chain_positivity}

Although the generalized Bloch reconstruction
preserves Hermiticity and unit trace, positive
semidefiniteness is not enforced.
To assess the physical consistency of the forecasts,
we calculate the fraction of predicted matrices
violating the numerical positivity criterion,
\begin{equation}
 p_{\mathrm{viol}}
 =
 \frac{1}{m}\sum_{i=1}^{m}
 \mathbf 1
 \left[
 \lambda_{\min}
 \bigl(\widehat{\rho}_{\mathrm S}(T_L+i\delta t)\bigr)
 <-10^{-10}
 \right],
 \label{eq:si_chain_psd_fraction}
\end{equation}
where $\lambda_{\min}$ denotes the smallest
eigenvalue of the reconstructed RDM and
$\mathbf 1[\cdot]$ is the indicator function.
The severity of the largest violation is characterized
by the minimum eigenvalue over the forecast interval,
\begin{equation}
 \lambda_{\mathrm{worst}}
 =
 \min_{1\leq i\leq m}
 \lambda_{\min}
 \bigl(\widehat{\rho}_{\mathrm S}(T_L+i\delta t)\bigr).
\end{equation}

\begin{figure}[p]
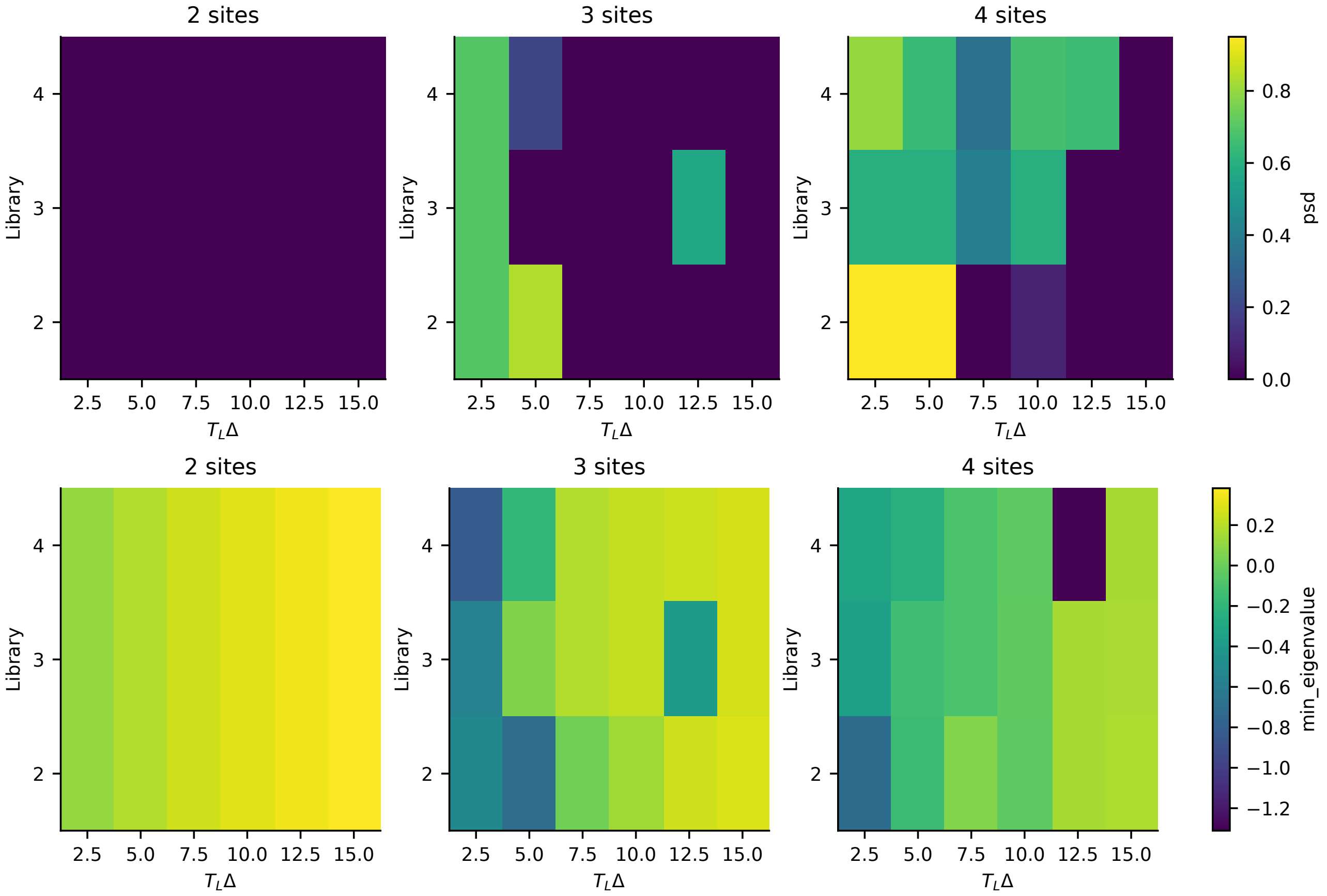

\centering
\includegraphics[width=\linewidth,page=4]
{results/multilevel_safe/figures/supplementary/multilevel.pdf}\par
\includegraphics[width=\linewidth,page=5]
{results/multilevel_safe/figures/supplementary/multilevel.pdf}
\caption{Physical consistency of the reconstructed
RDMs as a function of learning duration for the
multilevel systems and the three temporal libraries.
Upper panels: fraction of forecast matrices violating
the numerical positivity criterion
$\lambda_{\min}<-10^{-10}$, as defined in
Eq.~\eqref{eq:si_chain_psd_fraction}.
Lower panels: smallest eigenvalue encountered over
the forecast interval.
Both diagnostics are evaluated over the subsequent
$T_F=5/\Delta$.
No positivity projection is applied.}
\label{fig:si_chain_positivity}
\end{figure}

Figure~\ref{fig:si_chain_positivity} presents both
diagnostics as functions of the learning duration
for the three temporal libraries.
The upper panels quantify the fraction of future
matrices violating positivity, whereas the lower
panels show the smallest eigenvalue encountered.
Both quantities are evaluated over the subsequent
$T_F=5/\Delta$, consistent with the forecast interval
used in Table~\ref{tab:chain_library}.

These diagnostics complement the matrix-deviation
measure by distinguishing the frequency and severity
of positivity violations.
All predicted matrices are retained in the error
statistics without positivity projection.

\paragraph{Complexity of the identified temporal representations.}

To characterize the complexity of the selected
analytical expressions, let $M_k^{\mathrm{act}}$
denote the number of active temporal blocks retained
for coefficient $a_k$ after sparse selection and
full-history refinement.
The mean number of active temporal modes per
Bloch coefficient is
\begin{equation}
 \overline M_{\mathrm{act}}
 =
 \frac{1}{N^2-1}
 \sum_{k=1}^{N^2-1}M_k^{\mathrm{act}},
\end{equation}
where the constant offset is excluded and each
oscillatory block is counted as a single mode.

Figure~4(f) of the Letter
shows the distribution of $M_k^{\mathrm{act}}$
across the generalized Bloch coefficients for
$\mathcal L_4$ at $T_L=5/\Delta$.
The mean active-mode counts for the three- and
four-site systems are 3.50 and 3.33, respectively.

The similar mode counts do not imply that the
two systems contain comparable numbers of physical
temporal contributions or that their characteristic
frequencies and decay rates have been accurately
identified.
To distinguish representational complexity from
physical mode identification, we next compare the
extracted temporal contributions with the spectrum
of the Lindblad generator.

\subsection{Identification of physical Liouvillian contributions}
\label{subsec:si_chain_modes}

As discussed in the main text, the number of temporal
modes retained by SAFE does not necessarily reflect
the number of physical contributions recovered from
the observed dynamics. The known Lindblad generator
provides an independent reference for assessing whether
the identified relaxation rates and oscillation
frequencies correspond to those governing the reference
evolution.

\paragraph{Reference spectrum and observable contributions.}

Let $R_j$ denote a right eigenmatrix of the Lindblad
generator,
\begin{equation}
 \mathcal L_N[R_j]=\lambda_jR_j.
\end{equation}
For a complete eigenmatrix basis, the initial state
and reference dynamics can be expressed as
\begin{align}
 \rho_{\mathrm S}(0)&=\sum_j c_jR_j,\\
 \rho_{\mathrm S}^{\mathrm{ref}}(t)
 &=\sum_j c_jR_je^{\lambda_jt},
\end{align}
where the expansion coefficients are determined using
the dual left eigenmatrices $L_j$,
\begin{equation}
 c_j=\operatorname{Tr}
 \left[L_j^\dagger\rho_{\mathrm S}(0)\right],
 \qquad
 \operatorname{Tr}(L_j^\dagger R_l)=\delta_{jl}.
\end{equation}

Using the generalized Bloch representation of
Sec.~\ref{subsec:suN_expansion}, the contribution
of eigenmode $j$ to coefficient $a_k(t)$ is
\begin{equation}
 a_{kj}(t)=d_{kj}e^{\lambda_jt},
 \qquad
 d_{kj}=2c_j\operatorname{Tr}(\mathfrak S_kR_j).
 \label{eq:si_chain_physical_mode}
\end{equation}
A real nonzero eigenvalue $\lambda_j=-g_j$
generates an exponential relaxation contribution,
whereas complex-conjugate eigenvalue pairs
$\lambda_{j,\pm}=-g_j\pm\mathrm i\omega_j$
combine into real damped oscillatory contributions,
\begin{equation}
 a_{kj}^{\mathrm{pair}}(t)=
 e^{-g_jt}
 \left[
 B_{kj}\cos(\omega_jt)
 +C_{kj}\sin(\omega_jt)
 \right],
\end{equation}
where $B_{kj}=2\operatorname{Re}d_{kj}$ and
$C_{kj}=-2\operatorname{Im}d_{kj}$, with $d_{kj}$
taken from the positive-frequency partner.
These functional forms motivate the exponential
and oscillatory blocks used to enrich the temporal
libraries in Table~\ref{tab:chain_library_structures}.

The contribution of a Liouvillian eigenmode to a
particular Bloch coefficient depends on both the
initial state and its projection onto the corresponding
generator $\mathfrak S_k$. Consequently, not every
Liouvillian eigenmode contributes appreciably to
every coefficient.

\paragraph{Activity of reference contributions.}

After combining complex-conjugate partners and
excluding stationary contributions, let
$q_{kj}^{\mathrm{ref}}(t)$ denote an individual
nonstationary contribution to coefficient $a_k(t)$.
Its RMS magnitude over the complete reference
trajectory is
\begin{equation}
 R_{kj}=
 \left[
 \frac{1}{401}
 \sum_{i=0}^{400}
 \left|q_{kj}^{\mathrm{ref}}(t_i)\right|^2
 \right]^{1/2}.
\end{equation}
The activity relative to the strongest nonstationary
contribution to the same coefficient is defined as
\begin{equation}
 \chi_{kj}=\frac{R_{kj}}{\max_l R_{kl}},
\end{equation}
where the maximum is taken over all nonstationary
contributions to coefficient $a_k$.
If all contributions vanish, the coefficient has
no active nonstationary modes.

A reference contribution is classified as active
when $\chi_{kj}\geq\chi_{\min}$. We consider three
activity thresholds,
\[
 \chi_{\min}\in\{0.001,0.01,0.05\},
\]
corresponding to 0.1\%, 1\%, and 5\% of the strongest
nonstationary contribution, respectively.
Since the same Liouvillian eigenmode may contribute
to several Bloch coefficients, the resulting counts
refer to observable--mode contributions rather than
distinct Liouvillian eigenvalues.

The complete reference trajectory is used exclusively
for this retrospective analysis. Neither the generator
nor its spectrum enters the SAFE search.

\paragraph{Matching extracted and reference modes.}

An extracted exponential or oscillatory block is
matched to an active reference contribution of the
same type within the same Bloch coefficient when
\begin{equation}
 \left|g-g^{\mathrm{ref}}\right|\leq0.05\Delta,
 \qquad
 \left|\omega-\omega^{\mathrm{ref}}\right|
 \leq0.15\Delta,
\end{equation}
where the frequency condition applies only to
oscillatory contributions.
Persistent oscillations are assigned $g=0$, whereas
generalized relaxation functions and algebraic tails
are not assigned individual Liouvillian eigenvalues.

Matching is performed through a one-to-one assignment
within each coefficient, first maximizing the number
of matched contributions and then minimizing their
total parameter discrepancy in units of the respective
tolerances. This procedure assesses agreement in
relaxation rates and oscillation frequencies rather
than amplitude accuracy or unique physical
identification.

\begin{figure}[p]
\centering
\includegraphics[width=\linewidth]
{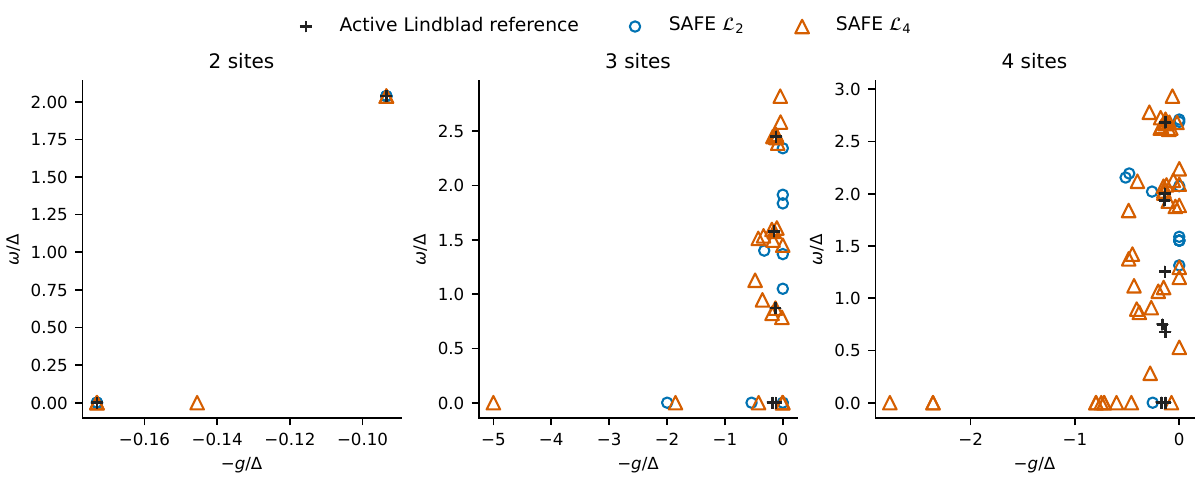}
\caption{Comparison of active reference contributions
and temporal modes extracted by SAFE from learning
histories through $T_L=5/\Delta$. Crosses mark Lindblad
reference contributions meeting the 1\% activity threshold.
Open circles and triangles mark modes extracted with
$\mathcal L_2$ and $\mathcal L_4$, respectively.
The axes show the negative relaxation rate $-g$ and
angular frequency $\omega$, both in units of $\Delta$.}
\label{fig:si_chain_spectrum}
\end{figure}

Figure~\ref{fig:si_chain_spectrum} compares the
extracted temporal modes with the active reference
contributions in the complex Liouvillian plane
at $T_L=5/\Delta$, allowing their relaxation rates
and oscillation frequencies to be examined
simultaneously.

\paragraph{Influence of learning duration and library capacity.}

Table~\ref{tab:chain_mode_matches} reports the number
of matched contributions obtained using $\mathcal L_4$
at $T_L=5/\Delta$ and $15/\Delta$ for the three
activity thresholds. The 1\% threshold corresponds
to the mode-recovery results discussed in the main
text, while the remaining thresholds assess the
dependence of these results on the definition of an
active reference contribution.

\begin{table}[htbp]
\centering
\caption{Recovery of physical Liouvillian contributions
using the temporal library $\mathcal L_4$.
Each entry reports the number of matched contributions
relative to the number of active reference contributions
at the indicated activity threshold $\chi_{\min}$.
Activity is defined relative to the strongest
nonstationary contribution within each Bloch coefficient.
Matching is performed independently within each
coefficient, and the counts are summed over all
coefficients. A Liouvillian eigenvalue may therefore
contribute more than once to the reported counts.}
\label{tab:chain_mode_matches}
\begin{tabular}{rrrrr}
\toprule
Sites & $T_L\Delta$ & 0.1\% & 1\% & 5\%\\
\midrule
2 & 5  & 6/6    & 5/5    & 4/4\\
2 & 15 & 6/6    & 5/5    & 4/4\\
3 & 5  & 12/34  & 12/31  & 12/26\\
3 & 15 & 31/34  & 29/31  & 26/26\\
4 & 5  & 16/132 & 16/123 & 15/109\\
4 & 15 & 31/132 & 31/123 & 31/109\\
\bottomrule
\end{tabular}
\end{table}

For the two-site system, all active reference
contributions are matched at both learning durations
and all three activity thresholds, consistent with
the highly accurate RDM forecasts reported in
Table~\ref{tab:chain_library}.

For the three-site system, extending the learning
duration from $5/\Delta$ to $15/\Delta$ increases
the number of matched contributions from 12 to 29
out of 31 at the 1\% activity threshold.
At the longer duration, all 26 contributions meeting
the 5\% threshold are matched.
This improved resolution of the physical temporal
contributions accompanies the substantial reduction
in extrapolation error reported in
Table~\ref{tab:chain_library}.

For the four-site system, the corresponding number
of matches increases from 16 to 31 out of 123 at
the 1\% threshold. Even at $T_L=15/\Delta$, only
31 of the 109 contributions meeting the 5\%
activity threshold are matched.

The limited recovery in the four-site system also
reflects the finite representational capacity of
the analytical library. Since $\mathcal L_4$ admits
at most four temporal blocks per coefficient, the
total number of retained blocks cannot exceed
\begin{equation}
 4(N^2-1)=60
 \qquad (N=4).
\end{equation}
This upper bound is substantially below the 123
active reference contributions at the 1\% threshold.
Complete recovery is therefore impossible under
the adopted one-to-one matching criterion, although
accurate finite-interval forecasts do not necessarily
require the recovery of every individual reference
contribution.

These results explain why the similar active-mode
counts of the three- and four-site systems reported
in panel (f) of the multilevel figure in the main
text do not imply comparable physical mode recovery.
Library capacity and the information available within
the learning history impose distinct limitations
on the identification of temporal contributions.

\paragraph{Origin of the three-site coherence error.}
\label{subsec:si_chain_coherence_failure}

To understand the large extrapolation error of the
three-site system with $\mathcal L_2$ at $T_L=5/\Delta$,
we examine the analytical representation of
$2\operatorname{Re}\rho_{13}$ discussed in the main
text.

The reference trajectory contains three damped
oscillatory contributions meeting the 1\% activity
threshold, whose characteristic frequencies and
relaxation rates are listed in
Table~\ref{tab:chain_coherence_modes}.

\begin{table}[htbp]
\centering
\caption{Characteristic angular frequencies and
relaxation rates of the active reference contributions
to $2\operatorname{Re}\rho_{13}$ in the three-site
chain. Only contributions meeting the 1\% activity
threshold are included.}
\label{tab:chain_coherence_modes}
\begin{tabular}{crr}
\toprule
Contribution & $\omega/\Delta$ & $g/\Delta$\\
\midrule
1 & 2.450 & 0.115\\
2 & 1.578 & 0.149\\
3 & 0.871 & 0.126\\
\bottomrule
\end{tabular}
\end{table}

In contrast, SAFE selects two persistent oscillations
with frequencies $1.32\times10^{-5}\Delta$ and
$2.343\Delta$. Although the second frequency lies
within the matching tolerance of the strongest
reference contribution, its zero damping fails
the relaxation-rate criterion. Neither extracted
oscillation is therefore matched to an active
reference contribution.

\begin{figure}[htbp]
\centering
\includegraphics[width=.86\linewidth]
{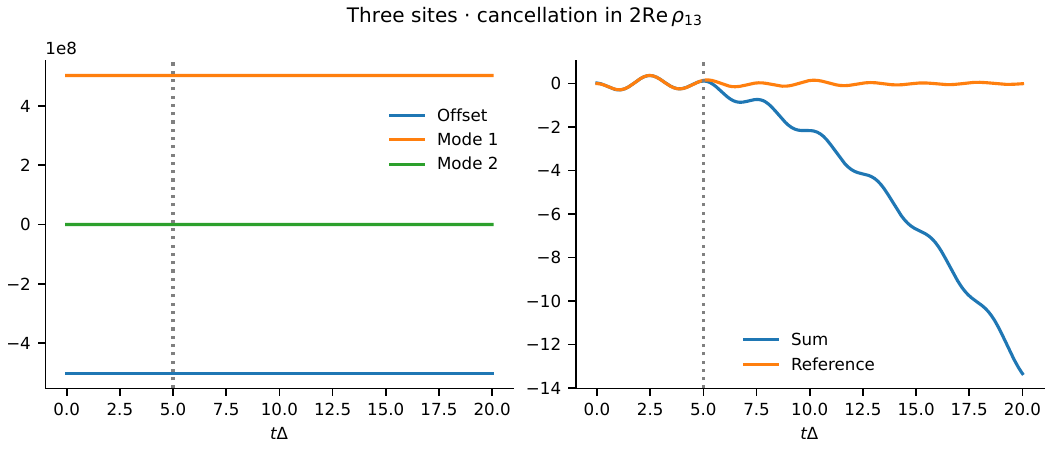}
\caption{Origin of the three-site coherence
extrapolation error for $\mathcal L_2$ at
$T_L=5/\Delta$.
Left: constant offset and individual oscillatory
contributions to the selected analytical representation
of $2\operatorname{Re}\rho_{13}$.
Right: their sum compared with the Lindblad reference
on the scale of the observable.
The large constant offset nearly cancels the slowly
varying cosine within the learning window, concealing
the poorly constrained individual contributions.}
\label{fig:si_chain_coherence_failure}
\end{figure}

Figure~\ref{fig:si_chain_coherence_failure} shows
the decomposition of the selected analytical
representation into its constant offset and
individual oscillatory contributions.
The nearly constant cosine associated with the
smaller frequency has an amplitude of $5.03\times10^8$
and is largely cancelled by the constant offset
within the learning window. Their sum reproduces
the observed dynamics with a learning-window
root-mean-square error (RMSE) of $0.00767984$.

The short observed history, however, poorly
constrains the temporal variation of these nearly
cancelling contributions, resulting in a large
coherence error upon extrapolation.
The reconstructed RDM violates the numerical
positivity criterion at 284 of the 300 forecast
times through $20/\Delta$.

Accurate reproduction of the observed dynamics is
therefore insufficient to establish the reliability
of their analytical continuation. This example
motivates the observation-based screening procedure
introduced in the following subsection.

\subsection{Screening poorly constrained analytical representations}
\label{sec:conditioning_screen}

The preceding analysis reveals that predictive
validation over a finite learning window may retain
analytical representations containing poorly resolved
temporal parameters and large, nearly cancelling
contributions. As discussed in the main text, we
investigate whether such representations can be
identified and excluded using diagnostics evaluated
entirely within the observed trajectory, without
increasing the learning duration or modifying the
temporal library.

\paragraph{Conditioning of the temporal basis.}

For a candidate analytical expression with fixed
nonlinear shape parameters, let $\bm\Phi$ denote
the design matrix containing the constant column
and the basis functions retained after sparse
selection, evaluated at the first $c$ observations.
Both sine and cosine quadratures are retained for
each active oscillatory block.

To distinguish near-linear dependence from differences
in the magnitude of the basis functions, each nonzero
column is normalized without centering,
\begin{equation}
 U_{im}=
 \frac{\Phi_{im}}
 {\left(\sum_{\ell=0}^{c-1}\Phi_{\ell m}^2\right)^{1/2}},
\end{equation}
where $i=0,\ldots,c-1$ and $m$ indexes the retained
basis functions. The conditioning of the normalized
design matrix is quantified by
\begin{equation}
 \kappa=
 \frac{\sigma_{\max}(\bm U)}
 {\sigma_{\min}(\bm U)},
 \label{eq:screen_condition_number}
\end{equation}
where $\sigma_{\max}$ and $\sigma_{\min}$ denote
the largest and smallest singular values, respectively,
for a matrix with full column rank.

We assign $\kappa=\infty$ when the design matrix
does not have full column rank, including cases
with a vanishing active column. The numerical rank
tolerance is
\[
 \tau_{\mathrm{rank}}=
 \max[\operatorname{shape}(\bm U)]
 \epsilon_{\rm mach}\sigma_{\max}(\bm U),
\]
where $\epsilon_{\rm mach}$ is the machine precision.

Retaining the constant column and leaving the
columns uncentered allows near-linear dependence
between slowly varying temporal functions and the
constant offset to be detected.
A large $\kappa$ indicates potential sensitivity
of the identified linear amplitudes to perturbations
in the observed data. This diagnostic characterizes
linear-amplitude conditioning at fixed nonlinear
shape parameters; it does not establish the
identifiability of the nonlinear parameters
themselves.

\paragraph{Cancellation between temporal contributions.}

To complement the conditioning diagnostic, we compare
the magnitudes of individual temporal contributions
with that of the observed coefficient.
In the original observable units, a candidate
analytical representation is written as
\begin{equation}
 f_{kj}^{(c)}(t)
 =
 b_0+
 \sum_{m\in\mathcal A_{kj}^{(c)}}d_m(t),
\end{equation}
where $\mathcal A_{kj}^{(c)}$ denotes the active
temporal blocks for coefficient $k$, candidate $j$,
and cutoff $c$. The constant $b_0$ includes the offset
introduced when reversing the standardization.

We define the cancellation indicator
\begin{equation}
 A_{\rm cancel}=
 \frac{
 \operatorname{RMS}_c
 \left(
 |b_0|+
 \sum_{m\in\mathcal A_{kj}^{(c)}}|d_m|
 \right)
 }{
 \max\{
 \operatorname{RMS}_c(a_k),s_{kc},10^{-12}
 \}
 },
 \label{eq:screen_cancellation}
\end{equation}
where
\begin{equation}
 \operatorname{RMS}_c(x)
 =
 \left[
 \frac{1}{c}
 \sum_{i=0}^{c-1}|x(t_i)|^2
 \right]^{1/2},
\end{equation}
and $s_{kc}$ is the population standard deviation
of the first $c$ observations of coefficient $a_k$,
as defined in Sec.~S1.
The denominator provides a characteristic scale
of the observed coefficient, with a numerical
lower bound of $10^{-12}$.

For an oscillatory block,
\begin{equation}
 d_m(t)=e^{-g_mu}
 \left[
 B_m\cos(\omega_mu)+C_m\sin(\omega_mu)
 \right],
\end{equation}
the sine and cosine quadratures are combined before
taking the absolute value. The indicator therefore
measures cancellation between temporal blocks,
rather than between the quadratures of a single
oscillation.

Unlike the condition number $\kappa$, the cancellation
indicator explicitly depends on the identified
amplitudes. A large $A_{\rm cancel}$ together with
a small residual indicates that the observed dynamics
are represented by contributions whose individual
magnitudes greatly exceed that of the observable.
Both diagnostics are evaluated using only the
corresponding fitting segment.

\paragraph{Screening and analytical structure selection.}

We consider three modifications of the original
SAFE selection procedure,
\begin{align}
 \mathrm{C}: \qquad
 &\kappa\leq\kappa_{\rm lim},\\
 \mathrm{A}: \qquad
 &A_{\rm cancel}\leq A_{\rm lim},\\
 \mathrm{CA}: \qquad
 &\kappa\leq\kappa_{\rm lim},
 \quad A_{\rm cancel}\leq A_{\rm lim},
\end{align}
with nominal thresholds
\begin{equation}
 \kappa_{\rm lim}=10^8,
 \qquad
 A_{\rm lim}=100.
\end{equation}
The combined procedure is denoted SAFE-CA in the
main text and abbreviated CA in the tables and
figures.

For SAFE-CA, a candidate is considered admissible
only when both conditions are satisfied at every
nonconstant training prefix,
\begin{equation}
\begin{aligned}
 \max_{c\in\mathcal C_k}
 \kappa_{kj}^{(c)}
 &\leq\kappa_{\rm lim},\\
 \max_{c\in\mathcal C_k}
 A_{{\rm cancel},kj}^{(c)}
 &\leq A_{\rm lim},
\end{aligned}
\end{equation}
where $\mathcal C_k$ is the set of cutoffs for which
$s_{kc}>0$, as defined in Sec.~S1.
The individual screening procedures C and A impose
only their respective conditions.
For candidates involving parameter sharing, the
admissibility conditions must hold for every member
of the group with nonconstant observations at the
corresponding cutoff.

Admissible candidates are ranked according to the
original SAFE structure-selection criterion.
The selected representation is refined using the
complete learning window, after which the diagnostics
are evaluated again. If the refined representation
fails the screening conditions, it is excluded and
the remaining candidates are ranked again.

Constant continuation remains available.
At the nominal thresholds, none of the investigated
cases exhausts the admissible nonconstant candidates,
although a constant can still be selected by the
ranking criterion.

Screening thus modifies the admissible candidate set
without changing the temporal library, nonlinear
optimization, predictive-validation error, or
complexity criterion. Neither the underlying generator
nor future reference observations enter these
decisions.

\paragraph{Frequency resolution in the three-site chain.}

The two-oscillator representation of
$2\operatorname{Re}\rho_{13}$ identified using
$\mathcal L_2$ at $T_L=5/\Delta$
(Fig.~\ref{fig:si_chain_coherence_failure}) has
full-history diagnostic values of
\[
 \kappa=1.44\times10^{10},
 \qquad
 A_{\rm cancel}=4.95\times10^9,
\]
both substantially exceeding the nominal screening
thresholds.

The poor resolution of the smaller oscillation
frequency can be understood from the expansion
of the slowly varying cosine and constant offset,
\begin{equation}
\begin{split}
 b_0+B\cos(\omega u)
 ={}&(b_0+B)
 -\frac12B\omega^2u^2\\
 &+\mathcal O(B\omega^4u^4).
\end{split}
\end{equation}
When $\omega u\ll1$ throughout the observed interval,
the trajectory may constrain the combinations
$b_0+B$ and $B\omega^2$ more closely than the
individual parameters $b_0$, $B$, and $\omega$.

To examine frequency resolution separately from
linear-amplitude conditioning, we vary the smaller
oscillation frequency while holding the second
frequency fixed and re-estimating all linear
amplitudes. Table~\ref{tab:screen_frequency_scan}
compares the original representation with that
obtained at $\omega/\Delta=0.01$.

\begin{table}[htbp]
\centering
\caption{Sensitivity of the two-oscillator
representation of $2\operatorname{Re}\rho_{13}$
to its smaller angular frequency in the three-site
system with $\mathcal L_2$ at $T_L=5/\Delta$.
The second frequency is held fixed, and all linear
amplitudes are re-estimated for the modified frequency.
The RMSE is evaluated over the complete learning
window.}
\label{tab:screen_frequency_scan}
\begin{tabular}{lrr}
\toprule
Quantity & Original & Modified\\
\midrule
$\omega/\Delta$
 & $1.32\times10^{-5}$ & $0.01$\\
Cosine amplitude
 & $5.03\times10^8$ & $877$\\
Learning-window RMSE
 & $0.00767984$ & $0.00768032$\\
\bottomrule
\end{tabular}
\end{table}

Increasing the smaller frequency from
$1.32\times10^{-5}\Delta$ to $0.01\Delta$
reduces the cosine amplitude by nearly six
orders of magnitude, while producing a negligible
change in the learning-window RMSE.
This demonstrates that the smaller frequency and
its associated amplitude are poorly constrained by
the observed trajectory, complementing the large
condition number and cancellation indicator.

\paragraph{Influence of screening on extrapolation accuracy
and physical mode recovery.}

We compare the original SAFE procedure with the
three screening variants at the nominal thresholds.
Table~\ref{tab:conditioning_accuracy} reports the forecast
errors and positivity violations over the first 100 forecast
samples. Table~\ref{tab:conditioning_modes} compares the
matched and unmatched contributions at the 1\% activity
threshold.

\begin{table}[htbp]\centering\small
\caption{Mean half trace norm $\overline D$ over the first 100 forecast samples ($T_F=5/\Delta$). Parentheses give the number of samples with $\lambda_{\min}<-10^{-10}$. C imposes the conditioning limit, A the cancellation limit, and CA both.}\label{tab:conditioning_accuracy}
\begin{tabular}{rrrrrrr}\toprule Sites & $T_L\Delta$ & Library & SAFE & C & A & CA\\\midrule
2 & 5 & 2 & 1.13e-08 (0) & 1.13e-08 (0) & 1.13e-08 (0) & 1.13e-08 (0)\\
3 & 5 & 2 & 0.706 (84) & 0.438 (52) & 0.402 (0) & 0.402 (0)\\
3 & 5 & 4 & 0.2 (20) & 0.183 (0) & 0.136 (0) & 0.136 (0)\\
3 & 15 & 2 & 0.0551 (0) & 0.0551 (0) & 0.0551 (0) & 0.0551 (0)\\
3 & 15 & 4 & 3.36e-05 (0) & 3.36e-05 (0) & 3.36e-05 (0) & 3.36e-05 (0)\\
4 & 5 & 2 & 0.646 (95) & 0.772 (95) & 0.51 (28) & 0.51 (28)\\
4 & 5 & 4 & 0.454 (64) & 0.402 (50) & 0.276 (60) & 0.276 (60)\\
4 & 12.5 & 2 & 0.153 (0) & 0.153 (0) & 0.153 (0) & 0.153 (0)\\
4 & 12.5 & 4 & 1.11 (65) & 0.251 (32) & 0.148 (0) & 0.148 (0)\\
4 & 15 & 2 & 0.108 (0) & 0.115 (0) & 0.119 (0) & 0.119 (0)\\
4 & 15 & 4 & 0.0816 (0) & 0.0816 (0) & 0.0989 (0) & 0.0989 (0)\\
\bottomrule\end{tabular}\end{table}

\begin{table}[htbp]\centering\small
\caption{Retrospective mode assignment at the 1\% activity threshold. The reference column counts the active reference contributions across observables. Each method column gives matched and unmatched extracted contributions, in that order.}\label{tab:conditioning_modes}
\begin{tabular}{rrrrrrrr}\toprule Sites & $T_L\Delta$ & Library & Reference & SAFE & C & A & CA\\\midrule
2 & 5 & 2 & 5 & 5 / 1 & 5 / 1 & 5 / 1 & 5 / 1\\
3 & 5 & 2 & 31 & 0 / 9 & 0 / 6 & 0 / 4 & 0 / 4\\
3 & 5 & 4 & 31 & 12 / 16 & 12 / 15 & 16 / 12 & 16 / 12\\
3 & 15 & 2 & 31 & 2 / 4 & 2 / 4 & 2 / 4 & 2 / 4\\
3 & 15 & 4 & 31 & 29 / 3 & 29 / 3 & 29 / 3 & 29 / 3\\
4 & 5 & 2 & 123 & 0 / 13 & 0 / 12 & 0 / 11 & 0 / 11\\
4 & 5 & 4 & 123 & 16 / 34 & 19 / 31 & 22 / 28 & 22 / 28\\
4 & 12.5 & 2 & 123 & 8 / 0 & 8 / 0 & 8 / 0 & 8 / 0\\
4 & 12.5 & 4 & 123 & 27 / 18 & 27 / 14 & 23 / 9 & 23 / 9\\
4 & 15 & 2 & 123 & 9 / 4 & 8 / 4 & 9 / 4 & 9 / 4\\
4 & 15 & 4 & 123 & 31 / 10 & 31 / 10 & 27 / 7 & 27 / 7\\
\bottomrule\end{tabular}\end{table}

\begin{figure}[htbp]
\centering
\includegraphics[width=.90\linewidth]
{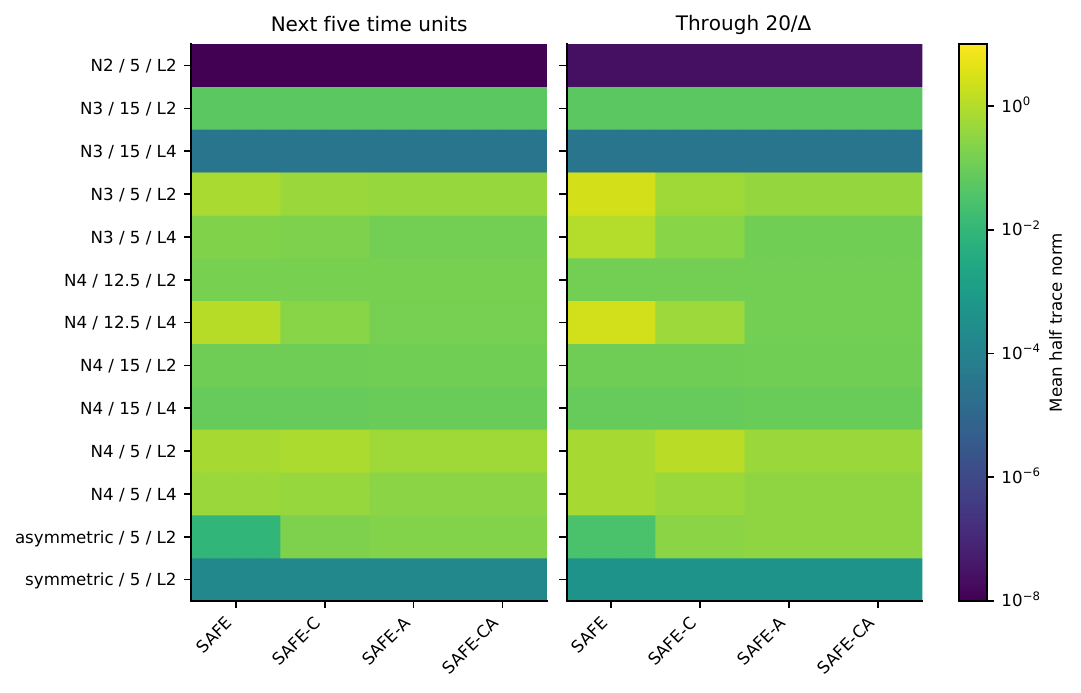}
\caption{Influence of conditioning and cancellation
screening on extrapolation accuracy.
The original SAFE procedure is compared with
conditioning screening (C), cancellation screening
(A), and combined screening (CA).
The color scale gives the mean half trace norm
$\overline D$ over the first $5/\Delta$ of the forecast (left)
and the complete remaining reference trajectory (right).
The row labels specify the system, learning duration
in units of $1/\Delta$, and temporal library.
The symmetric and asymmetric systems correspond to
the HEOM spin--boson controls.}
\label{fig:si_screen_variants}
\end{figure}

Figure~\ref{fig:si_screen_variants} compares the
four selection procedures over a fixed forecast
duration of $5/\Delta$ and over the complete remaining
reference trajectory.

At the nominal thresholds, cancellation screening
(A) and combined screening (CA) yield identical
forecasts in all targeted configurations.
Conditioning screening alone (C) improves the
short-history three-site forecast but increases
the error over the subsequent $5/\Delta$ for the
four-site system with $\mathcal L_2$ at
$T_L=5/\Delta$.

For the three-site system with $\mathcal L_2$ at
$T_L=5/\Delta$, SAFE-CA selects a constant
continuation for $2\operatorname{Re}\rho_{13}$
in place of the poorly constrained two-oscillator
representation. Although the constant continuation
does not recover the physical oscillations of
this coherence, it avoids the large extrapolation
errors associated with the nearly cancelling
contributions.

For the three-site forecast, SAFE-CA reduces $\overline D$
from 0.706 to 0.402 and eliminates all 84 positivity violations
over the first $5/\Delta$ (Table~\ref{tab:conditioning_accuracy}
and Fig.~5(c,d) of the Letter). Over the complete remaining
trajectory, $\overline D$ falls from 2.61 to 0.368
(Fig.~\ref{fig:si_screen_variants}), and all 284 positivity
violations among the 300 future matrices are eliminated.
The RDMs are evaluated without positivity projection.

For the four-site system with $\mathcal L_4$ at
$T_L=12.5/\Delta$, library enrichment substantially
increases the baseline extrapolation error
(Table~\ref{tab:chain_library}).
The original analytical representations exhibit
maximum diagnostic values of
$\kappa=1.77\times10^9$ and
$A_{\rm cancel}=1.44\times10^8$.
Applying SAFE-CA reduces $\overline D$ from 1.11
to 0.148 over the subsequent $5/\Delta$ and
eliminates all 65 positivity violations among
the corresponding 100 forecast matrices.
The resulting deviation is comparable to that
obtained using $\mathcal L_2$ without screening
($\overline D=0.153$).

Improved RDM extrapolation, however, does not
necessarily imply improved physical mode recovery.
For this four-site configuration, the number of
matched contributions at the 1\% activity threshold
decreases from 27 to 23 out of 123 upon screening,
while the number of unmatched extracted contributions
decreases from 18 to nine (Table~\ref{tab:conditioning_modes}).
Screening thus improves
the reconstructed dynamics despite recovering fewer
individual physical contributions.

At $T_L=15/\Delta$, screening slightly increases
the extrapolation error for both investigated
four-site libraries, demonstrating that its benefit
is not uniform across learning durations and
analytical libraries.

\paragraph{Spin--boson controls.}

To examine whether screening also affects otherwise
accurate analytical representations, we apply the
same nominal thresholds to the two-site chain and
the HEOM spin--boson benchmarks investigated in
Sec.~\ref{sec:si_heom_benchmark}.

The two-site chain and symmetric HEOM spin--boson
forecasts remain unchanged. For the asymmetric
HEOM trajectory, however, screening substantially
increases the forecast error, as reported in
Table~\ref{tab:screen_heom_control} and illustrated
in Fig.~\ref{fig:si_screen_variants}.

\begin{table}[htbp]
\centering
\caption{Influence of conditioning and cancellation
screening on extrapolation of the HEOM spin--boson
trajectories from $T_L=5/\Delta$.
The RDM MAE is evaluated over the complete forecast
interval $5<t\Delta\leq20$, averaging the absolute
errors of both populations and the real and imaginary
parts of $\rho_{12}$.
SAFE, C, A, and CA denote the original method,
conditioning screening, cancellation screening,
and combined screening, respectively.}
\label{tab:screen_heom_control}
\begin{tabular}{lrrrr}
\toprule
System & SAFE & C & A & CA\\
\midrule
Symmetric
 & 0.000174 & 0.000174 & 0.000174 & 0.000174\\
Asymmetric
 & 0.0104 & 0.0731 & 0.166 & 0.166\\
\bottomrule
\end{tabular}
\end{table}

For the asymmetric system, the original $E+O$
representations of $a_x$ and $a_z$ have full-history
cancellation indicators of 5.16 and 4.15, respectively,
but exceed the threshold of 100 at earlier training
cutoffs. The representation of $a_y$ exceeds this
threshold even after full-history refinement.
Consequently, the requirement that a candidate
remain admissible at every nonconstant training
prefix excludes otherwise predictive analytical
representations, increasing the forecast MAE from
0.0104 to 0.166 under combined screening.

These results illustrate two limitations of fixed
screening thresholds. A temporal contribution that
is poorly resolved over a short training segment
may become better constrained as additional
observations are included. Furthermore, poorly
identifiable individual parameters may form
combinations that remain predictive over a finite
forecast interval, as illustrated by the nearly
cancelling exponential contribution to $a_y$ in
Table~\ref{tab:heom_modes}.

Conditioning and cancellation diagnostics therefore
indicate potential extrapolation difficulties rather
than establish predictive reliability.

\paragraph{Computational work associated with screening.}

The screening diagnostics are evaluated using the
candidate representations obtained during the
analytical search and do not require modifying
the nonlinear optimization procedure.

For the three-site system with $\mathcal L_2$ at
$T_L=5/\Delta$, SAFE-CA excludes 124
observable--candidate combinations during predictive
validation and two during full-history refinement.

The attributed computational work is approximately
37 worker seconds for both the original SAFE
procedure and SAFE-CA. This estimate includes the
common validation fits, full-history fits consulted
by each selection procedure, structure selection,
and prediction. Shared-parameter fits are counted
only once.

These values are obtained from single-thread elapsed
times associated with reused candidate fits and
represent per-procedure estimates of computational
work rather than independently measured end-to-end
runtimes.

\paragraph{Sensitivity to the screening thresholds.}

The nominal limits $\kappa_{\rm lim}=10^8$ and
$A_{\rm lim}=100$ are empirical screening parameters
rather than universal thresholds for temporal-mode
identifiability.

To assess the sensitivity of the results to these
choices, we consider seven prespecified threshold
pairs, varying one threshold at a time while retaining
the other at its nominal value. All comparisons use
the same optimized candidate representations.

\begin{figure}[htbp]
\centering
\includegraphics[width=.90\linewidth]
{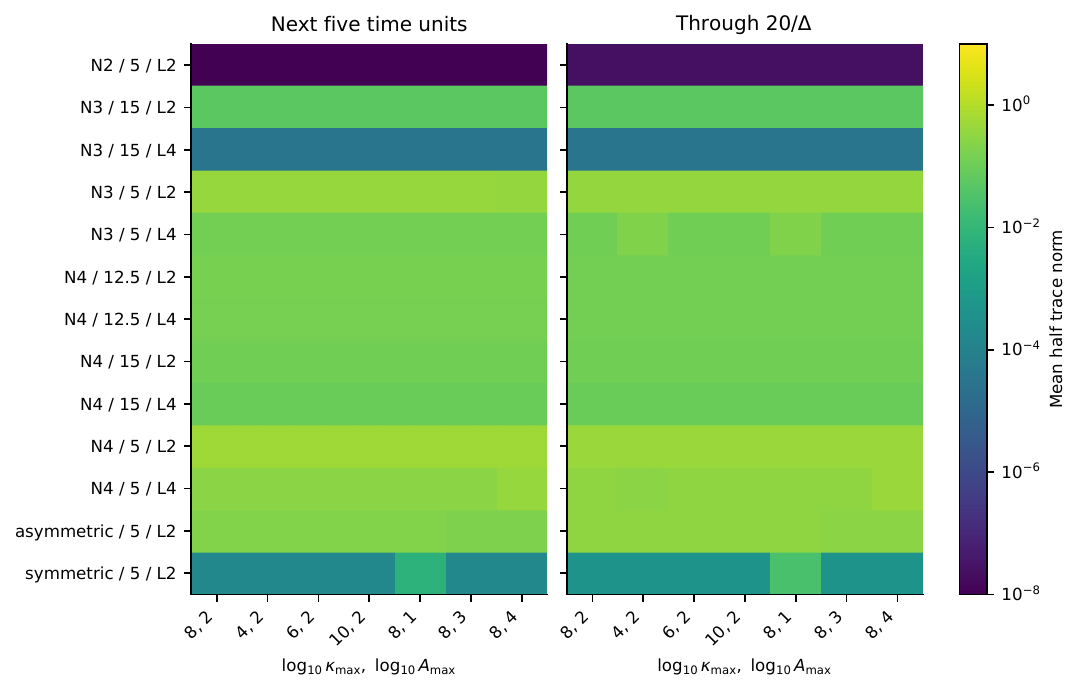}
\caption{Sensitivity of extrapolation accuracy to
the conditioning and cancellation thresholds.
The color scale gives the mean half trace norm $\overline D$
over the first $5/\Delta$ of the forecast (left) and the
complete remaining reference trajectory (right).
The seven column labels give
$(\log_{10}\kappa_{\rm lim},\log_{10}A_{\rm lim})$,
with $(8,2)$ marking the nominal limits.
Each comparison varies one threshold while retaining
the other at its nominal value.
All screening procedures use the same optimized
candidate representations.}
\label{fig:si_screen_thresholds}
\end{figure}

Figure~\ref{fig:si_screen_thresholds} shows the
resulting extrapolation errors.
For the three-site system with $\mathcal L_2$ at
$T_L=5/\Delta$, the mean deviation over the subsequent
$5/\Delta$ ranges from 0.376 to 0.402 across the
investigated threshold pairs.
For the four-site system with $\mathcal L_4$ at
$T_L=12.5/\Delta$, the corresponding error ranges
from 0.144 to 0.149.

The improvements observed for these two multilevel
configurations therefore persist across the examined
threshold range. However, reducing the cancellation
limit to $A_{\rm lim}=10$ also degrades the
extrapolation accuracy of the symmetric HEOM control.
Neither the nominal thresholds nor the alternative
threshold pairs are optimized against future reference
observations.

Taken together, the multilevel and spin--boson
investigations distinguish four aspects of analytical
extrapolation: temporal-library expressivity,
parameter identifiability, physical mode recovery,
and predictive accuracy. Screening poorly constrained
representations can mitigate severe extrapolation
failures without additional observations or library
enrichment. Nevertheless, fixed numerical thresholds
may also exclude poorly identifiable but predictive
representations. SAFE-CA therefore provides an
optional safeguard against unreliable analytical
continuations rather than a guarantee of accurate
or positive-semidefinite forecasts.

\clearpage
\bibliographystyle{unsrt}
\bibliography{ref}